\documentclass[10pt,twocolumn,letterpaper]{article}
\usepackage[pagenumbers]{cvpr}

\usepackage{multirow}
\usepackage{xspace}
\usepackage{array}     %
\usepackage{placeins}  %
\usepackage{iftex}
\ifXeTeX
  \usepackage{fontspec}
\fi

\definecolor{planblue}{rgb}{0.10,0.30,0.65}

\newcommand{\Nstar}{\ensuremath{N^{*}}\xspace}
\newcommand{\Nfine}{\ensuremath{N^{*}_{\mathrm{fine}}}\xspace}
\newcommand{\Nflat}{\ensuremath{N^{*}_{\mathrm{flat}}}\xspace}

\newif\ifshowpending \showpendingtrue

\definecolor{linkblue}{rgb}{0.21,0.49,0.74}
\usepackage[pagebackref,breaklinks,colorlinks,allcolors=linkblue]{hyperref}

\title{Faster or Better? What a Fixed Geometry Input\\Buys Neural Surrogates}

\author{Cheng Jing\textsuperscript{1,*} \qquad Kaustubh Tangsali\textsuperscript{2} \qquad Peter D Sharpe\textsuperscript{2}\\
Mohammad Amin Nabian\textsuperscript{2} \qquad Kookjin Lee\textsuperscript{1} \qquad Sanjay Choudhry\textsuperscript{2}\\[0.4em]
\textsuperscript{1}Arizona State University \qquad \textsuperscript{2}NVIDIA
}

\begin{document}
\twocolumn[{%
\renewcommand\twocolumn[1][]{#1}%
\maketitle
\begin{center}
  \captionsetup{type=figure}
  \includegraphics[width=0.95\textwidth]{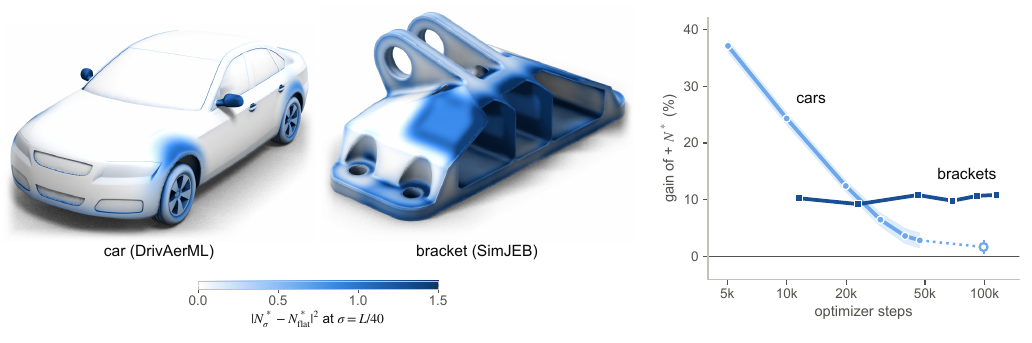}
  \captionof{figure}{\textbf{Faster on cars that are morphs of one template, better inside hand-designed brackets.}
  Left: what our probe input \Nstar (multi-scale normal fields) adds to the standard input, the wall normal, point by
  point: the squared distance of \Nstar from \Nflat, its value at a flat wall, at a scale $\sigma$ of one fortieth of
  the part's length. White: \Nstar tells the point nothing new. A car is smooth at this scale
  almost everywhere; a bracket, with its thin walls and ribs, is not.
  Right: the gain of + \Nstar along training, the relative reduction of the error against a baseline with the
  standard input. On the cars (DrivAerML) it falls from 37\% to 3\%, and to 1.7\% on twice the schedule (open
  marker); inside the brackets (SimJEB) it stays at 9--11\% in the validation loss, and is 15\% on the test designs
  at the selected checkpoint.
  Cars: test error of the surface pressure, 399 training cars, two seeds, band: 95\% interval over the 50 test
  cars; open marker: three seeds, with its interval. Brackets: validation loss, 230 training designs, two seeds.}
  \label{fig:teaser}
\end{center}%
}]
\renewcommand{\thefootnote}{\fnsymbol{footnote}}
\footnotetext[1]{\raggedright Work done during an internship at NVIDIA. \texttt{cjing6@asu.edu}}
\renewcommand{\thefootnote}{\arabic{footnote}}
\begin{abstract}
Neural surrogates of simulations are often given geometry inputs computed before training: normals, distances,
neighbourhood statistics. A new input is usually justified by one ablation at the end of one training schedule. We
ask whether such an input makes a model better or only faster to train. Across 45 works, most fixed geometry
inputs are variations of one computation, whose simplest case is the standard input: surface normals and the
distance to the wall. None of the 15 works we could read that propose an input tests it on more than one training
budget against a baseline with the complete standard input. We introduce multi-scale normal fields (\Nstar), which
extend the standard input to several scales, and run that test with them. On 399 cars that are morphs of one
template the gain of \Nstar is mostly a speed-up: 37\% early in training, under 4\% at the end of the schedule, and
under 2\% on twice the schedule or at a better-tuned learning rate. A gain remains inside hand-designed brackets
(15\%, where a control with the same channels but no shape information gives none), with 13 training cars tested
outside their range, and on a benchmark of many kinds of shape (6\% in the velocity error of a geometry-aware
backbone, on one schedule). Around airfoils it vanishes once the baseline has the complete standard input. How
much of \Nstar the baseline's input leaves undetermined, measured before training, is low on the cars and high in
the brackets. These results argue for judging a geometry input against a complete, well-tuned baseline along
training, which costs a few more runs.
\end{abstract}
\section{Introduction}
\label{sec:intro}

One scale-resolving simulation of the flow around a car, on a mesh of about 160 million cells, takes about 40 hours
on 1,536 CPU cores~\cite{ashton2024drivaerml}.
Neural surrogates are trained on tens to a few thousand such simulated designs and asked about new ones.
Point-based surrogates predict a field, such as the pressure on the car's surface, at a query point from its
position and a \emph{fixed geometry input}, a quantity computed from the shape by a set formula before training.
Most use what we call the \emph{standard input}: the normal at a point of the surface~\cite{wu2024transolver,
ranade2025domino}, and at a point off the surface the distance to the wall~\cite{li2023gino} and its
direction~\cite{wu2024transolver,ranade2025domino}.
Many further inputs have been proposed, such as a boundary-layer mask~\cite{catalani2025mario}, a curvature
proxy~\cite{qi2026gtfnet} or landmark coordinates~\cite{helwig2024geompnn}, each reported to lower the error.
Other models learn multi-scale geometry features inside the architecture~\cite{adams2025geotransolver,
ranade2025domino}, and one strong model works from positions alone~\cite{alkin2025abupt}.

A fixed input computed from the shape adds nothing that the shape does not hold: the model also receives the shape
itself, as the points of its surface or volume, and could in principle compute the input from them.
The input can still change training, in two ways.
It can speed training up, because each point has from the first optimizer step a quantity that the model would
otherwise need many steps to learn to compute, such as the direction of the nearby wall or the curvature of the
surface around the point.
It can also change the predictions of the trained model on new shapes, which we call a lasting gain.
A comparison of errors at the end of one training schedule, a set number of optimizer steps, cannot tell the two
apart.
For coordinates the first effect is known: a fixed Fourier encoding changes how fast a network
learns~\cite{tancik2020fourier}.
We ask the same of shape descriptors, which vision has long computed by fixed formulas at several
scales~\cite{koenderink1984structure,pottmann2009integral,johnson1999spin}.

\begin{table}[t]
\caption{How the 11 works that compare their model with and without a proposed geometry input make that comparison
(of the 15 proposing works we could read; 4 do not compare).}
\label{tab:audit}
\centering
\footnotesize
\begin{tabular}{@{}lr@{}}
\toprule
In the comparison & Works (of 11) \\
\midrule
the baseline has the complete standard input & 2 \\
only the end of one training schedule is compared & 10 \\
the learning rate is tuned for both models & 1 \\
more than one run (seeds or error bars) & 5 \\
training time or curves are given for both models & 2 \\
\textbf{complete standard input, more than one budget} & \textbf{0} \\
\bottomrule
\end{tabular}
\end{table}

To see how the benefit of these inputs has been measured, we audited the 15 works we could read that propose a fixed
geometry input (\cref{sec:supp-audit}); they span airfoils, car bodies, structural parts and topology
optimization.
Eleven compare their model with and without the input, ten of them at the end of one training schedule and most
with the same training settings for both (\cref{tab:audit}).
Such a comparison shows whether the input helps at that schedule.
It does not show whether the gain remains when the baseline has the complete standard input, which two baselines
have, nor whether the input makes the model end better or only reach the same error sooner, which takes more than
one training budget, along training or on a second schedule; none of the eleven has both.

We answer both questions for one input.
Fixed geometry inputs can be written in one form: each chooses what part of the geometry to look at, how to look at
it, and what to report (\cref{sec:view}).
The standard input looks at the body through a window that shrinks to zero.
Multi-scale normal fields (\Nstar) ask its two questions, how much material surrounds a point and which way its
surface faces, in neighbourhoods of several sizes.
\Nstar changes only the scale, so we use it as a probe of what geometric context contributes.
Our baselines have the standard input: on car surfaces the released input contains it, and on brackets and airfoils
we add it.
We add \Nstar to Transolver~\cite{wu2024transolver} on four datasets
(DrivAerML~\cite{ashton2024drivaerml}, AirfRANS~\cite{bonnet2022airfrans}, SimJEB~\cite{whalen2021simjeb} and
DeepJEB~\cite{hong2025deepjeb}) and measure its \emph{gain}, the relative reduction of the test error against the
baseline, along training, at several numbers of training designs and, on the cars, on two schedules
(\cref{sec:protocol}).

On car surfaces (DrivAerML) the gain is mostly a speed-up: the model reaches a given error much sooner with \Nstar,
and with enough training cars and optimizer steps the baseline nearly catches up (\cref{fig:teaser}).
Inside jet-engine brackets (SimJEB), and with 13 training cars on test cars outside the training range, a gain
remains at the end of training.
Cars and brackets differ in how much of \Nstar the baseline's input already determines, which we measure on the
data before any training.
All DrivAerML cars are morphs of one template, so with hundreds of them the position of a point nearly fixes the shape
around it; the brackets are hand-designed entries to an open design competition, and the same position sees a
different shape in each.
Around airfoils (AirfRANS), the gain over the published input is that of the direction to the wall, a part of the
standard input that the published input does not include.

\paragraph{Contributions.}
(1)~An audit of the fixed geometry inputs of 45 works (\cref{sec:related}) and of how the works that propose one
evaluate it (\cref{tab:audit}).
(2)~We write fixed geometry inputs in one form: each is a choice of what geometry to look at, how to look at it, and
what to report.
The form contains the standard input and most inputs of earlier work (\cref{sec:view}).
One member, \Nstar, differs from the standard input only in scale.
(3)~A protocol that tells a speed-up from a lasting gain (\cref{sec:protocol}), and the gain of \Nstar under it
on four datasets, on two schedules for the cars (\cref{sec:results}).

\section{One form for fixed geometry inputs}
\label{sec:view}

A network that predicts a field at a point has to know the shape around that point.
To help it, the point is handed geometry inputs computed before training: the wall normal, the distance to the wall,
statistics of the nearby surface, the solution of a cheaper problem.
Most of them are one computation with different settings, and seeing them this way gives an input that differs from
the standard one in a single setting.

\subsection{The form}
\label{sec:form}
A fixed geometry input describes the geometry around a point through three choices: what to look at, how to
look, and what to report.

\emph{What to look at} is a \emph{source} $\mu$: the body, its surface, or the part of the boundary where the
physical problem sets a condition.
\emph{How to look} is a \emph{kernel} $K(x,y)$ that weights the source around the query point $x$:
\begin{equation}
  u(x) = \int K(x,y)\,d\mu(y).
  \label{eq:form}
\end{equation}
The kernel is usually a \emph{window} of size $\sigma$, a Gaussian or a ball; $\sigma$ sets how far the point looks.
Some inputs use a \emph{confined} kernel instead, a diffusion that stays inside the fluid or the part.
\emph{What to report} is the \emph{readout}: the value of $u$ says how much of the source is in the window, its
gradient in which direction, and its second derivatives how the source is spread.
The number of derivatives is the \emph{order} of the readout, which may be any fixed function of them and of
$\sigma$.
A readout is \emph{fixed} when it is a formula, and \emph{learned} when a trained network reads the same
neighbourhood, as in a ball query.

\begin{table}[t]
\caption{Six geometry inputs as choices in \cref{eq:form}; the first two rows are the standard input (all 45 works:
\cref{tab:works-a,tab:works-b}). Order: 0 value, 1 gradient, 2 second derivatives; ``learned'': a trained network reads the
same neighbourhood. $\sigma\to0$: a window that shrinks to zero.}
\label{tab:positioning-short}
\centering
\resizebox{\linewidth}{!}{%
\begin{tabular}{@{}llll@{}}
\toprule
Input (examples) & Source; kernel & Order & Scales \\
\midrule
Mask, signed distance~\cite{guo2016cnn,li2023gino,wu2024transolver} & body; Gaussian & 0 & $\sigma\to0$ \\
Normal, direction $\nabla s$~\cite{wu2024transolver,ranade2025domino} & body; Gaussian & 1 & $\sigma\to0$ \\
\Nstar (this paper) & body; Gaussian & 0, 1 & \textbf{six} \\
Neighbourhood statistics~\cite{wen2025gaot} & mesh points; ball & 0, 1, 2 & one to three \\
Ball queries, point convolutions~\cite{adams2025geotransolver,ranade2025domino} & surface points; window & learned & several \\
Potential-flow features~\cite{fuchi2022multifidelity,jena2025bgnn} & wall, far field; confined & 0, 1 & steady state \\
\bottomrule
\end{tabular}}
\end{table}

\subsection{Earlier inputs in the form}
\label{sec:earlier}
The standard input is the simplest setting, the body seen through a Gaussian window that shrinks to zero.
It tells a point how far the nearest wall is and which way it faces, and nothing else about the shape.
Other inputs look further (\cref{tab:positioning-short}); 35 of the 45 works in our audit use only inputs of this
form (\cref{sec:supp-audit,sec:supp-taxonomy}).
They change several settings at once, such as the source, the kernel, the order or a learned readout, so when such
an input beats the standard one the comparison cannot say which change did it.
We therefore want an input that changes only the scale.

\subsection{A probe: multi-scale normal fields}
\label{sec:nstar}\label{sec:nesting}
\Nstar asks the two questions of the standard input, how much material surrounds the point and which way the surface
faces, in neighbourhoods of several sizes $\sigma$:
\begin{equation}
  O_\sigma = G_\sigma * \chi, \qquad N_\sigma = -\nabla O_\sigma = G_\sigma * (n\,\delta_{\partial\Omega}).
  \label{eq:potential}
\end{equation}
Here $\chi$ is 1 inside the body $\Omega$ and 0 outside, $n\,\delta_{\partial\Omega}$ is the outward normal $n$
spread over the wall $\partial\Omega$ by area, and $G_\sigma$ is the Gaussian density of standard deviation
$\sigma$.
The \emph{occupancy} $O_\sigma$ is the fraction of the neighbourhood filled by material.
$N_\sigma$ is the wall normal $n$ smoothed over the same neighbourhood, the field that Poisson surface reconstruction
integrates~\cite{kazhdan2006poisson}, so \Nstar is computed from the surface mesh alone.
A point receives three quantities per scale (all three on a car: \cref{fig:nstar-car}; the third inside a bracket:
\cref{fig:bracket}): the occupancy $O_\sigma$; the direction $\hat
n_\sigma = N_\sigma/|N_\sigma|$, the mean normal within about $\sigma$; and the coherence $c_\sigma =
\sqrt{2\pi}\,\sigma\,|N_\sigma|$, which is 1 on a flat wall and lower where the normals within $\sigma$ cancel.
That is five numbers per scale in 3D and four in 2D.
We compute six scales, from $\sigma = L/400$ to $L/5$ of a reference length $L$ (\cref{sec:protocol}), and append
those we use to the model's per-point input, each channel standardized over the training designs.
The architecture, the loss and the training recipe stay as they are.

\paragraph{\Nstar contains the standard input.}
Next to a flat wall with signed distance $s$ (positive outside), \Nstar has a closed form at every scale:
\begin{equation}
  \hat n_\sigma = \nabla s, \qquad c_\sigma = e^{-s^2/2\sigma^2}, \qquad O_\sigma = \Phi(-s/\sigma),
  \label{eq:flat}
\end{equation}
with $\Phi$ the standard normal distribution function.
There \Nstar is the standard input in another encoding, and one scale gives it back: $\nabla s = \hat n_\sigma$ and
$s = -\sigma\,\Phi^{-1}(O_\sigma)$.
Seen from close enough a smooth wall is flat, so \Nstar becomes the standard input as $\sigma\to0$
(\cref{sec:supp-proofs}).
At a scale $\sigma$, \Nstar therefore adds only how the shape within $\sigma$ departs from a flat wall.

\paragraph{What \Nstar adds.}
At a wall point the standard input is the normal and $s=0$, whatever the shape around the point.
\Nstar reads the shape within $\sigma$.
The occupancy falls below $1/2$ on a convex wall and rises above it on a concave one, in proportion to the curvature
times $\sigma$.
The coherence falls where a second wall lies within $\sigma$: behind the point, in a thin part, or in front of it,
across a gap.
Inside a part, a point reads the part's thickness, where the signed distance gives only the distance to the nearer
face (\cref{tab:closed-short}; derivations: \cref{sec:supp-proofs}).
\begin{table}[t]
\caption{What two channels of \Nstar read at a wall point, in closed form (the curved wall to first order in
$H\sigma$). $H$: mean curvature, positive where
convex; $w$: thickness of a slab; $d$: width of a gap to a parallel wall; $\alpha$: interior angle of a sharp edge.
The standard input is the same in all five rows.}
\label{tab:closed-short}
\centering
\footnotesize
\setlength{\tabcolsep}{4pt}
\begin{tabular}{@{}lll@{}}
\toprule
Shape at the wall point & Occupancy $O_\sigma$ & Coherence $c_\sigma$ \\
\midrule
flat wall & $\tfrac12$ & $1$ \\
curved wall ($H$) & $\tfrac12 - H\sigma/\sqrt{2\pi}$ & $1$ \\
slab ($w$) & $\Phi(w/\sigma) - \tfrac12$ & $1 - e^{-w^2/2\sigma^2}$ \\
gap ($d$) & $\tfrac32 - \Phi(d/\sigma)$ & $1 - e^{-d^2/2\sigma^2}$ \\
sharp edge ($\alpha$) & $\alpha/2\pi$ & $\sin(\alpha/2)$ \\
\bottomrule
\end{tabular}
\end{table}

\paragraph{The flat-wall control.}
\Cref{eq:flat} also gives a control.
\Nflat is \cref{eq:flat} evaluated with each point's own $s$ and $\nabla s$.
It has the channels and scales of \Nstar and no information beyond the standard input.
It separates what \Nstar tells a point about the shape from how it encodes what the point already has
(\cref{sec:protocol}).

\paragraph{When \Nstar adds little.}
Where the shape is flat at scale $\sigma$ around the point, \Nstar equals \Nflat (\cref{fig:teaser}, left).
Where the designs are so alike that the position gives the shape away, a model can learn \Nstar from its input:
in a family of morphs of one template the same coordinates see nearly the same neighbourhood in every design.
\Cref{sec:protocol} measures both on the data, before any training.

\section{Measuring what an input buys}
\label{sec:protocol}

We measure the gain along training and on a second schedule, against baselines that already have the standard input,
and we measure on the data how much of \Nstar those baselines' inputs already determine.

\paragraph{Gain along training.}
The \emph{gain} of + \Nstar is the relative reduction of the test error against the baseline,
$1 - E_{+N^{*}}/E_{\mathrm{baseline}}$, with each dataset's own error (the relative $L_2$ error of a field) averaged
over the test designs.
We give it with a 95\% interval from a paired bootstrap over the test designs; the interval is for the models as
trained and does not cover the variation between seeds.
With several seeds, a difference counts as a gain or a loss only if its interval excludes zero on every seed.
We call \emph{lasting} the part of a gain that is still a gain by this rule at the end of the longest schedule we ran,
and a \emph{speed-up} the part that goes away along training.
To follow the gain along training, we evaluate both models at the same checkpoints of their runs.
To see whether it survives more training, we train the car sets a second time on a longer schedule, 99,000 optimizer
steps instead of 49,500 on the released full split of DrivAerML.
Checkpoints are selected on validation designs.

\paragraph{Baselines and two controls.}
Our baselines have the standard input.
On DrivAerML the released input contains it, as the normal of each surface cell.
On the brackets and around the airfoils the published input lacks all or part of it, and we add it: the signed
distance and its gradient at every node of a bracket, the direction to the wall at the volume nodes of AirfRANS.
This first control separates the gain of \Nstar from the gain of completing the standard input.
The second control is \Nflat (\cref{sec:nstar}), which controls for the encoding; we run it on SimJEB, on our
thickness split and on two car sets.

\paragraph{What the baseline's input already determines.}
The last measurement needs no training: it asks whether \Nstar can be looked up from the baseline's input.
At each test point we predict \Nstar from the baseline's input by a nearest-neighbour lookup: the flat-wall value
\Nflat as far as that input gives it, plus the mean of the remainder over the $k$ training points whose baseline
input is nearest ($k$ by cross-validation).
$\rho = B/A$, one number per scale, is the mean squared error $B$ of this prediction divided by the mean squared
distance $A$ of \Nstar from \Nflat, both taken over a design's points and then over the test designs
(\cref{sec:supp-details}).
At $\rho=0$ the baseline's input determines \Nstar; at $\rho=1$ the lookup does no better than the flat-wall value.
For a baseline without the standard input $\rho$ can exceed 1, because its input does not give the flat-wall value either.
\Cref{fig:teaser} shows the term of $A$ point by point: on a car \Nstar leaves its flat-wall value in few places, on
a bracket in most.

\paragraph{Datasets and backbone.}
Four datasets cover three kinds of point: a car surface (DrivAerML~\cite{ashton2024drivaerml}, surface pressure and
wall shear), a fluid volume (AirfRANS~\cite{bonnet2022airfrans}: velocity $u_x$, $u_y$, pressure $p$, turbulent
viscosity $\nu_t$, wall pressure and lift $C_L$ around airfoils) and solid volumes
(SimJEB~\cite{whalen2021simjeb} and DeepJEB~\cite{hong2025deepjeb}, displacement and stress in jet-engine brackets).
We use the released splits, six for the cars (five of them with 338 to 399 training cars) and three for the
airfoils, and a random split for SimJEB, which has none.
The full training sets have 399 cars, 720 airfoil simulations, and 230 and 1,732 brackets; the released scarce
splits have 67 cars and 180 simulations.
Our own splits extrapolate: test cars of high drag, with 76 or 13 training cars, where on the \emph{mild} variant
only the drag leaves the training range and on the \emph{hard} one every design parameter does too; and airfoils
thicker than those in training, at two training sizes.
The backbone is Transolver~\cite{wu2024transolver} (8 layers, width 256, 6.0M parameters), trained with the
published or reference recipe of each dataset, the same for every input compared (\cref{sec:supp-details}).
A speed-up could also come from a learning rate that suits one model better than the other, so on cars and on
brackets we repeat the comparison with both models at three times the recipe's learning rate (three and two seeds), and on two
car sets we log every optimizer step (\cref{sec:res-cars,sec:res-brackets}).
Four sets of runs have one seed in the main text: the airfoil setups other than our thickness split at full size,
the runs with every step logged, the bracket runs at a third of the learning rate and the second backbone on
cars; second seeds of the last three are in \cref{sec:supp-lr,sec:supp-backbone}.

\paragraph{Scales and computation.}
We use six scales, $\sigma = L/400$, $L/80$, $L/40$, $L/20$, $L/10$ and $L/5$, with $L$ a reference length: 4\,m
for the cars, the chord for the airfoils, and the median longest side of the training designs for the brackets.
Results use \Nfine, the three smallest scales, and ``+ \Nstar'' means this set;
results with all six are in
\cref{sec:supp-details}.
For each scale the surface is splatted on a grid of spacing at most $\sigma/2$, smoothed in Fourier space and read
back at the query points; where $N_\sigma$ is too small for the grid to resolve, $\hat n_\sigma$ is the
closest-point direction.
Once per shape this takes 264\,s for a car (8 CPU threads), 8\,s for an airfoil and 1.6--4\,s for a bracket
(one GPU).

\newif\ifbackbonetitleset
\let\sharedsubsection\subsection
\renewcommand{\subsection}[1]{%
  \ifstrequal{#1}{A second backbone}{\sharedsubsection{Geometry-aware backbones}\global\backbonetitlesettrue
    Transolver takes the geometry only through the inputs of a point.
    Two backbones are built to read it themselves, and both are strong baselines: from the node positions alone
    the errors of GeoTransolver on the brackets are 20\% and 10\% below Transolver's (\cref{sec:supp-backbone}),
    and ISLA~\cite{sharpe2026isla} reports velocity and pressure errors on AeroZoo~\cite{sharpe2026aerozoo} that
    are 1.9 and 2.2 times lower than the best baseline's.
    We ask whether a fixed input still adds to them.\ignorespaces}{\sharedsubsection{#1}}}
\section{Results}
\label{sec:results}

\begin{figure*}[t]
  \centering
  \includegraphics[width=\linewidth]{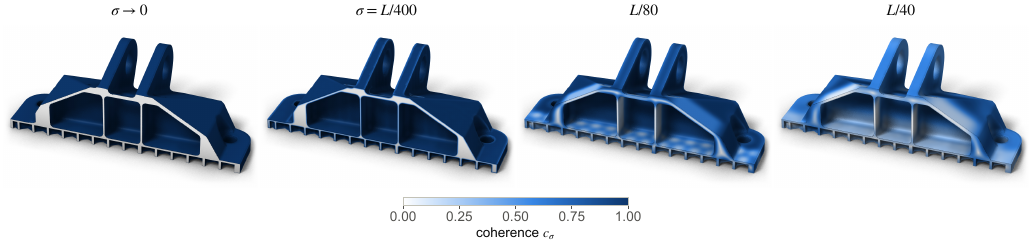}
  \caption{The coherence of \Nstar on and inside a SimJEB bracket, cut open: the outer surface shows the values at
  the surface nodes, the cut face the values inside the solid. Left: the limit $\sigma\to0$, the standard input,
  which is the same at every smooth wall point ($c = 1$) and inside the solid ($c = 0$). Then the three scales of \Nfine; $L =
  180$\,mm, so $\sigma$ is 0.45, 2.25 and 4.5\,mm.}
  \label{fig:bracket}
\end{figure*}

\subsection{Cars: with enough training cars the gain is mostly a speed-up}
\label{sec:res-cars}
\begin{table}[t]
\caption{Cars (DrivAerML) on a short and a long schedule: relative $L_2$ error of the surface pressure $p$ and
relative error of the drag coefficient $C_D$, in percent ($\downarrow$); the mean over the seeds, then over the test
cars; bold: the lower of a pair. Released: the released full split; hard and mild: our splits with high-drag test
cars (\cref{sec:protocol}). Seeds: three for 399 cars and for the hard split with 13 cars, two otherwise (wall shear
stress: \cref{tab:schedules-full}).}
\label{tab:schedules}
\centering
\footnotesize
\setlength{\tabcolsep}{4pt}
\begin{tabular}{@{}rlrrrrr@{}}
\toprule
 & & & \multicolumn{2}{c}{$p$ ($\downarrow$)} & \multicolumn{2}{c}{$C_D$ ($\downarrow$)} \\
\cmidrule(lr){4-5}\cmidrule(l){6-7}
Cars & Split & Steps & base. & +\,\Nstar & base. & +\,\Nstar \\
\midrule
13 & hard & 9,600 & 22.22 & \textbf{14.57} & 9.98 & \textbf{9.05} \\
 &  & 49,500 & 16.97 & \textbf{13.84} & 7.01 & \textbf{5.73} \\
13 & mild & 9,600 & 16.03 & \textbf{12.28} & \textbf{6.39} & 6.76 \\
 &  & 49,500 & 12.52 & \textbf{11.90} & \textbf{5.22} & 6.49 \\
\addlinespace
76 & hard & 9,500 & 11.80 & \textbf{10.27} & 5.95 & \textbf{5.78} \\
 &  & 49,400 & 9.67 & \textbf{9.54} & \textbf{3.04} & 3.49 \\
76 & mild & 9,500 & 8.66 & \textbf{7.42} & \textbf{1.84} & 3.13 \\
 &  & 49,400 & \textbf{6.50} & 6.95 & \textbf{1.69} & 3.29 \\
\addlinespace
399 & released & 49,500 & 4.45 & \textbf{4.28} & \textbf{1.01} & 1.09 \\
 &  & 99,000 & 4.19 & \textbf{4.12} & \textbf{0.93} & 1.07 \\
\bottomrule
\end{tabular}
\end{table}

\begin{figure}[t]
  \centering
  \includegraphics[width=\linewidth]{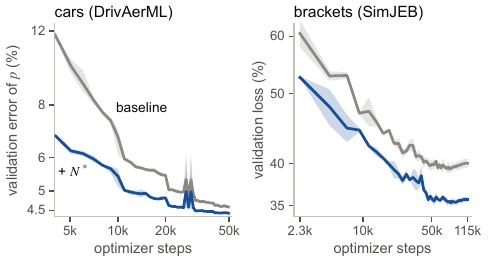}
  \caption{The validation error (cars) and loss (brackets) of both models along training (line: the mean of the
  seeds; band: their range). Left: cars,
  the released full split of DrivAerML, three seeds: the baseline closes most of the gap. Right: brackets, SimJEB,
  two seeds: the gap stays.}
  \label{fig:curves}
\end{figure}
On the released full split of DrivAerML (399 training cars), + \Nstar lowers the test error of the surface pressure
by 37\% after 5,000 optimizer steps, by 12\% after 20,000 and by 3\% at the end of the schedule (two seeds;
\cref{fig:teaser}).
With all three seeds the gain at the end of the schedule is 3.9\%, and on twice the schedule 1.7\%, which only one
seed of the three still shows; on the wall shear stress it goes from 2.1\% to 0.2\%.
With both models at three times the recipe's learning rate, the baseline's pressure error falls by 5.3\% and the
gain of + \Nstar is 1.3\% instead of 3.9\% (two seeds of the three show it); on the wall shear stress it is
0.6\%, and no seed shows it.

The same happens at every number of training cars that we trained on two schedules (\cref{tab:schedules}).
With 76 training cars the gain on the pressure is 13--14\% on the short schedule; on the long one it is 1\% on the
hard split, not separable from zero, and on the mild split the error of + \Nstar is 7\% higher.
With 13 cars it falls from 34\% to 18\% on the hard split and from 23\% to 5\% on the mild one, and what is left
holds on every seed.
With this few cars the baseline does not catch up within the schedules we ran, even at the larger learning rate,
where + \Nstar is still 12\% lower.

With 67 and 399 training cars + \Nstar reaches the validation errors of the second half of the baseline's
improvement 5.0 and 3.3 times sooner (the median over these levels).

\begin{figure}[t]
  \centering
  \includegraphics[width=\linewidth]{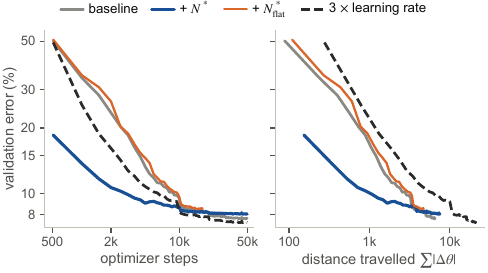}
  \caption{A three times larger learning rate does not give the speed-up of + \Nstar. The validation error (mean
  relative $L_2$ of pressure and wall shear stress) of four runs with 67 training cars, against optimizer steps
  (left) and against the distance their parameters have travelled, the summed norm of all updates (right).
  + \Nstar is ahead of the baseline early in both; the baseline ends lower. At three times the learning rate the
  baseline is ahead in steps and behind in distance. \Nflat stays on the baseline (its run covers the first
  17,786 of the 49,600 steps). One seed.}
  \label{fig:why}
\end{figure}
The speed-up is not that of a larger learning rate.
We logged every optimizer step on two smaller sets, 13 and 67 cars (\cref{fig:why} shows the 67).
There + \Nstar takes steps 0.8 to 1.5 times the size of the baseline's and reaches a given validation error 4.7 to
10 times sooner, whereas the baseline at three times the learning rate takes steps 2.6 to 5.3 times larger and reaches
it only 1.1 to 2.7 times sooner.
\Nflat, the same fifteen channels with nothing beyond the normal, stays on the baseline, so the speed-up needs the
shape information that \Nstar carries (\cref{sec:supp-lr}).

On the five released splits with 338 to 399 training cars the gain that is left at the end of the schedule
is 3.1 to 4.2\% on the pressure, on every seed, and it has a cost.
On the released scarce split (67 cars) the error of + \Nstar is 3.3\% higher, and 10\% higher than that of the
baseline at the larger learning rate.
The error of the drag coefficient is also higher with + \Nstar, on all six released splits (\cref{tab:main}) and
in seven of the ten rows of \cref{tab:schedules}.

\subsection{Inside hand-designed brackets a gain remains}
\label{sec:res-brackets}
\begin{table}[t]
\caption{Brackets: relative $L_2$ error of the displacement and of the von Mises stress over a design's nodes, in
percent ($\downarrow$): the mean over two seeds, then over the test designs; bold: the lowest. Every input is added
to the node position.}
\label{tab:brackets}
\centering
\footnotesize
\setlength{\tabcolsep}{4pt}
\begin{tabular}{@{}lrrrr@{}}
\toprule
 & \multicolumn{2}{c}{SimJEB} & \multicolumn{2}{c}{DeepJEB} \\
\cmidrule(lr){2-3}\cmidrule(l){4-5}
Input & displ. & stress & displ. & stress \\
\midrule
$s$, $\nabla s$ (control) & 34.5 & 43.3 & 4.05 & 27.0 \\
\Nflat & 35.2 & 43.5 & -- & -- \\
\Nstar & \textbf{29.3} & \textbf{37.3} & \textbf{3.76} & \textbf{25.3} \\
\bottomrule
\end{tabular}
\end{table}

\begin{figure}[t]
  \centering
  \includegraphics[width=\linewidth]{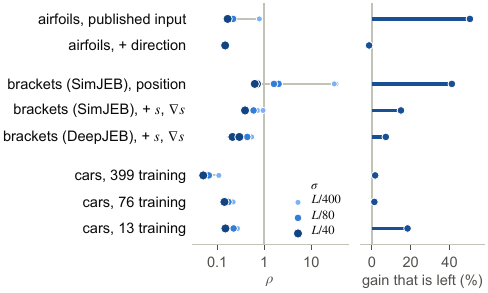}
  \caption{How much of \Nstar the baseline's input leaves undetermined ($\rho$, at the three scales of \Nfine,
  measured before any training; brackets at their surface and their interior nodes), next to the gain of + \Nstar
  that is left at the end of the longest schedule we ran, on the first quantity of each dataset. Rows that share a
  dataset differ only in the baseline's input or in the number of training cars. A baseline without the standard
  input can have $\rho$ above 1. Airfoils: our thickness split. Cars with 76 and 13: the hard split. Exact numbers:
  \cref{tab:rho-gain}.}
  \label{fig:rho}
\end{figure}
Inside SimJEB's brackets + \Nstar lowers the displacement error by 15\% and the stress error by 14\% against the
control with the signed distance and its gradient, on both seeds (\cref{tab:brackets}).

\Nflat, which has the channels and scales of \Nstar and no shape information beyond the standard input, is no better
than the control, and + \Nstar is 17\% and 14\% lower than \Nflat.
The gain therefore comes from shape information and not from the encoding.

In the validation loss the gain stays at 9 to 11\% from epoch 50 to the last epoch, 500, while the control reaches
its lowest validation loss at epochs 300 and 310 (\cref{fig:teaser,fig:curves}).
+ \Nstar reaches the control's best error 3.4 times sooner, and the control never reaches the best of + \Nstar.
Another learning rate does not close the gap: at three times the recipe's rate the two errors are 11\% lower (the
displacement on one seed of the two), and at a third of the rate 16\% and 15\% lower.

\Cref{fig:bracket} shows what \Nstar reads in such a part, whose thin walls are 2 to 3\,mm thick.
At $\sigma = L/400$ a point sees one wall; at $L/80$ and $L/40$ it sees both faces of a wall, or the next wall, and
the median coherence on the surface falls from 0.98 to 0.59 and 0.37.

On DeepJEB, a larger set of brackets made from SimJEB's by a generative model, + \Nstar lowers the two errors by 7\% and 6\% (two seeds).
Its runs still improve at their last epoch, so we cannot say whether that gain lasts.

\subsection{Cars against brackets: two explanations}
\label{sec:res-determined}
We attribute the difference between cars and brackets to how much of \Nstar the baseline's input leaves
undetermined, which $\rho$ measures on the data before any training (\cref{fig:rho}).
On the parametric shapes, once a point has the standard input, its position leaves little of \Nstar undetermined:
$\rho$ is 0.03--0.04 around the airfoils and 0.05--0.11 on the cars (released full splits).
On the brackets it is 0.39--0.94 on SimJEB and 0.19--0.54 on DeepJEB.

Two comparisons inside one dataset agree with this explanation (\cref{fig:rho}).
Around airfoils, giving the baseline the direction to the wall lowers the largest $\rho$ from 0.78 to 0.16, and
the gain of + \Nstar on $u_x$ from 50\% to none.
Inside SimJEB's brackets, giving the baseline the signed distance and its gradient lowers the largest $\rho$ from 33
to 0.94, and the gain on the displacement from 41\% to 15\%.

The 13-car set, however, is an exception.
Its $\rho$ is 0.15--0.27, close to the 0.14--0.22 of 76 cars, yet a gain of 18\% remains where 76 cars keep 1\%.
That gain is on the hard split, whose test cars leave the training range of every design parameter; on validation cars drawn
like the training cars, a better-tuned baseline matches + \Nstar.
An alternative explanation is therefore that a gain remains where the training designs do not cover the shapes the
model is asked about, because they are too few, as with 13 cars, or too varied, as SimJEB's 230 hand-designed
brackets may be; our runs do not separate the two.

\begin{figure}[t]
  \centering
  \includegraphics[width=\linewidth]{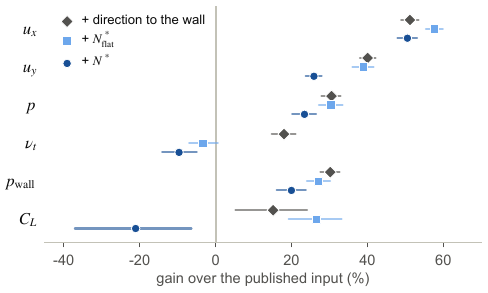}
  \caption{Airfoils, our thickness split: the gain over the published input when it is completed by the direction
  to the wall (the control), by \Nflat, or by \Nstar. Dots: the mean of two seeds; lines: 95\% intervals over the
  152 test cases. The direction alone gives as much as \Nstar or more, and \Nstar is below \Nflat on five
  quantities.}
  \label{fig:airfoil}
\end{figure}
\subsection{Airfoils: the gain of completing the standard input}
\label{sec:res-airfoils}
The published AirfRANS input has the distance to the wall at every node and the wall normal at wall nodes, but not
the direction to the wall at volume nodes.
Against that input + \Nstar lowers the error of $u_x$ on all five setups, by 14 to 51\%, and raises the errors of
several other quantities (\cref{fig:airfrans}).

On our thickness split the direction to the wall alone does as much or more: adding it to the published input
lowers the errors of $u_x$, $u_y$, $p$ and the wall pressure by 51\%, 40\%, 31\% and 30\% (\cref{fig:airfoil}).
Against that control + \Nstar is better on no quantity; it is level on $u_x$ and higher on the other five on both
seeds, and on the released full split it is higher on all six.
\Nflat is level with the control on four quantities, lower on $u_x$ and higher on the turbulent viscosity, while
+ \Nstar is higher than \Nflat on five of the six, so the higher errors come from what \Nstar reads beyond a flat
wall on these thicker airfoils.

\subsection{A second backbone}
\label{sec:res-checks}
GeoTransolver~\cite{adams2025geotransolver} learns multi-scale geometry features in a branch of its own.
On DrivAerML the gain of + \Nstar fades for it as well, from 19\% after 5,000 steps to 3\% at the end of the
schedule.
On SimJEB, where GeoTransolver is run on the node positions, + \Nstar with six scales lowers its displacement and
stress errors by 31\% and 22\% (two seeds).
This baseline does not have the standard input, so this is \Nstar against the position alone, not the comparison of
\cref{sec:res-brackets}.

\let\subsection\sharedsubsection
\ifbackbonetitleset\else
  \errmessage{main_arxiv.tex: the heading "A second backbone" was not found in sec_v5/4_results.tex, so the
  title of this version was not set}
\fi

ISLA is a transformer over the boundary of the fluid: every prediction point reads the boundary by attention, and
the model computes the point's signed distance and its direction itself, so its baseline has the standard input
by construction.
AeroZoo holds flows around seven families of shapes; there \Nstar goes to the boundary faces only
(\cref{sec:supp-isla}).
+ \Nstar lowers the velocity error by 5.7\% at the end of the one schedule we ran, on each of three seeds; the
gain on the pressure error is not separable from zero.
\newcommand{\extraparagraph}{%
  \sharedparagraph{Conditions other than the shape.}
  The choice between a fixed input and a learned one also exists for what varies besides the shape.
  When the parameters of an equation vary, they are appended to the input or shift the layers through a
  hypernetwork~\cite{jing2026fnox}; in meta-learning, a shared network is modulated for each case, by a
  hypernetwork that reads the parameters or by a code learned for the
  case~\cite{cho2023hyperlrpinn,jo2025pdefuncta,jing2026metasp}; and a graph of an equation's terms sets the codes
  of a shared physics-informed network through a graph hypernetwork~\cite{jing2026graphhyper}.
  In our experiments the conditions that vary, the inlet velocity around the airfoils and the load case of the
  brackets, are input channels of every model (\cref{sec:supp-details}); we did not compare other ways.\par}
\newif\ifextraparagraphset
\let\sharedparagraph\paragraph
\renewcommand{\paragraph}[1]{%
  \ifstrequal{#1}{How the inputs are evaluated.}{\extraparagraph\global\extraparagraphsettrue}{}%
  \sharedparagraph{#1}}
\section{Related work}
\label{sec:related}
We went through the geometry that neural simulators hand to a point in 76 works and library configurations.
In 45, at least one input channel is computed from a varying geometry by a fixed procedure, whether the work
proposes it, uses it by default or adds it in passing (\cref{sec:supp-audit}).
We order them by the settings of \cref{eq:form} (\cref{sec:supp-taxonomy}).

\paragraph{The standard input.}
Early surrogates on regular grids gave every cell a mask of the
body~\cite{thuerey2020airfoils,nie2020stressnet} or its signed
distance~\cite{guo2016cnn,bhatnagar2019cnn,ribeiro2020deepcfd,jacob2022vehicle}.
The distance is still given at the points of a volume and on latent
grids~\cite{bonnet2022airfrans,li2023gino,alkin2024upt,wu2024transolver,deng2024geoca,ranade2025domino,
duvall2021hypernet,he2024geomdeeponet,park2026pointdeeponet,physicsnemo}, and the normal on the
wall~\cite{bonnet2022airfrans,wu2024transolver,luo2025transolverpp,elrefaie2025carbench,nabian2024xmgn,
serrano2023infinity}; off the wall, points receive the direction or the vector to its closest
point~\cite{wu2024transolver,ranade2025domino,jessica2024fvf,lotzsch2022bvp,wang2024beno}.
All of these look at the body through a window that shrinks to zero.
Most later additions read more through the same window: the curvature and a tangent frame~\cite{zhang2026geoabc}, a profile of the distance
with one set length, such as a boundary-layer mask~\cite{catalani2025mario,yagoubi2025ml4cfd} or a smoothed
characteristic function~\cite{liu2023dafno}.

\paragraph{Finite scales.}
Few fixed inputs look further than the nearest wall.
GAOT gives its latent tokens statistics of the mesh points in a ball, at one to three radii~\cite{wen2025gaot};
GTF-Net a curvature proxy from the covariance of the surface points in a voxel~\cite{qi2026gtfnet}; Geo-NeW the
heat kernel signature at several diffusion times on 2D meshes~\cite{shaffer2026geonew}; and DoMINO
the vector to the centre of mass, the limit of a window that covers the whole body~\cite{ranade2025domino}.
\Nstar is the body's normal field smoothed at six scales and given to every point.
Reading a surface at several scales by fixed formulas is old in shape analysis: scale
space~\cite{koenderink1984structure,lindeberg1994scale}, integral invariants~\cite{pottmann2009integral}, heat
kernel signatures~\cite{sun2009hks} and local descriptors such as spin images~\cite{johnson1999spin,rusu2009fpfh}.

\paragraph{Sources with boundary conditions.}
Other inputs look at the part of the boundary where the problem sets a condition, and so carry more than the
shape: node types and boundary flags~\cite{pfaff2021meshgraphnets,lotzsch2022bvp,ribeiro2020deepcfd}, features of
a potential flow~\cite{fuchi2022multifidelity,jena2025bgnn}, harmonic coordinates between
boundary groups~\cite{shaffer2026geonew}, kernels around loads and supports~\cite{giannone2023dom}, and the fields
of a cheaper solve, an elasticity solve on the initial domain~\cite{nie2021topologygan,maze2023topodiff} or a flow
solve on a coarse mesh~\cite{belbuteperes2020cfdgcn}.

\paragraph{Outside the form.}
Thirty-five of the 45 works use only inputs of this form.
Eight add one that fits loosely or not at all: normals carried through a transport map~\cite{li2025otno},
landmark coordinates~\cite{helwig2024geompnn}, distances along rays~\cite{jessica2024fvf}.
Two give only the metrics of a body-fitted grid~\cite{chen2021aerofoils} or the spectrum of the mesh
graph~\cite{thumiger2026gist}.

\paragraph{Other fields.}
The same inputs appear outside aerodynamics and structural analysis, in works outside our counts.
The distance to the wall is given on grids for flow in porous media~\cite{santos2021msnet,zhou2021poresr}, around
buildings~\cite{vargiemezis2025urban} and over terrain~\cite{achermann2024windseer}, for heat
conduction~\cite{peng2020heat} and to an operator network~\cite{rabeh2025sdf}; distances along many directions are
given around buildings~\cite{qin2025flume}; and on artery walls each vertex receives its normal, the geodesic
distance to the inlet and averages over a ball, a fixed input at a finite scale~\cite{suk2024hemodynamics}.

\paragraph{Geometry learned inside the architecture.}
Other models learn the context from the points themselves.
Point-cloud and mesh networks work on the discretization~\cite{kashefi2021pointnet,baque2018geodesic,
pfaff2021meshgraphnets}; GINO~\cite{li2023gino}, DoMINO~\cite{ranade2025domino} and
FIGConvNet~\cite{choy2025figconvnet} encode the shape on latent grids, and Geo-FNO deforms it to
one~\cite{li2023geofno}; operator transformers attend over the points~\cite{hao2023gnot,wu2024transolver,
alkin2024upt}, GeoTransolver~\cite{adams2025geotransolver} with ball queries of the surface at several radii and
AB-UPT~\cite{alkin2025abupt} with a geometry branch that sees positions alone; GLOBE~\cite{sharpe2025globe} and
PCNO~\cite{zeng2025pcno} learn kernels from the boundary faces or over the point cloud; and neural fields code
functions on any geometry~\cite{serrano2023coral} or fit a code or triplanes to each
shape~\cite{catalani2024aeronef,chen2026tripnet}.

\paragraph{How the inputs are evaluated.}
Across the 48 model and dataset configurations of the 45 works, the fixed input is ablated in 18 and used without
an ablation in 23; the other seven are public recipes or could not be read.
The largest training set of a configuration has a median of 755 samples, and 31 of the 40 that
state it have at most 1,000.
Studies that measured a class of methods again under one protocol found the reported gains smaller than believed:
in metric learning~\cite{musgrave2020reality}, in generative adversarial networks~\cite{lucic2018gans} and, closest
to us, in machine-learned solvers of fluid equations, where weak baselines account for much of the reported
speed~\cite{mcgreivy2024weak}.
We ask the corresponding question of one geometry input.

\let\paragraph\sharedparagraph
\ifextraparagraphset\else
  \errmessage{main_arxiv.tex: the heading "How the inputs are evaluated." was not found in sec_v5/5_related.tex,
  so the paragraph of this version was not set}
\fi
\section{Discussion and limitations}
\label{sec:discussion}

\paragraph{What to do.}
Our measurements suggest an order of work on a new dataset.
(1)~Complete the standard input: around airfoils the direction to the wall alone lowered four of six errors by 30
to 51\%.
(2)~Tune the baseline: with 399 cars a three times larger learning rate gave Transolver 5.3\%, more than \Nstar
did.
(3)~Judge any further input along training, on a second schedule and on integrated quantities: on cars \Nstar
raised the error of the drag coefficient (\cref{sec:res-cars}).
In our runs the gain of \Nstar remained inside hand-designed parts, where $\rho$ was highest, and with 13
training cars on test cars outside the training range; with more cars it was a speed-up, 3 to 5 times in
optimizer steps.
\Nstar costs seconds to minutes per shape and 5 to 9\% per step on the cars, and its occupancy needs a closed
surface (\cref{sec:supp-practice}).
More training designs did more than the input: on the hard split 76 cars without \Nstar reach 9.67\% where 13
cars with it reach 13.84\% (\cref{tab:schedules}).

\paragraph{Limits.}
The main text tests one input, with one backbone and a second as a check; \cref{sec:supp-others} applies the same
protocol to our versions of six audited inputs.
Four sets of runs have one seed in the main text (\cref{sec:protocol}).
The audit shows only that earlier gains were not tested in this way.
Inputs that carry boundary conditions are outside our experiments.
That the gain lasts in brackets rests on one dataset, one split and one schedule; SimJEB on twice the schedule is
in \cref{sec:supp-details}.
$\rho$ goes with the outcome and is not a tested cause (\cref{sec:res-determined}).
The three scales of \Nfine were chosen after the six-scale results on our own two splits, those of
\cref{tab:schedules,fig:rho}.

\section{Conclusion}
\label{sec:conclusion}
Neural surrogates of simulations are routinely handed geometry inputs that are computed once, before training, and
each new input tends to arrive with the same evidence, an ablation in which the error at the end of training goes
down.
We wanted to know what such an ablation really shows.
Going through 45 earlier works, we found that most of their inputs are variations of one computation, and that none
of the works proposing an input had tested it on more than one training budget against a baseline with the complete
standard input, the surface normal and the distance to the wall.
So we ran that test ourselves, with multi-scale normal fields as a probe, because they ask the same two questions
as the standard input, only over neighbourhoods of several sizes.
What we found depended on the data.
For cars that are all morphs of one template, the probe made training three to five times faster, yet a longer
schedule or a better-tuned baseline closed almost all of the gap.
Inside hand-designed brackets, and with only 13 training cars and test cars beyond their range, the model with the
probe was still better when training ended.
Around airfoils the benefit disappeared once the baseline had the complete standard input.
We take two lessons from this for anyone who proposes or reviews a geometry input.
One is to compare it with a complete and well-tuned baseline, and to look along training as well as at its end;
this costs a few more runs, and for us it changed the conclusion.
The other is that a benchmark in which every design is a variation of one shape can make an input look more useful
than it is.
Whether an input helps on shapes a model has never seen is better judged where the designs truly differ.

\section*{Use of Language Models}
An LLM-based agent was used in this work.
The idea and the design of the experiments are the authors'; the agent was used to check the design for gaps.
The code is adapted from open-source code: the agent wrote the adaptations, and the authors reviewed and approved
them.
The agent also helped in the initial search of the related work, assisted in the code used to generate figures,
and helped to draft and edit the text, under the authors' review.
The authors take responsibility for all results in the paper.
{
    \small
    \bibliographystyle{ieeenat_fullname}
    \bibliography{main,arxiv_extra}
}

\clearpage
\onecolumn
\newlength{\suppcolw}\setlength{\suppcolw}{3.25in}
{\centering\Large\textbf{Appendix}\\\vspace{1.0em}\par}
\appendix
\section{How earlier work evaluates a fixed geometry input}
\label{sec:supp-audit}
\paragraph{Which works.}
The works come from an audit of precomputed geometry inputs in neural simulators.
It screened 76 works and library configurations found through benchmarks, libraries, citations and keyword searches,
and it included 45.
A work was included when a learned model predicts physical fields at points, cells, nodes or pixels; the geometry
varies between samples; and at least one input channel is computed from the geometry by a fixed procedure, in any
role.
Of these, 16 propose such an input as their contribution; 15 could be read in full; the full text of one was not available to us.
A work is recorded as proposing an input when the input is its contribution or a part of the model it proposes; as
using it by default when the input comes with the model, the benchmark or its loader; and as adding it when the
work brings it in as a further feature next to its contribution.
MARIO's boundary-layer mask~\cite{catalani2025mario} is of the last kind: its source introduces the mask as an
additional feature-engineered input of the model that is its contribution.
Inputs of this kind are among those that the introduction calls proposed.
\Cref{tab:works-a,tab:works-b} list the 45 works with what each gives a point, and \cref{tab:works-contrast} the
seven models that we list for contrast because their geometry context is learned.
Three works appear with two configurations, which gives 48 rows.

\paragraph{How the works were found.}
The search was run along four routes.\footnote{The search was run on 12 November 2026 and covers works available
by that date.}
(1)~Benchmarks: the models evaluated on ShapeNet-Car, DrivAerNet and DrivAerNet++, DrivAerML, AhmedML, AirfRANS, the
ML4CFD airfoil challenges, SimJEB, DeepJEB, the elasticity benchmark of Geo-FNO and topology-optimization
benchmarks, starting from each dataset paper's own baselines.
(2)~Libraries: the models and recipes shipped in PhysicsNeMo and in the Neural-Solver-Library, one row per data
loader, since the loader decides the input.
(3)~Citations of and by the works already found.
(4)~Web searches that combine one of signed distance, normal, curvature, wall distance, closest point, shortest
vector, thickness, heat kernel, harmonic, Laplace, potential flow, geodesic, visibility, ray with one of surrogate,
neural operator, graph network, flow field, stress field, varying geometry.
Only open-access sources were read, and a row counts as verified only when its input channels were read in the
work's full text or official code.
Of the 76 works and configurations met, 45 are included and 7 are the contrast models; 7 were excluded (positions
only, one geometry, scalar targets, an input given by the dataset rather than computed from the shape, or a source
that is neither a paper nor a released recipe); 17 could
not be verified in their full text and are not used.
The list is not exhaustive.

\paragraph{Works found after the audit.}
The audit's searches went through benchmarks and libraries of aerodynamics and structural analysis, and its 45 works
are on aerodynamics, structural parts and topology optimization.
A later search in other fields found eight works that meet the inclusion rule and were not among the 76 screened; we
read the passage that defines the input in seven of them and the abstract of the eighth.
They are not in any count of this paper.
Flow in porous media: the distance of a void voxel to the closest wall, at several resolutions~\cite{santos2021msnet}
or with a coarse-mesh velocity field~\cite{zhou2021poresr}.
Flow around buildings: a mask, the signed distance and its gradients~\cite{vargiemezis2025urban}; distances to the
buildings along many directions~\cite{qin2025flume}.
Wind over terrain: the distance to the terrain~\cite{achermann2024windseer}.
Heat conduction: the signed distance~\cite{peng2020heat} (abstract read).
Flow around three-dimensional objects: the signed distance, given to an operator network and compared with the
network without it~\cite{rabeh2025sdf}.
Blood flow on artery walls: the vertex normal, the geodesic distance to the inlet, and three outer products (of the
offsets to the neighbours, of their normals, and of the two) averaged over a ball~\cite{suk2024hemodynamics}; the
last is a fixed readout of order 2 at one finite scale, given to every vertex.
A general survey of machine learning for fluid dynamics~\cite{wang2024mlcfd} orders its field by the role of the
learned model, not by the model's inputs.

\paragraph{Coding scheme.}
The works were selected before the seven items below were set, and the items were fixed before the works were read
for them.
Each item is taken from the work's own text or code, for the experiment that bears on the input; what a work does
not state is recorded as not stated.
The codings of three of the 45 works were checked again in the full text and agreed.
(1)~Whether the work compares the model with and without the input on the same data.
(2)~Whether the model without the proposed input already has the standard input for its kind of point: the normal on a
surface; the distance to the wall and its direction in a volume; mask and signed distance on a grid.
(3)~Whether the comparison is reported only at the end of one training schedule, at several training lengths, or
along training.
(4)~How the learning rate of the model without the input was set.
(5)~How many runs stand behind the numbers.
(6)~The number of training designs.
(7)~Whether training time, curves or steps to a level are reported for both models.
Two rules were added during coding, before any count: a work with several comparisons counts as having the
standard input if any of them has it, the choice most favourable to the work; and
item~7 counts only numbers given for both models, since only those show whether the input speeds up training.

The counts are in \cref{tab:audit}, and \cref{tab:audit-works} gives the record of the 11 works that compare.
The audit records how each input was evaluated; \cref{sec:supp-others} runs six of
the inputs on our backbone and datasets.
Of the 11 comparisons:
\begin{itemize}
\item the two with the standard input in the baseline compare at the end of one schedule;
\item the one that compares along training, by training curves, gives its baseline a partial standard input and
uses one airfoil in its main experiments; the other that reports a training time for both models compares at the
end of one schedule;
\item seven state that both models share the optimizer settings, and three do not say how they were set.
\end{itemize}
Over all 45 included works the input is compared with and without in 18 of the 48 configurations and used without
such a comparison in 23; five are public recipes with no evaluation, and two could not be read.
Seven of the 18 belong to works that do not propose the input by the rule above (UPT, CarBench, MARIO in two
configurations, OTNO, Point-DeepONet, Geo-NeW); they were coded on the same items and are not in
\cref{tab:audit-works}: two have the complete standard input in the baseline, and six compare at the end of one
schedule.
Of the 40 configurations that state their number of training designs, taking each one's largest training set, the
median is 755 designs and 31 have 1,000 or fewer.

\begin{table*}[!htbp]
\caption{The 45 audited works, first part: what a point receives beyond its position. One row per model and dataset configuration (1 to 25 of 48). \emph{Points}: G regular grid, L latent grid or tokens, S surface, F fluid volume, V solid volume, D nodes of a two-dimensional domain. \emph{Role}: the work proposes the input, uses it by default, or adds it as a further feature; ``a part'': as one part of a proposed model; two roles belong to the inputs before and after the semicolon. \emph{Fit}: blank where every fixed input of the work is a special case of \cref{eq:form}; ``loose'' where at least one fits loosely or lies outside the form and the others fit; ``outside'' where all are outside. \emph{Ablated}: the work compares its model with and without the input; ``repository'': a public recipe with no evaluation; ``not read'': the full text was not available to us.}
\label{tab:works-a}
\centering
\resizebox{\linewidth}{!}{%
\begin{tabular}{@{}llp{9.4cm}lll@{}}
\toprule
Work, configuration & Points & Fixed geometry input a point receives & Role & Fit & Ablated \\
\midrule

CNN surrogate (Guo et al.)~\cite{guo2016cnn} & G & signed distance & proposed &  & not read \\
CNN surrogate (Bhatnagar et al.)~\cite{bhatnagar2019cnn} & G & signed distance & default &  & no \\
U-Net (Thuerey et al.)~\cite{thuerey2020airfoils} & G & mask of the airfoil & default &  & no \\
DeepCFD~\cite{ribeiro2020deepcfd} & G & signed distance; region labels & default &  & no \\
3D U-Net (Jacob et al.)~\cite{jacob2022vehicle} & G & signed distance & default &  & not read \\
GINO~\cite{li2023gino} & L & signed distance on the latent grid & proposed (a part) &  & no \\
UPT~\cite{alkin2024upt} & G & signed distance, as an option & added &  & yes \\
XAeroNet-V recipe~\cite{physicsnemo} & G & signed distance and its derivatives & default &  & repository \\
DAFNO~\cite{liu2023dafno} & G & smoothed characteristic function, a profile of the distance, in every layer & proposed &  & yes \\
AirfRANS baselines~\cite{bonnet2022airfrans} & F, S & distance to the airfoil; normal on the airfoil & default &  & no \\
Transolver, AirfRANS~\cite{wu2024transolver} & F, S & distance to the airfoil; normal on the airfoil & default &  & no \\
Transolver, ShapeNet-Car~\cite{wu2024transolver} & S, F & normal on the surface; off it, distance and direction to the closest surface vertex & default &  & no \\
3D-GeoCA~\cite{deng2024geoca} & S, F & signed distance; a normal vector to the boundary & default &  & no \\
Neural-Solver-Library, car loader & S, F & the channels of Transolver on ShapeNet-Car & default &  & repository \\
Transolver++~\cite{luo2025transolverpp} & S & normal; signed distance on one dataset & default &  & no \\
CarBench~\cite{elrefaie2025carbench} & S & normal; a signed distance channel in one ablation & default; added &  & yes \\
DoMINO, surface~\cite{ranade2025domino} & S & normal; normals of the nearest neighbours; vector to the centre of mass & default &  & no \\
DoMINO, volume~\cite{ranade2025domino} & F, L & signed distance; vector to the closest surface point; vector to the centre of mass & default &  & no \\
PhysicsNeMo transformer recipe, surface~\cite{physicsnemo} & S & normal & default &  & repository \\
PhysicsNeMo recipes, volume~\cite{physicsnemo} & F & signed distance; direction from the closest surface point & default &  & repository \\
GeoTransolver~\cite{adams2025geotransolver} & S, F & normal, signed distance (its ball queries are learned) & default &  & no \\
X-MeshGraphNet~\cite{nabian2024xmgn} & S & normal & default &  & no \\
AeroGraphNet recipe~\cite{physicsnemo} & S & normal, optional & default &  & repository \\
GeoMPNN~\cite{helwig2024geompnn} & F, S & distance, normal; coordinates in leading- and trailing-edge frames & default; proposed & loose & yes \\
MARIO~\cite{catalani2025mario} & F, S & signed distance, normal; a boundary-layer mask & added &  & yes \\
\bottomrule
\end{tabular}}
\end{table*}

\begin{table*}[!htbp]
\caption{The 45 audited works, second part (configurations 26 to 48 of 48). Columns as in \cref{tab:works-a}.}
\label{tab:works-b}
\centering
\resizebox{\linewidth}{!}{%
\begin{tabular}{@{}llp{9.4cm}lll@{}}
\toprule
Work, configuration & Points & Fixed geometry input a point receives & Role & Fit & Ablated \\
\midrule

MARIO, competition entry~\cite{yagoubi2025ml4cfd} & F & faded direction to the closest wall point; the boundary-layer mask & added &  & yes \\
INFINITY~\cite{serrano2023infinity} & F, S & distance; normal & default &  & no \\
Finite volume features~\cite{jessica2024fvf} & F & shortest vector to the boundary; directional integrated distance & proposed & loose & yes \\
CFD-GCN~\cite{belbuteperes2020cfdgcn} & F & signed distance; a coarse-mesh flow solve & default; proposed & loose & yes \\
B-GNN~\cite{jena2025bgnn} & S & inviscid pressure and local Reynolds number of a panel-method solution & proposed &  & yes \\
Elliptic input features~\cite{fuchi2022multifidelity} & F & potential and streamfunction of the potential flow & proposed &  & no \\
GTF-Net~\cite{qi2026gtfnet} & S & projections of the normal; a curvature proxy from the covariance of the points in a voxel & proposed &  & yes \\
GeoABC~\cite{zhang2026geoabc} & F, S & signed distance, normal, tangents, curvature, a near-wall window & proposed & loose & yes \\
GAOT~\cite{wen2025gaot} & L & statistics of the points in a ball: count, distances, centroid offset, covariance & proposed (a part) &  & yes \\
OTNO~\cite{li2025otno} & L & normals, or their cross product with those of a latent surface & added & loose & yes \\
Coordinate-based networks (Duvall et al.)~\cite{duvall2021hypernet} & F & minimum-distance function & default &  & no \\
Body-fitted-grid CNN (Chen and Thuerey)~\cite{chen2021aerofoils} & G & metrics of the grid mapping & proposed & outside & yes \\
GIST~\cite{thumiger2026gist} & S & spectral embedding of the mesh graph & proposed & outside & no \\
Geom-DeepONet~\cite{he2024geomdeeponet} & V & signed distance & proposed &  & no \\
Point-DeepONet~\cite{park2026pointdeeponet} & V & signed distance & default &  & yes \\
Graph network for boundary value problems~\cite{lotzsch2022bvp} & D & distance to the border, two components; a boundary flag & default &  & no \\
BENO~\cite{wang2024beno} & D & distances to the boundary; on it, distance to the centre & default &  & no \\
MeshGraphNets~\cite{pfaff2021meshgraphnets} & D, F & node type & default &  & no \\
Geo-NeW~\cite{shaffer2026geonew} & D & boundary labels; heat kernel signature; harmonic coordinates; signed distance & default & loose & yes \\
TopologyGAN~\cite{nie2021topologygan} & G & stress and strain energy of a solve on the initial domain & proposed & loose & yes \\
TopoDiff~\cite{maze2023topodiff} & G & strain energy and stress of a solve on the initial domain & default & loose & no \\
DOM~\cite{giannone2023dom} & G & kernels around the loads and the supports & proposed (a part) &  & yes \\
StressNet~\cite{nie2020stressnet} & G & geometry, loads and supports as image channels & default &  & no \\
\bottomrule
\end{tabular}}
\end{table*}

\begin{table*}[!htbp]
\caption{The seven contrast models: their geometry context is learned. A point receives raw geometry (positions; in GLOBE the boundary faces with their normals and areas, read by learned kernels; in PCNO a point density used as a quadrature weight) or a fitted code.}
\label{tab:works-contrast}
\centering
\resizebox{\linewidth}{!}{%
\begin{tabular}{@{}lll@{}}
\toprule
Model & What a point receives & Where the geometry context comes from \\
\midrule
AB-UPT~\cite{alkin2025abupt} & positions & a geometry branch read by attention \\
FIGConvNet~\cite{choy2025figconvnet} & cell centres & factorized implicit grids \\
GLOBE~\cite{sharpe2025globe} & positions relative to the boundary faces, their normals and areas & learned kernels from the boundary faces, at several reference lengths \\
TripNet~\cite{chen2026tripnet} & triplane features & triplanes fitted to an occupancy field of each car \\
Aero-Nef~\cite{catalani2024aeronef} & positions and a shape code & a code fitted to the signed distance field \\
Geo-FNO~\cite{li2023geofno} & positions & a learned deformation to a latent grid \\
PCNO~\cite{zeng2025pcno} & positions and a point-cloud density & learned integral operators \\
\bottomrule
\end{tabular}}
\end{table*}

\begin{table*}[!htbp]
\caption{The record behind \cref{tab:audit}: of the 16 works that propose a fixed geometry input, the 11 that compare their model with and without it. \emph{Standard input}: whether the model without the proposed input has the standard input for its kind of point; a work with several comparisons is given its most complete one. \emph{Compared}: at the end of one training schedule, or along training. \emph{Time or curves}: training time, curves or steps to a level reported for both models. Four works give no such comparison: GINO~\cite{li2023gino}, Elliptic input features~\cite{fuchi2022multifidelity}, GIST~\cite{thumiger2026gist} and Geom-DeepONet~\cite{he2024geomdeeponet}. The full text of one, CNN surrogate (Guo et al.)~\cite{guo2016cnn}, was not available to us.}
\label{tab:audit-works}
\centering
\footnotesize
\begin{tabular}{@{}llllll@{}}
\toprule
Work & Standard input & Compared & Learning rate & Runs & Time or curves \\
\midrule
DAFNO~\cite{liu2023dafno} & partial & end of one schedule & tuned for each model & error bars & yes \\
GeoMPNN~\cite{helwig2024geompnn} & partial & end of one schedule & same for both & 8 seeds & no \\
Finite volume features~\cite{jessica2024fvf} & partial & end of one schedule & same for both & not stated & no \\
CFD-GCN~\cite{belbuteperes2020cfdgcn} & partial & along training & not stated & not stated & yes \\
B-GNN~\cite{jena2025bgnn} & none & end of one schedule & same for both & error bars & no \\
GTF-Net~\cite{qi2026gtfnet} & complete & end of one schedule & not stated & not stated & no \\
GeoABC~\cite{zhang2026geoabc} & complete & end of one schedule & same for both & 3 seeds & no \\
GAOT~\cite{wen2025gaot} & none & end of one schedule & same for both & not stated & no \\
Body-fitted-grid CNN (Chen and Thuerey)~\cite{chen2021aerofoils} & none & end of one schedule & same for both & 5 seeds & no \\
TopologyGAN~\cite{nie2021topologygan} & none & end of one schedule & not stated & not stated & no \\
DOM~\cite{giannone2023dom} & none & end of one schedule & same for both & not stated & no \\
\bottomrule
\end{tabular}
\end{table*}

\FloatBarrier

\section{The inputs of earlier work, written in the form}
\label{sec:supp-taxonomy}
\Cref{tab:positioning} places the inputs of the 45 audited works in \cref{eq:form}; \cref{tab:positioning-short}
is its short version.
In 35 works every fixed input is a special case of the form.
Eight also give an input that fits loosely or not at all: a source that moves with the query point (Geo-NeW), a
nonlinear or vector-valued solve (TopologyGAN, TopoDiff, CFD-GCN), features carried over by a map between shapes
(OTNO), landmark coordinates (GeoMPNN), a distance integrated along rays (the finite volume features), or a tangent
frame with a confidence score (GeoABC, whose distance, normal and curvature are inside the form).
Two give only inputs tied to the mesh rather than to the shape, the metrics of a body-fitted grid and the spectrum of
the mesh graph.
These counts take the inputs that describe the shape.
Two of the 35 works also give a quantity that is not placed: DoMINO~\cite{ranade2025domino} the areas of a surface
cell and of its nearest neighbours, which describe the mesh, and B-GNN~\cite{jena2025bgnn} a local Reynolds number
measured from the stagnation point; with these outside the form the count would be 33.
One row needs a remark: the neighbourhood statistics of~\cite{wen2025gaot} include the vector from a point to the
centroid of the mesh points within a ball, a fixed readout of order 1 at a finite scale, given to latent tokens.

\begin{table*}[t]
\caption{Geometry inputs of earlier work as choices in \cref{eq:form}.
\emph{Source}: what is looked at. \emph{Kernel}: a free-space window (Gaussian or ball), or a diffusion or
solve confined to a domain. \emph{Order}: 0 value, 1 gradient, 2 second derivatives or moments; ``learned'': a
trained function of the same neighbourhood. \emph{Scales}: the window sizes used; $\sigma\to0$ is the limit of a
vanishing window and $\sigma\to\infty$ that of an unbounded one.
The audited works behind the rows are in \cref{tab:works-a,tab:works-b}; GLOBE, AB-UPT and the shape codes
belong to the contrast models of \cref{tab:works-contrast}, and the rows from shape analysis are not among the 45
works.}
\label{tab:positioning}
\centering
\footnotesize
\setlength{\tabcolsep}{4pt}
\begin{tabular}{@{}>{\raggedright\arraybackslash}p{3.0cm}>{\raggedright\arraybackslash}p{4.7cm}>{\raggedright\arraybackslash}p{2.3cm}>{\raggedright\arraybackslash}p{2.5cm}>{\raggedright\arraybackslash}p{2.2cm}>{\raggedright\arraybackslash}p{1.3cm}@{}}
\toprule
Geometry given to a point & Examples & Source & Kernel & Order & Scales \\
\midrule
\multicolumn{6}{@{}l}{\emph{A window that shrinks to zero (the standard input and additions to it) or grows without bound}} \\
Inside/outside mask & U-Net of Thuerey et al. & body & window & 0 & $\sigma\to0$ \\
Signed distance & grid surrogates since Guo et al., GINO, Transolver, DoMINO, Geom-DeepONet & body & window & 0 (inverted, \cref{eq:flat}) & $\sigma\to0$ \\
Surface normal & Transolver, DoMINO, GeoTransolver, X-MeshGraphNet & body & window & 1, direction & $\sigma\to0$ \\
Closest-point direction $\nabla s$ & Transolver (ShapeNet-Car), DoMINO, PhysicsNeMo recipes, shortest vector & body & window & 1, direction & $\sigma\to0$ \\
Curvature & GeoABC & body & window & 0 on the wall, first order in $\sigma$ & $\sigma\to0$ \\
A profile of the distance & boundary-layer mask (MARIO), smoothed characteristic function (DAFNO) & body & window & 0, through a profile with a set length & $\sigma\to0$ \\
Vector to the centre of mass & DoMINO & surface & window & 1 & $\sigma\to\infty$ \\
\midrule
\multicolumn{6}{@{}l}{\emph{Finite scales, fixed readout}} \\
Integral invariants & shape analysis & body & ball & 0, 2 & several \\
Heat kernel signature & shape analysis, Geo-NeW & a unit source at the point & confined to the surface or the domain & 0 & several \\
Local 3D descriptors & spin images, shape contexts, FPFH & surface points, normals & ball or cylinder & histogram & one \\
Neighbourhood statistics & GAOT & mesh points & ball & 0, 1, 2 & one to three \\
Covariance in a voxel & GTF-Net (curvature proxy) & surface points & box & 2 & one \\
\Nstar (ours) & & body & window & 0, 1 & six \\
\midrule
\multicolumn{6}{@{}l}{\emph{Finite scales, learned readout}} \\
Ball queries & GeoTransolver & surface points & ball & learned & several \\
Point convolutions on a latent grid & DoMINO & surface points & window & learned & several \\
Kernels from boundary faces & GLOBE & oriented surface & learned & learned & several reference lengths \\
None: attention to a geometry branch & AB-UPT & surface points & -- & learned & -- \\
\midrule
\multicolumn{6}{@{}l}{\emph{Sources with boundary conditions}} \\
Distance to the boundary, flags & mesh networks (L\"otzsch et al., BENO) & boundary nodes & window & 0, 1 & $\sigma\to0$ \\
Kernels around loads and supports & DOM & load and support points & window (radial kernel) & 0 & one \\
Potential-flow features & elliptic input features, B-GNN & wall, far field & confined to the fluid & 0, 1 & steady state \\
Harmonic coordinates & Geo-NeW & pairs of boundary groups & confined to the domain & 0 & steady state \\
Fields of a cheaper solve & TopologyGAN, TopoDiff (initial domain), CFD-GCN (coarse mesh) & loads, supports; wall, far field & elasticity or flow solve & 0, 1 & steady state \\
\midrule
\multicolumn{6}{@{}l}{\emph{Outside the form}} \\
Coordinates relative to landmarks & GeoMPNN & \multicolumn{4}{>{\raggedright\arraybackslash}p{9.1cm}@{}}{leading- and trailing-edge frames, polar angles} \\
Distances along rays & directional integrated distance & \multicolumn{4}{>{\raggedright\arraybackslash}p{9.1cm}@{}}{the first hit along a ray is not linear in the source} \\
Quantities of a mesh or of a fitted code & cell and grid metrics, mesh spectrum, shape codes & \multicolumn{4}{>{\raggedright\arraybackslash}p{9.1cm}@{}}{they describe a discretization or a per-shape fit, not an integral over the geometry} \\
\bottomrule
\end{tabular}
\end{table*}

\section{What \Nstar reads at a wall point}
\label{sec:supp-reads}

\begin{figure*}[t]
  \centering
  \includegraphics[width=\linewidth]{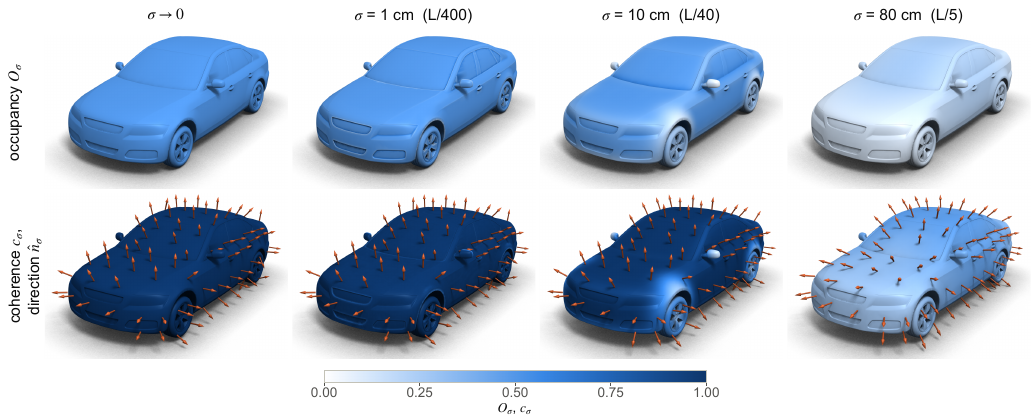}
  \caption{\Nstar on the wall of one DrivAerML car, from the standard input to a scale of a fifth of the reference
  length $L = 4$\,m. Top: the occupancy $O_\sigma$; bottom: the coherence $c_\sigma$ (at most 1 for any body; computed values above 1 are grid error and are drawn as 1),
  with the direction $\hat n_\sigma$ of the smoothed normals as arrows (unit directions; the arrow length carries no
  value). In the limit $\sigma\to0$ every smooth wall point has $O=1/2$, $c=1$ and its own normal: the standard input. At
  1\,cm \Nstar differs from it only at small parts; at 10\,cm wheel arches, mirrors and edges stand out; at 80\,cm
  the car is read as one body.}
  \label{fig:nstar-car}
\end{figure*}

\Cref{tab:closed} is \cref{tab:closed-short} of the main text with the remainders of the curved-wall row and its
form in 2D.
\Cref{fig:nstar-car} shows \Nstar on the wall of a car, and \cref{fig:nstar-domain} its three channels away from the wall, on a plane through a whole domain.

\begin{table}[h]
\caption{Occupancy and coherence at a wall point. $H$: mean curvature, positive where convex; $w$:
thickness of a slab; $d$: width of a gap to a parallel wall; $\alpha$: interior angle of a sharp edge. Exact for every
$\sigma$ on the ideal shape except the curvature row, which is of first order in $H\sigma$ (in 2D,
$\tfrac12-\kappa\sigma/(2\sqrt{2\pi})$ with $\kappa$ the curvature of the wall).}
\label{tab:closed}
\centering
\footnotesize
\renewcommand{\arraystretch}{1.3}
\setlength{\tabcolsep}{4pt}
\begin{tabular}{@{}lll@{}}
\toprule
Shape at the wall point & $O_\sigma$ & $c_\sigma$ \\
\midrule
flat wall & $\tfrac12$ & $1$ \\
curved wall ($H$) & $\tfrac12 - H\sigma/\sqrt{2\pi} + \mathcal{O}(\sigma^2)$ & $1 + \mathcal{O}(\sigma^2)$ \\
slab ($w$) & $\Phi(w/\sigma) - \tfrac12$ & $1 - e^{-w^2/2\sigma^2}$ \\
gap ($d$) & $\tfrac32 - \Phi(d/\sigma)$ & $1 - e^{-d^2/2\sigma^2}$ \\
sharp edge ($\alpha$) & $\alpha/2\pi$ & $\sin(\alpha/2)$ \\
\bottomrule
\end{tabular}
\end{table}

The occupancy at a wall point gives the curvature without differentiating normals; the coherence gives the thickness
of the part behind the wall, or the width of the gap in front of it, in units of $\sigma$; a sharp edge gives values
that do not change with $\sigma$, a smooth bend values that do.
For any body $c_\sigma\le1$, with equality on a flat wall: along a unit direction $e$, $\partial_e O_\sigma =
\int\chi\,\partial_e G_\sigma$ is at most $\int(\partial_e G_\sigma)^+ = 1/(\sqrt{2\pi}\,\sigma)$, the height of the
one-dimensional Gaussian.
Inside a slab $-w<z<0$, with $z$ the coordinate across it, the two faces cancel,
\begin{equation}
\begin{aligned}
  c_\sigma(z) &= \big|\,e^{-z^2/2\sigma^2} - e^{-(z+w)^2/2\sigma^2}\big|,\\
  O_\sigma(z) &= \Phi(-z/\sigma) - \Phi\big(-(z+w)/\sigma\big),
\end{aligned}
\label{eq:slab}
\end{equation}
so a point inside a part reads its thickness, where the signed distance gives only the distance to the nearer face.

\paragraph{What the computed inputs resolve.}
The values above are those of the exact fields.
On a sphere the computed occupancy deviates from its closed form by up to 0.011 at the grid spacing of the training
inputs (\cref{sec:supp-checks}).
The curvature term $H\sigma/\sqrt{2\pi}$ is below that where $\sigma$ is small against the radius of curvature: for
$\sigma = 1$\,cm and a radius of 1\,m it is 0.004.
At the finest scales the computed occupancy therefore resolves the curvature of tightly curved parts only.

\section{Derivations for \cref{sec:nesting}}
\label{sec:supp-proofs}
\paragraph{Notation.}
$\chi$ is the indicator of the body $\Omega\subset\mathbb{R}^m$ ($m=2$ or 3), $n$ the outward unit normal of its
wall $\partial\Omega$, $G_\sigma(x)=(2\pi\sigma^2)^{-m/2}e^{-|x|^2/2\sigma^2}$, $\Phi$ and $\varphi$ the standard
normal distribution function and density, and $Z$ a standard normal vector in $\mathbb{R}^m$.
$\delta_{\partial\Omega}$ is the surface measure of the wall,
$\int f\,\delta_{\partial\Omega}\,dx=\int_{\partial\Omega}f\,dA$ for continuous $f$.
Remainders are written $\mathcal{O}(\cdot)$; $O_\sigma$ is always the occupancy.
Smoothing is an expectation, $(G_\sigma*f)(x)=\mathbb{E}\,f(x+\sigma Z)$; in particular
$O_\sigma(x)=\Pr[\,x+\sigma Z\in\Omega\,]$.

\paragraph{The occupancy is a potential of the smoothed normals (\cref{eq:potential}).}
For a smooth test field $v$ of compact support the divergence theorem gives
$\int\chi\,\nabla\!\cdot v\,dx=\int_{\partial\Omega}v\cdot n\,dA$, that is,
$\nabla\chi=-n\,\delta_{\partial\Omega}$ as distributions.
Smoothing both sides,
\begin{equation}
  N_\sigma=G_\sigma*(n\,\delta_{\partial\Omega})=-\nabla(G_\sigma*\chi)=-\nabla O_\sigma .
\end{equation}
Written out, $N_\sigma(x)=\int_{\partial\Omega}G_\sigma(x-y)\,n(y)\,dA(y)$.
On a mesh, $n\,\delta_{\partial\Omega}$ is approximated by the sum $\sum_j a_j\,n_j\,\delta(x-c_j)$ over its
triangles $j$ (area $a_j$, centroid $c_j$, outward normal $n_j$).

\paragraph{Derivatives are moments (\cref{eq:moments}).}
For a measure $\mu$ and $u=G_\sigma*\mu$, differentiate under the integral with
$\nabla_xG_\sigma(x-y)=\sigma^{-2}(y-x)\,G_\sigma(x-y)$ and
$\nabla_x\nabla_xG_\sigma(x-y)=\big(\sigma^{-4}(y-x)(y-x)^{\top}-\sigma^{-2}I\big)\,G_\sigma(x-y)$:
\begin{equation}
\begin{aligned}
  \nabla u &= \frac{1}{\sigma^{2}}\int G_\sigma(x-y)\,(y-x)\,d\mu(y),\\
  \nabla\nabla u &= \frac{1}{\sigma^{4}}\int G_\sigma(x-y)\,(y-x)(y-x)^{\!\top}d\mu(y) - \frac{u}{\sigma^{2}}\,I .
\end{aligned}
\label{eq:moments}
\end{equation}
Orders 0, 1 and 2 say how much of the source lies within about $\sigma$ of the point, in which direction, and how it
is spread.
With $\mu=\chi\,dy$ the first line reads
\begin{equation}
  N_\sigma(x)=-\nabla O_\sigma(x)=\frac{1}{\sigma^{2}}\int_\Omega G_\sigma(x-y)\,(x-y)\,dy :
  \label{eq:supp-centroid}
\end{equation}
the smoothed normal points from the Gaussian-weighted centroid of the nearby material towards the point.

\paragraph{Flat wall (\cref{eq:flat}).}
Let $\Omega=\{x:\,s(x)<0\}$ with $s(x)=x\cdot n$ for a fixed unit vector $n$.
Then $s(x+\sigma Z)=s(x)+\sigma Z_n$ with $Z_n=Z\cdot n$ standard normal, so
$O_\sigma(x)=\Pr[Z_n<-s/\sigma]=\Phi(-s/\sigma)$.
Differentiating,
\begin{equation}
  N_\sigma=-\nabla O_\sigma=\frac{\varphi(s/\sigma)}{\sigma}\,\nabla s
  =\frac{e^{-s^2/2\sigma^2}}{\sqrt{2\pi}\,\sigma}\,\nabla s ,
\end{equation}
hence $\hat n_\sigma=\nabla s$ and $c_\sigma=\sqrt{2\pi}\,\sigma\,|N_\sigma|=e^{-s^2/2\sigma^2}$.
Since $\Phi$ is increasing, $s=-\sigma\,\Phi^{-1}(O_\sigma)$: one scale gives the signed distance back.

\paragraph{Every point: the limit $\sigma\to0$.}
At every point off the wall with a unique closest wall point, and at every smooth wall point,
\begin{equation}
  \lim_{\sigma\to0} -\sigma\,\Phi^{-1}\!\big(O_\sigma(x)\big) = s(x), \qquad \lim_{\sigma\to0} \hat n_\sigma(x) = \nabla s(x) .
  \label{eq:limit}
\end{equation}
Let $x$ lie outside the closed body, at distance $d=s(x)>0$ from it, with a unique closest point $p$, and let the
body contain a cone with apex $p$ (true for a piecewise smooth wall without cusps).
Write $O_\sigma(x)=\int_\Omega G_\sigma(x-y)\,dy$.
By Laplace's principle the integral is governed by the smallest distance,
$-2\sigma^2\log O_\sigma(x)\to d^2$; this is Varadhan's formula~\cite{varadhan1967heat} for the heat kernel of
free space.
Since $-2\log\Phi(-a)\sim a^2$ as $a\to\infty$, the number $a_\sigma=-\Phi^{-1}(O_\sigma(x))$ satisfies
$\sigma a_\sigma\to d$, which is the first limit.
For the second, \cref{eq:supp-centroid} gives $\hat n_\sigma(x)$ as the direction of $\mathbb{E}_\sigma[x-Y]$,
where $Y$ has a density proportional to $G_\sigma(x-y)$ on $\Omega$.
As $\sigma\to0$ this law concentrates at the unique minimizer $p$ of $|x-y|$, so the direction tends to
$(x-p)/d=\nabla s(x)$.
For $x$ inside the body, apply the argument to the complement: its occupancy is $1-O_\sigma$ and its smoothed
normal is $-N_\sigma$, which gives $-\sigma\,\Phi^{-1}(O_\sigma)\to-d=s(x)$ and again $\hat n_\sigma\to\nabla s$.

\paragraph{Smooth wall: the limit $\sigma\to0$ and the curvature row of \cref{tab:closed}.}
Let $p\in\partial\Omega$, with coordinates $(t,z)$ centred at $p$: $t\in\mathbb{R}^{m-1}$ in the tangent plane,
$z$ along $n(p)$.
Assume that within a distance $R$ of $p$ the wall is the graph $z=h(t)$ of a smooth function, the body lying below
it, and that no other part of the wall comes within $R$ of $p$. Then
\begin{equation}
  h(t)=-\tfrac12\,t^{\top}Wt+\mathcal{O}(|t|^3),
\end{equation}
where $W$ is the curvature matrix at $p$, symmetric and positive where the body is convex;
$\operatorname{tr}W=2H$ in 3D and $\operatorname{tr}W=\kappa$ in 2D.
Take $x=p+\xi\sigma\,n(p)$ with $\xi$ fixed.
Up to terms that are exponentially small in $R^2/\sigma^2$ (the part of space farther than $R$ from $p$),
\begin{align}
  O_\sigma(x)&=\Pr\big[\,\xi\sigma+\sigma Z_z<h(\sigma Z_t)\,\big]\nonumber\\
            &=\mathbb{E}\,\Phi\big(-\xi+h(\sigma Z_t)/\sigma\big)\nonumber\\
            &=\Phi(-\xi)-\varphi(\xi)\,\frac{\sigma\operatorname{tr}W}{2}+\mathcal{O}(\sigma^2),
  \label{eq:supp-occ}
\end{align}
because $h(\sigma Z_t)/\sigma=-\tfrac12\,\sigma\,Z_t^{\top}WZ_t+\mathcal{O}(\sigma^2)$ and
$\mathbb{E}\,Z_t^{\top}WZ_t=\operatorname{tr}W$.
The first term is the flat-wall value of \cref{eq:flat}; the correction is of order $\sigma\operatorname{tr}W$.
At $\xi=0$, with $\varphi(0)=1/\sqrt{2\pi}$, \cref{eq:supp-occ} is the curvature row:
$O_\sigma=\tfrac12-H\sigma/\sqrt{2\pi}$ in 3D and $\tfrac12-\kappa\sigma/(2\sqrt{2\pi})$ in 2D.

For the smoothed normals, the wall element at $(t,h(t))$ is $n\,dA=(-\nabla h(t),\,1)\,dt$, and $G_\sigma$
factorizes into the law of $\sigma Z_t$ and a Gaussian in $z$. With $\zeta=\xi-h(\sigma Z_t)/\sigma$,
\begin{equation}
  \sqrt{2\pi}\,\sigma\,N_\sigma(x)=\mathbb{E}\Big[\big(-\nabla h(\sigma Z_t),\,1\big)\,e^{-\zeta^2/2}\Big].
\end{equation}
Since $h(\sigma Z_t)=\mathcal{O}(\sigma^2)$ and $\nabla h(\sigma Z_t)=-\sigma WZ_t+\mathcal{O}(\sigma^2)$, the component along $n(p)$ is
$e^{-\xi^2/2}\,(1+\mathcal{O}(\sigma))$ and the tangential components are $\mathcal{O}(\sigma^2)$, since $\mathbb{E}\,WZ_t=0$.
So $\hat n_\sigma(x)\to n(p)=\nabla s(x)$ and $c_\sigma(x)\to e^{-\xi^2/2}$, the values of \cref{eq:flat}.
At $\xi=0$ the exponent is $-\zeta^2/2=-h^2/2\sigma^2=\mathcal{O}(\sigma^2)$, which gives $c_\sigma=1+\mathcal{O}(\sigma^2)$ and a direction
within $\mathcal{O}(\sigma^2)$ of the normal.

\paragraph{Slab and gap rows; \cref{eq:slab}.}
Let $\Omega=\{-w<z<0\}$. Then
$O_\sigma(z)=\Pr[-w<z+\sigma Z_z<0]=\Phi(-z/\sigma)-\Phi(-(z+w)/\sigma)$, and its gradient gives
\begin{equation}
  \sqrt{2\pi}\,\sigma\,N_\sigma(z)=\big(e^{-z^2/2\sigma^2}-e^{-(z+w)^2/2\sigma^2}\big)\,e_z ,
\end{equation}
the sum of the contributions of the face $z=0$ (normal $+e_z$) and of the face $z=-w$ (normal $-e_z$).
This is \cref{eq:slab}.
On the face $z=0$: $O_\sigma=\Phi(w/\sigma)-\tfrac12$ and $c_\sigma=1-e^{-w^2/2\sigma^2}$.
On the mid-plane $z=-w/2$ the two contributions cancel.
For two bodies $\{z<0\}$ and $\{z>d\}$ separated by a void of width $d$, the indicator is one minus that of the
slab $\{0<z<d\}$, so the occupancy is one minus the slab's and $N_\sigma$ changes sign: at the wall $z=0$,
$O_\sigma=\tfrac32-\Phi(d/\sigma)$ and $c_\sigma=1-e^{-d^2/2\sigma^2}$, and the direction still points out of the
body.

\paragraph{Edge row.}
Let $\Omega$ be a wedge of interior angle $\alpha\in(0,2\pi)$ with a straight edge, and $x$ a point of the edge.
The wedge is invariant under scaling about $x$ and the Gaussian is isotropic, so $O_\sigma(x)$ is the fraction of
directions that point into the wedge, $\alpha/2\pi$, for every $\sigma$.
Each face is a half-plane (in 2D, a ray) that starts at the edge and has a constant normal $n_i$.
Integrating $G_\sigma$ over a face, the coordinate along the edge integrates out and leaves
$\int_0^\infty(2\pi\sigma^2)^{-1}e^{-r^2/2\sigma^2}\,dr=(2\sqrt{2\pi}\,\sigma)^{-1}$.
Hence $\sqrt{2\pi}\,\sigma\,N_\sigma(x)=\tfrac12(n_1+n_2)$.
The two normals enclose the angle $|\pi-\alpha|$, so $c_\sigma=\cos(|\pi-\alpha|/2)=\sin(\alpha/2)$, and the
direction bisects them.
For $\alpha=\pi$ this is the flat wall.

\paragraph{Numerical check.}
\Cref{tab:checks} compares the closed forms with the code that makes the 2D training inputs, on polygons.
The deviations of the flat, slab and corner rows fall four to six times when the grid spacing is halved, as grid
errors do.
The deviation of the curved-wall row does not fall with the grid spacing; it is the remainder of the first-order
row on these polygons, whose curvature varies along the wall (on a circle the next
term, $(\kappa\sigma)^3/(16\sqrt{2\pi})$, is $2\times10^{-4}$ at the largest $|\kappa\sigma|$ tested, 0.21); the
fitted slope of $\tfrac12-O_\sigma$ against $\kappa\sigma$ is 0.1993, 0.1982
and 0.1955 at $\sigma=L/80$, $L/40$ and $L/20$, against $1/(2\sqrt{2\pi})=0.1995$.
On the flat wall the cosine between $\hat n_\sigma$ and $\nabla s$ is 1.000 at every tested point within
$3\sigma$ of the wall, at all six scales.
The gap row follows from the slab row by the complement and has no separate check.
The 3D code of the cars and brackets is not covered by this check; it is checked on a sphere in
\cref{sec:supp-checks}.

\begin{table}[t]
\caption{The closed forms of \cref{eq:flat} and \cref{tab:closed} against the 2D code that makes the training inputs.
Each cell: the maximum absolute deviation $|\text{computed}-\text{closed form}|$ of a channel (dimensionless,
between 0 and 1; lower is better), taken over the test points of the row and over the scales tested (flat wall: points across the wall, $L/400$ to
$L/20$; other rows: wall points, $L/80$, $L/40$, $L/20$).
The two columns are two grid spacings: $\sigma/2$ is that of the training inputs, $\sigma/4$ that of
\cref{fig:t1,fig:t2}.}
\label{tab:checks}
\centering
\small
\begin{tabular}{@{}llrr@{}}
\toprule
 & & \multicolumn{2}{c}{Max.\ abs.\ deviation ($\downarrow$)} \\
\cmidrule(l){3-4}
Shape & Channel & spacing $\sigma/2$ & spacing $\sigma/4$ \\
\midrule
flat wall & occupancy & 0.0052 & 0.0013 \\
                           & coherence & 0.0221 & 0.0053 \\
curved wall                & occupancy & 0.0050 & 0.0048 \\
slab, $w/\sigma$: 0.25--4 & occupancy & 0.0052 & 0.0013 \\
                           & coherence & 0.0466 & 0.0075 \\
corner, $\alpha$: $20^\circ$--$330^\circ$ & occupancy & 0.0043 & 0.0009 \\
                           & coherence & 0.0221 & 0.0053 \\
\bottomrule
\end{tabular}
\end{table}

\section{Checks of the closed forms}
\label{sec:supp-checks}
\begin{figure*}[t]
  \centering
  \includegraphics[width=\linewidth]{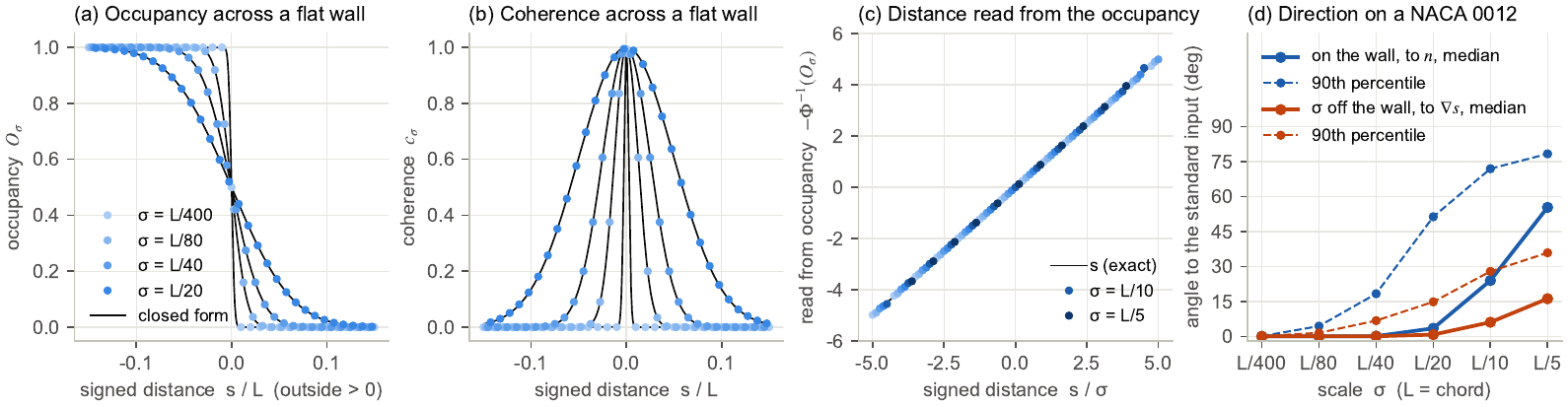}
  \caption{\textbf{The flat-wall values (\cref{eq:flat}) against the code that makes the 2D training inputs} (markers: computed, grid
  spacing $\sigma/4$, every fourth point drawn in (a) and (b) and every sixth in (c); black lines: closed form).
  (a) Occupancy across a flat wall, $O_\sigma=\Phi(-s/\sigma)$; as $\sigma\to0$ it becomes the inside/outside
  indicator.
  (b) Coherence across the same wall, $c_\sigma=e^{-s^2/2\sigma^2}$; as $\sigma\to0$ it marks the wall itself.
  Colours as in (a).
  (c) The signed distance read back from the occupancy of one scale, $s=-\sigma\,\Phi^{-1}(O_\sigma)$, at all six
  scales (colours as in (a), plus the two coarsest): within $0.1\sigma$ of the true distance up to $3.8\sigma$ from
  the wall or farther.
  (d) A measurement without a closed form, on a NACA 0012 airfoil with 400 wall points uniform in arc length: the
  angle between the \Nstar direction and the standard input, which is the wall normal $n$ at the wall points and $\nabla s$ at the same points moved a
  distance $\sigma$ outward.
  Median and 90th percentile over the 400 points; lower means closer to the standard input. $L$: chord.}
  \label{fig:t1}
\end{figure*}

\begin{figure*}[t]
  \centering
  \includegraphics[width=\linewidth]{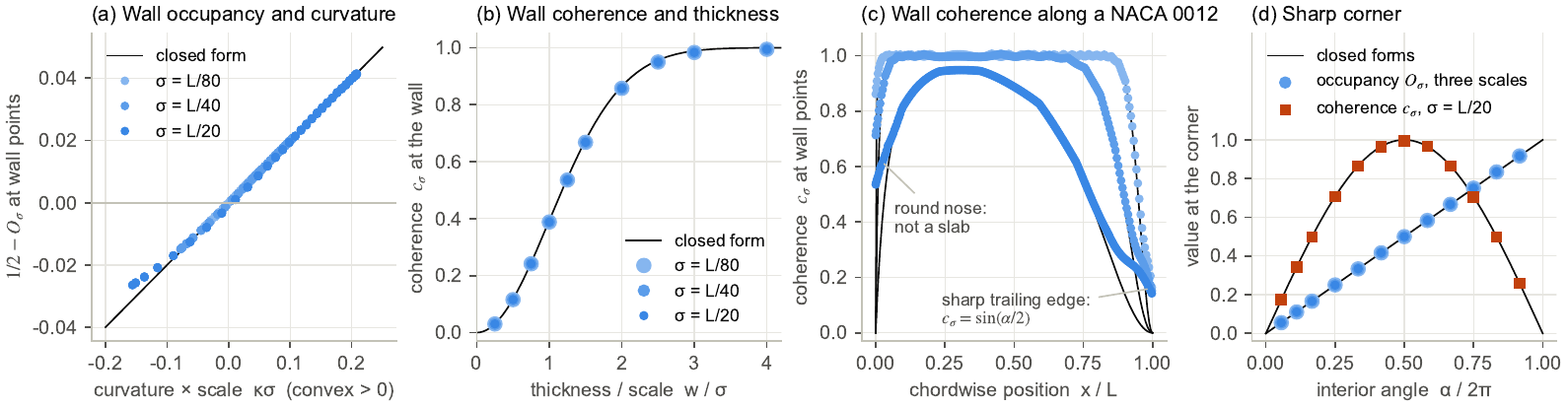}
  \caption{\textbf{The wall-point values (\cref{tab:closed}) against the same code} (markers: computed at
  $\sigma=L/80$, $L/40$, $L/20$, grid spacing $\sigma/4$; black lines: the closed forms, in their 2D version).
  (a) Wall occupancy on a closed curve with convex and concave parts, against curvature times scale:
  $\tfrac12-O_\sigma=\kappa\sigma/(2\sqrt{2\pi})$.
  (b) Wall coherence on slabs of thickness $w$: $c_\sigma=1-e^{-w^2/2\sigma^2}$, one curve for all scales.
  (c) Wall coherence along the upper side of a NACA 0012 airfoil; black lines: the slab formula evaluated with the
  local thickness, one line per scale. Colours as in (a). The formula holds over the middle of the chord and fails
  at the round nose.
  (d) A sharp corner of interior angle $\alpha$: $O_\sigma=\alpha/2\pi$ and $c_\sigma=\sin(\alpha/2)$ at every
  scale (the coherence is drawn at $\sigma=L/20$).}
  \label{fig:t2}
\end{figure*}

\Cref{fig:t1,fig:t2} compare the closed forms of \cref{eq:flat} and \cref{tab:closed} with the code that makes the
2D training inputs; the
maximum absolute deviation from the closed forms is 0.008 at grid spacing $\sigma/4$ and 0.05 at the spacing of the
training inputs, $\sigma/2$ (\cref{tab:checks}).
Three further checks cover the inputs as used in training, at spacing $\sigma/2$.
(1)~In 2D against a sum without a grid: on three AirfRANS cases the training values differ from a direct sum over
the curve by at most 0.043 in coherence and 0.0074 in occupancy, and by about $10^{-3}$ on average.
(2)~In 3D against a closed form: on a sphere, with the occupancy of a ball under a Gaussian and
$c_\sigma = \sqrt{2\pi}\,\sigma\,|\partial_r O_\sigma|$, the code of the cars and brackets deviates by at most
0.027 in coherence and 0.011 in occupancy over the six scales, outside, on and inside the surface (0.0061 and
0.0031 at spacing $\sigma/4$).
(3)~In 3D against a sum without a grid: at 300 points of each of two cars, two SimJEB designs and one DeepJEB
design, the training values differ from a direct sum over the triangles by at most 0.043 in coherence and 0.0084 in
occupancy.

\section{Learning-rate checks}
\label{sec:supp-lr}

\paragraph{Logged runs.}
On two DrivAerML sets (the hard split with 13 training cars and the released scarce split with 67), every optimizer
step of five runs was logged, on two seeds: Transolver at the recipe's learning rate ($10^{-3}$), which is the
baseline of this appendix, at three times and at a third of that rate, +~\Nfine, and +~\Nflat, whose fifteen
channels on a surface are, at each of the three scales, the normal and two constants.
They are trained separately from the runs in the tables of \cref{sec:supp-details}, with the same recipe and seeds.
The 67-car \Nflat runs are compared over their first 17,786 of 49,600 steps, where the first seed's run was stopped.
The main text gives the numbers of the first seed; here every run is compared with the baseline of its own seed.

\begin{figure}[h]
  \centering
  \includegraphics[width=\suppcolw]{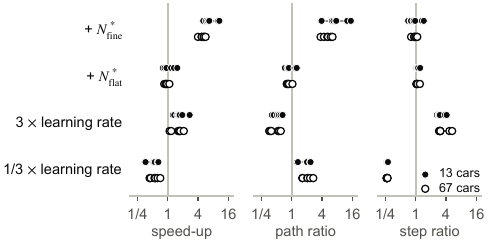}
  \caption{The speed-up to a given validation error as the product of two ratios against the baseline at the
  recipe's learning rate: how much shorter the path through parameter space is (the summed length of all optimizer
  steps), and how much larger the mean step is (above 1: faster, a shorter path, a larger step). Each point is one
  level of the validation error on one car set (filled: 13 training cars; open: 67) and one of the two seeds.
  +~\Nfine shortens the path with a mean step 0.7 to 1.5 times the baseline's; a larger learning rate enlarges the
  step on a longer path; a third of the rate is slower on a shorter path; \Nflat stays near 1 in all three.}
  \label{fig:split}
\end{figure}

\paragraph{The split of the speed-up.}
$S(E)$ is the first step at which a run's best validation error so far reaches the level $E$, and $\ell(E)$ the summed
norm of all its parameter updates up to that step.
The speed-up against the baseline is
$S_{\mathrm{base}}/S_{\mathrm{run}} = (\ell_{\mathrm{base}}/\ell_{\mathrm{run}})\times(\bar\ell_{\mathrm{run}}/\bar\ell_{\mathrm{base}})$,
with $\bar\ell = \ell/S$ the mean update norm per step: a path ratio times a step ratio, an identity that holds for
any two runs.
+~\Nfine reaches a level 4 to 11 times sooner with steps about the size of the baseline's (0.7 to 1.5 times), so
its path is shorter; three times the learning rate takes steps 2.6 to 5.3 times the baseline's and reaches a level
1.1 to 2.7 times sooner, on a longer path.
+~\Nflat stays near the baseline: 0.8 to 1.5 times as soon, with steps 1.0 to 1.2 times as large.
On a car surface \Nflat is the normal and constants, so these runs rule out the added channels and the repeated
normal as the source of the speed-up.
They do not rule out an input that varies over the surface and adds little: the vector to the centre of mass,
which the baseline's input determines almost completely, is ahead of the baseline by 14\% after 5,049 steps with
399 cars, against 37\% for +~\Nfine (\cref{tab:audited-cars}).
These ranges are over the two sets, the two seeds and the levels 0.5, 0.8, 0.9 and 1 of the baseline's improvement
that a run reaches (\cref{tab:split}: two levels; \cref{fig:split}: every level).

\begin{figure*}[t]
  \centering
  \includegraphics[width=\linewidth]{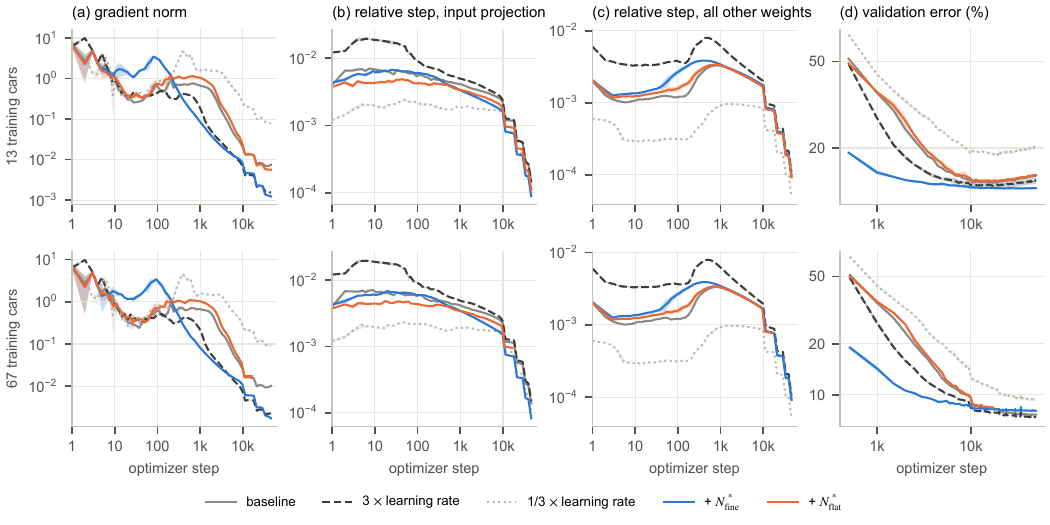}
  \caption{Every optimizer step of the five runs on the two car sets, two seeds, on logarithmic axes: a line is
  the mean of the two seeds and the band around it spans them. (a)~Gradient norm of all parameters.
  (b)~Relative step of the input projection, the norm of its update over the norm of its weights. (c)~The same for
  all other weights. In (a) to (c) a point is the median over a bin of steps, the bins equally wide in the logarithm
  of the step. (d)~Validation error, the mean relative $L_2$ of pressure and wall shear stress, from the second
  validation on. The drops at 10, 20, 30 and 40 thousand steps are the halvings of the learning rate. The relative
  step of (b) and (c) is the norm of an update, whose mean is the step of \cref{fig:split}, divided by the norm of the weights, which grows with
  the learning rate. With 67 cars the \Nflat line ends at step 17,786, where its first seed was stopped.}
  \label{fig:optdyn}
\end{figure*}

\paragraph{Along training.}
\Cref{fig:optdyn} gives the gradient norm, the relative step and the validation error along training, and
\cref{fig:why} of the main text the 67-car validation errors of the first seed against the step and against $\ell$.
The gradient norm of +~\Nfine is larger than the baseline's in the first 300 steps (1.9 to 7.1 times) and smaller
afterwards (0.07 to 0.41 times), while the norm of its updates is 1.2 to 2.5 times the baseline's at first and 1.1
to 1.3 times afterwards; at three times the learning rate the update norm is 2.9 to 3.5 times the baseline's
throughout.
Each number is the run's median over a window of steps divided by the baseline's median over the same window, on
both car sets and both seeds; the step ratio of the split divides each run's mean up to its own $S$ and need not
lie in these ranges.
After the first 7,000 steps the gradient norm at three times the learning rate is as far below the baseline's as
that of +~\Nfine, 0.23 to 0.25 against 0.24 to 0.27 times; the two runs differ in the update norm and in the path.
Panels (b) and (c) of \cref{fig:optdyn} show the update norm divided by the norm of the weights.
At three times the learning rate the weights grow to 2.7 to 3.1 times the baseline's after the first 7,000 steps,
so this relative step is then 1.0 to 1.2 times the baseline's.
The relative step of the input projection of +~\Nfine is lower than the baseline's.

\paragraph{The speed-up quoted in the main text.}
The 5.0 and 3.3 times of \cref{sec:res-cars} use the same $S(E)$ on the runs of \cref{sec:supp-details}: 67
training cars at 49,600 steps (two seeds) and 399 cars at 99,000 steps (three seeds).
The levels $E$ are 100 fractions, from 0.5 to 0.995, of the baseline's improvement from its first validation error
to its best.
At each level $S_{\mathrm{base}}/S_{\mathrm{run}}$ is the geometric mean over the seeds, and the number quoted is the
median over the levels: 4.98 with 67 cars (quartiles 4.73 and 5.11) and 3.27 with 399 (3.21 and 3.42).
$S$ is interpolated in the logarithm of the step between two validations.

\begin{table}[h]
\caption{The speed-up to a validation level and its two factors, against Transolver at the recipe's learning rate
of the same seed (above 1: faster, a shorter path, larger steps). Levels: half of the way and nine tenths of the way
from the baseline's first validation error to its best. Two seeds.}
\label{tab:split}
\centering
\footnotesize
\setlength{\tabcolsep}{3.2pt}
\begin{tabular}{@{}rlrrrrrrr@{}}
\toprule
 & & & \multicolumn{2}{c}{Speed-up} & \multicolumn{2}{c}{Path ratio} & \multicolumn{2}{c}{Step ratio} \\
\cmidrule(lr){4-5}\cmidrule(lr){6-7}\cmidrule(l){8-9}
Cars & Run & Seed & 0.5 & 0.9 & 0.5 & 0.9 & 0.5 & 0.9 \\
\midrule
13 & + \Nfine & 0 & 9.99 & 6.57 & 12.60 & 6.71 & 0.79 & 0.98 \\
 &  & 1 & 10.57 & 5.75 & 14.88 & 6.29 & 0.71 & 0.91 \\
 & + \Nflat & 0 & 1.33 & 0.95 & 1.19 & 0.88 & 1.12 & 1.08 \\
 &  & 1 & 1.17 & 0.87 & 1.13 & 0.82 & 1.03 & 1.06 \\
 & $3\times$ learning rate & 0 & 1.35 & 1.95 & 0.51 & 0.66 & 2.64 & 2.96 \\
 &  & 1 & 1.26 & 1.67 & 0.44 & 0.56 & 2.86 & 3.01 \\
 & $1/3\times$ learning rate & 0 & 0.63 & 0.36 & 2.32 & 1.33 & 0.27 & 0.27 \\
 &  & 1 & 0.65 & 0.36 & 2.37 & 1.27 & 0.28 & 0.28 \\
\addlinespace
67 & + \Nfine & 0 & 5.63 & 4.70 & 5.97 & 4.36 & 0.94 & 1.08 \\
 &  & 1 & 5.23 & 3.97 & 6.44 & 3.74 & 0.81 & 1.06 \\
 & + \Nflat & 0 & 0.97 & 0.94 & 0.80 & 0.88 & 1.21 & 1.06 \\
 &  & 1 & 1.08 & 0.92 & 1.04 & 0.88 & 1.04 & 1.04 \\
 & $3\times$ learning rate & 0 & 1.09 & 1.72 & 0.36 & 0.56 & 3.03 & 3.09 \\
 &  & 1 & 1.18 & 1.74 & 0.39 & 0.56 & 3.01 & 3.08 \\
 & $1/3\times$ learning rate & 0 & 0.63 & 0.44 & 2.32 & 1.62 & 0.27 & 0.27 \\
 &  & 1 & 0.71 & 0.46 & 2.68 & 1.65 & 0.27 & 0.28 \\
\bottomrule
\end{tabular}
\end{table}

\paragraph{Test errors at the larger learning rate.}
Three times the recipe's rate lowers the baseline's pressure error by 7.6\% with 13 training cars and by 4.0\% with
67 (means of two seeds).
With 13 cars +~\Nfine is 11 to 12\% below that baseline, whichever of the two rates +~\Nfine is trained at.
With 67 cars it is 9\% above that baseline at the recipe's rate and 5\% above it at the larger rate.
All four differences hold on both seeds; the main text gives the first seed at the recipe's rate, 12.4\% and
10.1\%.
The larger rate lowers the error of +~\Nfine itself by 4.0\% with 67 cars and leaves it unchanged with 13.
With 13 cars +~\Nfine is 20\% lower than +~\Nflat.
On the nine validation cars of the 13-car set, the lowest validation error (the mean of the pressure and wall shear
stress errors) on the two seeds is 12.9\% and 13.9\% for the baseline at the larger rate, 12.9\% and 13.1\% for
+~\Nfine at the recipe's rate, and 12.5\% and 12.7\% for +~\Nfine at the larger rate.
The baseline at the larger rate thus equals +~\Nfine at the recipe's rate on one seed of the two, and with both
at the larger rate +~\Nfine is the lower on both; these are minima of single runs on nine cars.

\paragraph{Both models at the larger rate, cars.}
On the released full split of DrivAerML both models were also trained at three times the recipe's rate, on three
seeds (\cref{tab:lr-cars}).
Both improve and the gap narrows: the baseline's pressure error falls by 5.3\% on the mean of the seeds (2.9 to
7.3\% on each), and the gain of +~\Nfine from 3.9\% to 1.3\%, above zero on two of the three seeds (0.2\%, 1.8\% and
1.9\%).
On the wall shear stress no gain is left (0.6\%, above zero on no seed), and on the validation cars the two models
are level on every seed, at 5.70 to 5.72\%.

\begin{table}[t]
\caption{DrivAerML, released full split: relative $L_2$ error of the surface pressure over all surface cells, in
percent ($\downarrow$), the mean over the 50 test cars, at the recipe's learning rate ($10^{-3}$) and at three times
it, per seed and on the mean of the three seeds; bold: the lower of a pair. Each run at its best-validation
checkpoint.}
\label{tab:lr-cars}
\centering
\footnotesize
\setlength{\tabcolsep}{4pt}
\begin{tabular}{@{}lrrrr@{}}
\toprule
 & \multicolumn{2}{c}{Recipe's rate} & \multicolumn{2}{c}{$3\times$ rate} \\
\cmidrule(lr){2-3}\cmidrule(l){4-5}
Seed & base. & + \Nfine & base. & + \Nfine \\
\midrule
0 & 4.45 & \textbf{4.30} & 4.20 & \textbf{4.19} \\
1 & 4.38 & \textbf{4.27} & 4.25 & \textbf{4.18} \\
2 & 4.51 & \textbf{4.25} & 4.19 & \textbf{4.11} \\
\addlinespace
mean & 4.45 & \textbf{4.28} & 4.21 & \textbf{4.16} \\
\bottomrule
\end{tabular}
\end{table}

\paragraph{Three rates, brackets.}
On SimJEB the control and +~\Nfine were trained at a third of the recipe's rate, at the recipe's rate and at three
times it, on two seeds (\cref{tab:lr-brackets}).
The stress gain stays at every rate, on both seeds.
The displacement gain stays at a third of the recipe's rate and at the recipe's rate; at three times it one seed
of the two does not separate the models (14\% and 8\%).
The gains are 14 to 17\% on each seed at a third of the recipe's rate and 11\% on the two-seed mean at three times
it.

\begin{table}[t]
\caption{SimJEB at three learning rates (a third of, one and three times the recipe's $1.25\times10^{-4}$): relative
$L_2$ error of the displacement and of the von Mises stress over a design's nodes, in percent ($\downarrow$), the
mean over the 77 test designs, per seed; bold: the lower of a pair. Each run at its best-validation checkpoint.}
\label{tab:lr-brackets}
\centering
\footnotesize
\setlength{\tabcolsep}{4pt}
\begin{tabular}{@{}lrrrrr@{}}
\toprule
 & & \multicolumn{2}{c}{Displacement} & \multicolumn{2}{c}{Stress} \\
\cmidrule(lr){3-4}\cmidrule(l){5-6}
Rate & Seed & control & + \Nfine & control & + \Nfine \\
\midrule
$1/3\times$ & 0 & 35.4 & \textbf{29.8} & 44.4 & \textbf{37.9} \\
 & 1 & 35.8 & \textbf{29.8} & 44.5 & \textbf{38.4} \\
\addlinespace
$1\times$ & 0 & 34.8 & \textbf{29.0} & 43.9 & \textbf{37.3} \\
 & 1 & 34.3 & \textbf{29.7} & 42.8 & \textbf{37.4} \\
\addlinespace
$3\times$ & 0 & 32.3 & \textbf{27.7} & 41.4 & \textbf{37.2} \\
 & 1 & 32.2 & \textbf{29.8} & 42.5 & \textbf{37.4} \\
\bottomrule
\end{tabular}
\end{table}

\section{A second backbone}
\label{sec:supp-backbone}
GeoTransolver~\cite{adams2025geotransolver} reads the surface around a point at several radii in a branch of its
own.
We ran it with and without \Nstar on the cars and on SimJEB.

\paragraph{Cars.}
On the released full split of DrivAerML, GeoTransolver (6 layers of width 128, 8 heads, 256 slices, ball queries at
six radii from 1\,cm to 5\,m; 7.1M parameters) was trained with the optimizer settings of its recipe, a learning
rate of $3\times10^{-3}$ divided by 10 at every fifth of training, for the 49,500 steps of the released schedule and
evaluated at five checkpoints along training, on two seeds (\cref{tab:backbone-cars}).
\Nfine is appended to each cell's own input before the input projection; the ball queries and the geometry branch
do not receive it.
At the selected checkpoints the pressure gain of +~\Nfine is 2.8\% and 2.2\% on the two seeds, above zero on both
(Transolver: 3.3\% and 2.4\%).
Along training it is larger: 11\% and 18\% after 9,999 steps and 4\% on both seeds after 19,899.
At the first checkpoint, after 5,049 steps, the two seeds differ: 19\% on the first, the value of
\cref{sec:res-checks}, and 0.6\% on the second, not separable from zero.
Transolver has 40\% and 34\% there, with a baseline that is higher than GeoTransolver's (10.1\% and 9.29\% against
7.41\% and 7.08\%).
On the wall shear stress the two seeds agree: 20\% and 18\% after 5,049 steps, and 1.6\% and 1.4\% at the selected
checkpoints, above zero on both.
The drag error at the selected checkpoints is higher with +~\Nfine on the first seed (1.06 against 0.77\%) and not
separable on the second (0.86 against 0.84\%).

\begin{table}[t]
\caption{DrivAerML, released full split, along training: relative $L_2$ error of the surface pressure over all
surface cells, in percent ($\downarrow$), the mean over the 50 test cars, for GeoTransolver and for Transolver with
and without \Nfine, per seed; bold: the lower of a pair. Last row: each run at its best-validation checkpoint.}
\label{tab:backbone-cars}
\centering
\footnotesize
\setlength{\tabcolsep}{4pt}
\begin{tabular}{@{}rrrrrrrrr@{}}
\toprule
 & \multicolumn{4}{c}{GeoTransolver} & \multicolumn{4}{c}{Transolver} \\
\cmidrule(lr){2-5}\cmidrule(l){6-9}
 & \multicolumn{2}{c}{seed 0} & \multicolumn{2}{c}{seed 1} & \multicolumn{2}{c}{seed 0} & \multicolumn{2}{c}{seed 1} \\
\cmidrule(lr){2-3}\cmidrule(lr){4-5}\cmidrule(lr){6-7}\cmidrule(l){8-9}
Steps & base. & + \Nfine & base. & + \Nfine & base. & + \Nfine & base. & + \Nfine \\
\midrule
5{,}049 & 7.41 & \textbf{6.00} & 7.08 & \textbf{7.04} & 10.1 & \textbf{6.10} & 9.29 & \textbf{6.10} \\
9{,}999 & 5.91 & \textbf{5.25} & 6.32 & \textbf{5.21} & 6.88 & \textbf{4.88} & 6.89 & \textbf{5.53} \\
19{,}899 & 4.52 & \textbf{4.33} & 4.50 & \textbf{4.34} & 5.33 & \textbf{4.66} & 5.21 & \textbf{4.57} \\
29{,}799 & 4.41 & \textbf{4.28} & 4.41 & \textbf{4.30} & 4.76 & \textbf{4.42} & 4.65 & \textbf{4.37} \\
39{,}699 & 4.40 & \textbf{4.28} & 4.39 & \textbf{4.29} & 4.52 & \textbf{4.34} & 4.46 & \textbf{4.31} \\
\addlinespace
selected & 4.40 & \textbf{4.28} & 4.39 & \textbf{4.29} & 4.45 & \textbf{4.30} & 4.38 & \textbf{4.27} \\
\bottomrule
\end{tabular}
\end{table}

\paragraph{Brackets.}
On SimJEB both backbones were run on the node positions alone, without the standard input, and with \Nstar at six
scales added, on two seeds (\cref{tab:backbone-brackets}); the gains here are over the position alone and are
larger than those of \cref{sec:res-brackets}.
GeoTransolver has the same size and radii there, with the coordinates scaled so that the bracket length $L$ maps to
the 4\,m of the cars, and the bracket recipe of Transolver unchanged.
+~\Nstar lowers the errors of GeoTransolver by 31\% on the displacement and 22\% on the stress, on both seeds, and
those of Transolver by 42\% and 29\%.
From the positions alone GeoTransolver is 20\% and 10\% lower than Transolver; with \Nstar the two are not
separable.

\begin{table}[t]
\caption{SimJEB, two backbones run on the node positions, with and without \Nstar at six scales: relative $L_2$
error of the displacement and of the von Mises stress over a design's nodes, in percent ($\downarrow$): the mean
over two seeds, then over the 77 test designs; bold: the lowest of a column.}
\label{tab:backbone-brackets}
\centering
\footnotesize
\setlength{\tabcolsep}{4pt}
\begin{tabular}{@{}lrr@{}}
\toprule
Model & displ. & stress \\
\midrule
Transolver & 49.9 & 52.6 \\
Transolver + \Nstar & 28.8 & 37.3 \\
\addlinespace
GeoTransolver & 40.0 & 47.3 \\
GeoTransolver + \Nstar & \textbf{27.5} & \textbf{37.1} \\
\bottomrule
\end{tabular}
\end{table}

\section{Training details and per-seed results}
\label{sec:supp-details}

\paragraph{Statistics.}
The gain is $1-\bar E_{\text{+\Nstar}}/\bar E_{\mathrm{baseline}}$, with $\bar E$ the mean error over the test
designs.
Its 95\% interval is the percentile interval of a paired bootstrap over the test designs (10,000 resamples, the same
designs for both models).
For a gain given over several seeds, each design's errors are first averaged over the seeds both models have.
A gain is computed from the unrounded errors, so recomputing it from printed errors can change its last digit.
The rule of \cref{sec:protocol} uses the interval of one seed alone, +~\Nstar against the baseline of the same
seed: on that seed the gain is above zero when this interval lies above zero, below zero when it lies below, and
not separable from zero otherwise.
The two runs of a seed visit the training designs in the same order; their initial weights differ, because their
input layers have different widths.
No interval covers the variation between seeds or the choice of the training designs.

\paragraph{Scales and computation.}
The reference length of the cars, 4\,m, is a round value below their length (4.49 and 4.67\,m on the two cars we
measured); the median longest side of the training brackets is 180 and 184\,mm on the two bracket datasets.
The six scales were set before the first runs.
The cut at $L/40$ was made on our own two splits, the thickness split of the airfoils and the hard split of the
cars, after their six-scale runs (their rows of \cref{tab:six}, which are test errors): a comparison of the
inputs alone, of how far test points lie from the training points in the channels of each scale, set the test
designs apart at the coarse scales and much less at the fine ones.
It was the only cut considered.
The test designs of these two splits, and of the mild split, which has the test cars of the hard one, therefore
took part in the choice of the scales; every \Nfine run on the released splits and the brackets was launched
after it.
The computation is described in \cref{sec:supp-practice}.

\paragraph{Every released split.}
\Cref{tab:main} gives the errors of the baseline and of +~\Nfine at the end of the released schedule, on every
released split we ran and on our thickness split.
The baseline has the standard input except on the two scarce airfoil setups, where the control was not run: there
it is the published input, which lacks the direction to the wall, and the differences include what completing the
standard input gives (\cref{sec:res-airfoils}).
The drag-coefficient error of +~\Nfine is the higher one in the seed means of all six released car splits and of
seven of the ten rows of \cref{tab:schedules}.
By the rule of \cref{sec:protocol} it is higher on one of the six released splits, the scarce one, and in two of
the ten rows, the two schedules of the mild split with 76 cars; in the other rows it is not separable from the
baseline's, and in no row is it lower.
Along training on the released full split of the cars, the gain of +~\Nfine on the pressure is 37\% after 5,049
steps, 24\% after 9,999, 12\% after 19,899 and 2.9\% at the end of the schedule, on the two seeds evaluated along
training; the errors are the Transolver columns of \cref{tab:backbone-cars} and the curve is the blue line of
\cref{fig:audited-gain}.
The main text rounds these steps to 5,000 and 20,000.

\begin{table*}[t]
\caption{Test errors of the baseline and of + \Nfine, every released split we ran and our thickness splits (Transolver; lower is better, bold: the lower of a pair). Baseline: on DrivAerML the published input, which has the cell normal; on the brackets the signed distance and its gradient at every node (control); on AirfRANS the published input (wall distance; wall normal at wall nodes) with the direction $\nabla s$ added (control) where it was run, and the published input elsewhere: in the two rows marked published the baseline lacks the direction, and the differences include what completing the standard input gives (\cref{sec:res-airfoils}). Errors: relative $L_2$ in percent, $C_D$ relative error in percent, $C_L$ absolute error of its pressure part; OOD: the test designs are held out by the named property; per test design the mean over the seeds, then the mean over the test designs. Seeds: $^{\dagger}$ seed 0, unmarked seeds 0 and 1, $^{\ddagger}$ seeds 0, 1 and 2. Our DrivAerML splits are in \cref{tab:schedules}.}
\label{tab:main}
\centering
\footnotesize
\setlength{\tabcolsep}{3.2pt}
\begin{tabular}{@{}lrrlrrrrrrrrrrrr@{}}
\toprule
\multicolumn{4}{@{}l}{AirfRANS, fluid volume} & \multicolumn{2}{c}{$u_x$} & \multicolumn{2}{c}{$u_y$} & \multicolumn{2}{c}{$p$} & \multicolumn{2}{c}{$\nu_t$} & \multicolumn{2}{c}{$p_{\mathrm{wall}}$} & \multicolumn{2}{c}{$C_L$} \\
\cmidrule(lr){5-6}\cmidrule(lr){7-8}\cmidrule(lr){9-10}\cmidrule(lr){11-12}\cmidrule(lr){13-14}\cmidrule(lr){15-16}
Split & Train & Test & Baseline & base. & +\,\Nstar & base. & +\,\Nstar & base. & +\,\Nstar & base. & +\,\Nstar & base. & +\,\Nstar & base. & +\,\Nstar \\
\midrule
released full$^{\dagger}$ & 720 & 200 & +\,$\nabla s$ & \textbf{0.90} & 1.08 & \textbf{1.43} & 2.22 & \textbf{2.11} & 2.52 & \textbf{2.21} & 2.68 & \textbf{2.04} & 2.16 & \textbf{0.0055} & 0.0067 \\
released scarce$^{\dagger}$ & 180 & 200 & published & 2.21 & \textbf{1.58} & \textbf{3.04} & 3.83 & \textbf{4.17} & 4.66 & \textbf{6.41} & 8.61 & 4.25 & \textbf{4.04} & \textbf{0.0115} & 0.0138 \\
released, angle-of-attack OOD$^{\dagger}$ & 724 & 196 & +\,$\nabla s$ & \textbf{2.78} & 2.99 & \textbf{4.98} & 7.12 & \textbf{8.95} & 11.9 & \textbf{14.8} & 17.9 & \textbf{6.15} & 7.92 & \textbf{0.0157} & 0.0242 \\
thickness OOD (ours) & 581 & 152 & +\,$\nabla s$ & \textbf{2.19} & 2.22 & \textbf{3.89} & 4.81 & \textbf{6.24} & 6.88 & \textbf{8.50} & 11.4 & \textbf{4.93} & 5.65 & \textbf{0.0196} & 0.0279 \\
thickness OOD, scarce (ours)$^{\dagger}$ & 113 & 152 & published & 3.80 & \textbf{3.28} & \textbf{6.81} & 7.31 & 10.4 & \textbf{8.63} & \textbf{19.5} & 24.0 & 9.11 & \textbf{7.55} & \textbf{0.0389} & 0.0487 \\
\bottomrule
\end{tabular}
\\[6pt]
\begin{tabular}{@{}lrrrrrrrr@{}}
\toprule
\multicolumn{3}{@{}l}{DrivAerML, car surface} & \multicolumn{2}{c}{$p$} & \multicolumn{2}{c}{$\tau_w$} & \multicolumn{2}{c}{$C_D$} \\
\cmidrule(lr){4-5}\cmidrule(lr){6-7}\cmidrule(lr){8-9}
Split & Train & Test & base. & +\,\Nstar & base. & +\,\Nstar & base. & +\,\Nstar \\
\midrule
released full$^{\ddagger}$ & 399 & 50 & 4.45 & \textbf{4.28} & 7.50 & \textbf{7.34} & \textbf{1.01} & 1.09 \\
released scarce & 67 & 50 & \textbf{5.55} & 5.74 & \textbf{9.56} & 9.83 & \textbf{1.70} & 2.46 \\
released, high-drag OOD$^{\ddagger}$ & 339 & 96 & 5.41 & \textbf{5.19} & 8.57 & \textbf{8.33} & \textbf{1.25} & 1.49 \\
released, geometry OOD$^{\ddagger}$ & 338 & 97 & 5.40 & \textbf{5.23} & 8.77 & \textbf{8.74} & \textbf{1.23} & 1.56 \\
released, low-drag OOD$^{\ddagger}$ & 339 & 97 & 5.67 & \textbf{5.45} & 9.30 & \textbf{9.26} & \textbf{1.27} & 1.30 \\
released, rear-separation OOD$^{\ddagger}$ & 338 & 97 & 5.01 & \textbf{4.80} & 8.22 & \textbf{8.06} & \textbf{1.04} & 1.30 \\
\bottomrule
\end{tabular}\hfill
\begin{tabular}{@{}lrrrrrr@{}}
\toprule
\multicolumn{3}{@{}l}{Brackets, solid volume} & \multicolumn{2}{c}{displacement} & \multicolumn{2}{c}{stress} \\
\cmidrule(lr){4-5}\cmidrule(lr){6-7}
Dataset & Train & Test & base. & +\,\Nstar & base. & +\,\Nstar \\
\midrule
SimJEB & 230 & 77 & 34.5 & \textbf{29.3} & 43.3 & \textbf{37.3} \\
DeepJEB & 1,732 & 214 & 4.05 & \textbf{3.76} & 27.0 & \textbf{25.3} \\
\bottomrule
\end{tabular}
\end{table*}

\begin{figure}[t]
  \centering
  \includegraphics[width=\suppcolw]{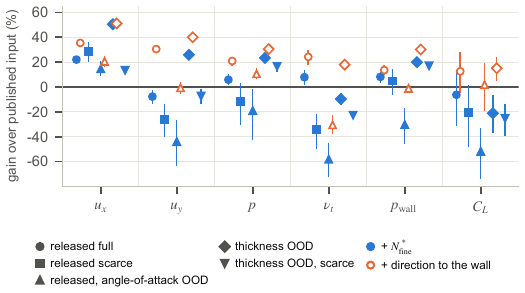}
  \caption{Around airfoils, the gain over the published AirfRANS input, in percent with its 95\% interval over the
  test cases (above 0: lower error), for each quantity and setup (marker). Blue, filled: +~\Nfine; orange, open: the
  direction to the wall, the part of the standard input that the published input does not include, on the three
  setups where it was run. Thickness OOD: two seeds; the other setups: one seed.}
  \label{fig:airfrans}
\end{figure}

\paragraph{Airfoils, every setup.}
\Cref{fig:airfrans} gives the gains over the published AirfRANS input on the five setups.

\paragraph{Recipes.}
Transolver has 8 layers of width 256, 8 heads and 256 slices (6.0M parameters) and trains with one sample per GPU
on 4 GPUs, in 32-bit floats except on DeepJEB (bfloat16); an added input is concatenated to the point's input before
the input projection.

Cars and airfoils follow the external-aerodynamics recipe of PhysicsNeMo~\cite{physicsnemo}: Muon on the weight
matrices and AdamW on the other parameters, at one learning rate, with weight decay $10^{-4}$ and no gradient
clipping.
AirfRANS: learning rate $3\times10^{-3}$ divided by 10 at every fifth of training; mean squared error on
standardized targets, one term over the volume nodes and one over the wall nodes; one sample is one case with all
its nodes; 1,000 epochs on the released full and angle-of-attack splits, 500 on our thickness
split, 4,000 on the released scarce split and 2,500 on our scarce thickness split.
DrivAerML: learning rate $10^{-3}$ halved at every fifth of training; unweighted Huber loss on the pressure and the
wall shear stress; one sample is 200,000 surface cells of one car, and a test car is evaluated on all its cells, in
chunks of at most 200,000; 500 epochs on the released full split, which is 49,500 optimizer steps, and 42,000 steps
on the released splits with 338 or 339 training cars.
Our car splits have a short schedule, 9,500 steps with 76 cars and 9,600 with 13, and a long one, 49,400 and 49,500;
the released full split has a second one of 99,000 steps.
Every schedule is a run of its own, trained from the start, with the rate halved at every fifth of its own length.

SimJEB and DeepJEB: the published Transolver Elasticity recipe (AdamW on every parameter, weight decay $10^{-5}$,
cosine decay, gradient-norm clipping at 0.1, relative-$L_2$ loss) with our model size and the learning rate
$1.25\times10^{-4}$ (the published script has width 128, 64 slices and $10^{-3}$); one sample is one design under one
load case with all its nodes, with the load case as a one-hot input; 500 epochs on SimJEB and 66 on DeepJEB, 115,000 and
114,000 optimizer steps.
The scarce splits train for as many optimizer steps as the full ones: 49,600 against 49,500 on the cars, 4,000
epochs of 180 cases against 1,000 of 720 on the released airfoil splits, and 72,500 against 73,000 on our thickness
splits.

DrivAerML and bracket runs are evaluated at their saved checkpoint with the lowest validation error: on the cars the
mean relative $L_2$ error of pressure and wall shear stress on the validation cars, at 50 or 100 checkpoints per run;
on the brackets the validation loss, every 10 epochs.
AirfRANS runs are evaluated at their last epoch; where the best-validation checkpoint was evaluated as well and
had the lower validation error it is used, which is one of the 12 airfoil runs of \cref{sec:supp-others} and no run
of \cref{tab:main} or \cref{fig:airfrans}.
An error at the end of a schedule is from the checkpoint selected in this way; an error at a named step or epoch is
from the model saved there.
No test case enters the selection of a checkpoint.

\paragraph{Inputs.}
The released DrivAerML input of a surface cell is its position and its normal; +~\Nfine appends 15 channels.
The published AirfRANS input of a node is its position, its distance to the wall and, at wall nodes, the wall
normal, 5 channels, next to the inlet velocity, which every model receives as the flow condition; the control appends
the direction to the wall, +~\Nfine 12 channels.
\Nfine and \Nflat are appended to the published input, not to the control's; the two inputs of
\cref{sec:supp-others} are appended to the control's.
The bracket input of a node is its position; the control appends the signed distance and its gradient, 4 channels,
+~\Nfine 15 channels, and the load case is a one-hot vector of 4 channels.
Every added channel is standardized with its mean and standard deviation over the points of the training designs;
\Nflat on the cars takes the statistics of \Nstar, so its constant channels stay constant.

\paragraph{Splits and validation designs.}
Cars, released splits: the dataset's lists without one car that our copy lacks; the validation cars are the
dataset's, 34 on the full and the scarce split and 47 or 48 on the others.
Cars, our splits: the 73 test cars are those at or above the 85th percentile of the drag coefficient among the 483
cars; every percentile here is over these 483.
On the mild split the training cars come from the other 410.
On the hard split they come from 85 of these: a drag coefficient below the 60th percentile; width, ride height and
height at or below their 70th percentile, counted towards the end that raises the drag; and each of the other 13
design parameters below its 95th percentile on that side.
The side is the sign of the parameter's coefficient in a linear fit of the drag coefficient on the 16 parameters.
Each of the 16 parameters then has test cars outside the training range.
Validation cars are drawn from these candidates first, uniformly without replacement (NumPy's default generator,
seed 0), 45 on mild and 9 on hard, the same with 76 and with 13 training cars.
The other candidates are ordered farthest point first, by Euclidean distance over the 16 parameters, the drag
and the lift coefficient, each standardized over the 483 cars, starting from the car of highest drag and the
three cars at the drag end of width, ride height and height.
The first 76 are the training cars (on hard all remaining candidates) and the first 13 the 13-car set.
The training cars are the same on every seed; the 13 of mild and the 13 of hard have no car in common.
Airfoils: the release has no validation cases, so 80 are taken from the training side by a hash of the case name
(720 / 80 / 200 training, validation and test cases on the released full split, 180 / 80 / 200 on the scarce and
724 / 80 / 196 on the angle-of-attack split).
Our thickness split pools the 1,000 cases of the release and reads the thickness from the case name: training and
validation cases have at most 15\% (581 and 80), test cases at least 17.5\% (152), and the 187 between are left
out; its scarce variant trains on the 113 of the 581 that are in the released scarce training set.
Brackets: SimJEB, 381 designs, has no released split.
Ours keeps the 77 test designs of an earlier split of the release.
Of the other 304 designs, 11 that were submitted together with a test design and 4 with defective reports are left
out; 59 are validation designs, about a fifth of each category, with all designs of one submission on the same
side; 230 are left for training.
No simulation result entered the choice.
\Cref{sec:protocol} calls this split random; its rule is the one given here.
DeepJEB has a released random split; we divide its training list into 1,732 training and 192 validation designs by
a hash of the design's identifier and keep its 214 test designs.

\paragraph{Metrics.}
On one design the relative $L_2$ error of a field is $\lVert\hat y-y\rVert_2/\lVert y\rVert_2$ over all its nodes or
surface cells, each counted once, after the standardization of the targets is undone.
The two velocity components are scored one by one; the wall shear stress and the displacement are scored as
vectors, all components in one norm.
$p_{\mathrm{wall}}$ is the same error over the wall nodes of an airfoil, weighted by arc length.
A bracket's error is the mean over its four load cases.
The drag coefficient of a car is integrated from the surface fields by the recipe's evaluation, with the reference
area 2.17\,m$^2$; its error is $|\hat C_D-C_D|/|C_D|$, with $C_D$ integrated in the same way from the simulated
fields.
The lift coefficient of an airfoil is its pressure part, $C_L=2\,F\cdot e_L/|U_\infty|^2$ with
$F=-\sum_e\bar p_e\,n_e\,l_e$ over the wall segments and $e_L$ normal to the inflow (the dataset's pressure is divided by
the density and the chord is 1\,m, so $C_L$ has no unit); its error is the absolute difference to the same sum
over the simulated pressure.
An entry of a table is the mean of a design's error over the seeds and then over the test designs.

\paragraph{Six scales.}
\Cref{tab:six} compares \Nstar at all six scales with \Nfine.
On the cars and the brackets neither is lower throughout; around the airfoils the six scales are higher on all four
rows.

\begin{table}[t]
\caption{Six scales against the three finest. Test errors in percent ($\downarrow$) of the baseline with the
standard input, of + \Nstar at six scales and of + \Nfine; bold: the lowest of a row. Airfoils and cars: seed 0
(the six-scale runs have one seed); brackets: the mean of two seeds. Quantities as in \cref{tab:main}. On the
brackets both \Nstar inputs are added to the node position. Cars with 76 and 13: the shorter schedule of
\cref{tab:schedules-full} (9,500 and 9,600 steps).}
\label{tab:six}
\centering
\footnotesize
\setlength{\tabcolsep}{3.5pt}
\begin{tabular}{@{}llrrr@{}}
\toprule
Setup & & base. & six & fine \\
\midrule
AirfRANS, released full & $u_x$ & \textbf{0.896} & 1.17 & 1.08 \\
 & $p$ & \textbf{2.11} & 2.69 & 2.52 \\
\addlinespace
AirfRANS, thickness & $u_x$ & \textbf{2.15} & 3.20 & 2.19 \\
 & $p$ & \textbf{6.18} & 10.3 & 7.18 \\
\addlinespace
DrivAerML, 399 cars & $p$ & 4.45 & \textbf{4.21} & 4.30 \\
 & $\tau_w$ & 7.49 & \textbf{7.33} & 7.37 \\
\addlinespace
DrivAerML, 76 cars (hard) & $p$ & 11.6 & 10.8 & \textbf{10.2} \\
 & $\tau_w$ & 18.2 & 17.4 & \textbf{16.3} \\
\addlinespace
DrivAerML, 13 cars (hard) & $p$ & 21.7 & \textbf{13.9} & 14.5 \\
 & $\tau_w$ & 31.3 & \textbf{20.3} & 20.8 \\
\addlinespace
SimJEB & displ. & 34.5 & \textbf{28.8} & 29.3 \\
 & stress & 43.3 & \textbf{37.3} & \textbf{37.3} \\
\addlinespace
DeepJEB & displ. & 4.05 & \textbf{3.58} & 3.76 \\
 & stress & 27.0 & \textbf{25.3} & \textbf{25.3} \\
\bottomrule
\end{tabular}
\end{table}

\paragraph{Two schedules, all quantities.}
\Cref{tab:schedules-full} is \cref{tab:schedules} with the wall shear stress.

\begin{table}[!htbp]
\caption{Car surface, DrivAerML: Transolver and + \Nstar on a short and a long schedule. Relative $L_2$ error of the
surface pressure $p$ and of the wall shear stress $\tau_w$ over all surface cells, and relative error of the drag
coefficient $C_D$, in percent ($\downarrow$): the mean over the seeds, then over the test cars; bold: the lower of a
pair. Released: the released full split, 50 test
cars. Hard and mild: our splits, 73 test cars of high drag; on hard the test cars also leave the training range of
all 16 design parameters. Seeds: three for 399 cars and for hard with 13 cars, two otherwise.}
\label{tab:schedules-full}
\centering
\footnotesize
\setlength{\tabcolsep}{2.5pt}
\begin{tabular}{@{}rlrrrrrrr@{}}
\toprule
 & & & \multicolumn{2}{c}{$p$ ($\downarrow$)} & \multicolumn{2}{c}{$\tau_w$ ($\downarrow$)} & \multicolumn{2}{c}{$C_D$ ($\downarrow$)} \\
\cmidrule(lr){4-5}\cmidrule(lr){6-7}\cmidrule(l){8-9}
Cars & Split & Steps & base. & +\,\Nstar & base. & +\,\Nstar & base. & +\,\Nstar \\
\midrule
13 & hard & 9,600 & 22.22 & \textbf{14.57} & 32.48 & \textbf{20.89} & 9.98 & \textbf{9.05} \\
 & & 49,500 & 16.97 & \textbf{13.84} & 23.53 & \textbf{20.10} & 7.01 & \textbf{5.73} \\
13 & mild & 9,600 & 16.03 & \textbf{12.28} & 22.33 & \textbf{17.39} & \textbf{6.39} & 6.76 \\
 & & 49,500 & 12.52 & \textbf{11.90} & 17.77 & \textbf{16.92} & \textbf{5.22} & 6.49 \\
\addlinespace
76 & hard & 9,500 & 11.80 & \textbf{10.27} & 18.60 & \textbf{16.33} & 5.95 & \textbf{5.78} \\
 & & 49,400 & 9.67 & \textbf{9.54} & \textbf{15.40} & 15.59 & \textbf{3.04} & 3.49 \\
76 & mild & 9,500 & 8.66 & \textbf{7.42} & 13.39 & \textbf{11.84} & \textbf{1.84} & 3.13 \\
 & & 49,400 & \textbf{6.50} & 6.95 & \textbf{10.71} & 11.43 & \textbf{1.69} & 3.29 \\
\addlinespace
399 & released & 49,500 & 4.45 & \textbf{4.28} & 7.50 & \textbf{7.34} & \textbf{1.01} & 1.09 \\
 & & 99,000 & 4.19 & \textbf{4.12} & 7.19 & \textbf{7.17} & \textbf{0.93} & 1.07 \\
\bottomrule
\end{tabular}
\end{table}

\paragraph{$\rho$ and the gain that is left.}
\Cref{tab:rho-gain} gives the smallest and largest of the values plotted in each row of \cref{fig:rho}; on twice the schedule SimJEB's gain of 15\% is
14.3\% (\cref{tab:simjeb-twice}).
$A$ and $B$ are sums of squares over the channels of one scale (direction, coherence, occupancy) in the channels'
own units, without standardization.
$A$ is the squared distance of \Nstar from its flat-wall value, which is taken from the true signed distance and
direction.
$B$ is its squared distance from the lookup's prediction: the part of the flat-wall value that the baseline's
input fixes (the direction if the input has it, the coherence and occupancy if it has the signed distance), plus
the mean of the rest of \Nstar over the $k$ nearest training points.
A baseline without the complete standard input, the published airfoil input or the bracket position, does not
fix the whole flat-wall value, and its $\rho$ can exceed 1.
The nearest points are found in the baseline's input with the position and the signed distance divided by $L$ and
the unit direction times a weight; that weight and $k$ (1 to 32) are chosen for each scale by five-fold
cross-validation over the training designs.
When the baseline has the standard input, $k=0$, the flat-wall value alone, is a candidate too, so $\rho$ stays at
or below 1 up to the difference between training and test designs.
Because the lookup can also learn the mean of $\Nstar-\Nflat$ over a dataset, an input that says nothing more about
the shape gives a $\rho$ somewhat below 1.
The points are 4,096 cells of each car and 2,048 nodes of each group of a design (all of a group that has fewer),
drawn uniformly: the fluid nodes of an airfoil, and the surface and the interior nodes of a bracket, whose two
groups both enter the smallest and largest value of \cref{tab:rho-gain}.
$A$ and $B$ are means over the points of a design and then over the test designs.

\begin{table}[h]
\caption{$\rho$ against the gain that is left. $\rho$: its smallest and largest value over the three scales of
\Nfine (lower: the baseline's input determines more of \Nstar). Gain: of + \Nstar over that baseline on the first
quantity of the dataset ($u_x$, displacement, $p$), in percent, at the end of the longest schedule we ran on the
cars and of the recipe's schedule on the airfoils and the brackets (higher: + \Nstar is lower). Rows that share a dataset differ only in the baseline's input or in the number of training
cars. A baseline without the standard input can have $\rho$ above 1. AirfRANS: our thickness split, where $\rho$ is
higher than on the released full split (0.03 to 0.04 there with the direction to the wall, the values of
\cref{sec:res-determined}); the gain of its first row is 50.5\%, the upper end of the range of
\cref{sec:res-airfoils}. Cars with 76 and 13: the hard split.}
\label{tab:rho-gain}
\centering
\footnotesize
\setlength{\tabcolsep}{3.6pt}
\begin{tabular}{@{}llrrr@{}}
\toprule
 & & \multicolumn{2}{c}{$\rho$} & Gain \\
\cmidrule(lr){3-4}
Dataset & Baseline's input & min & max & (\%) \\
\midrule
AirfRANS & published & 0.17 & 0.78 & 50 \\
 & + direction to the wall & 0.15 & 0.16 & $-1$ \\
\addlinespace
SimJEB & position & 0.63 & 33 & 41 \\
 & + $s$, $\nabla s$ & 0.39 & 0.94 & 15 \\
DeepJEB & + $s$, $\nabla s$ & 0.19 & 0.54 & 7 \\
\addlinespace
DrivAerML, 399 cars & released & 0.05 & 0.11 & 2 \\
DrivAerML, 76 cars & released & 0.14 & 0.22 & 1 \\
DrivAerML, 13 cars & released & 0.15 & 0.27 & 18 \\
\bottomrule
\end{tabular}
\end{table}

\paragraph{Cars: $\rho$, the training cars and the test cars.}
The six car setups of \cref{tab:rho-cover} differ in the number of training cars, in the cars they are drawn
from, in the test cars and in their schedules.
$\rho$ is between 0.05 and 0.27 in all of them; with 13 training cars it is 0.13 to 0.26 on the mild split and 0.15
to 0.27 on the hard one.
These values take the flat-wall value of a car on the wall, while \Nstar is read 5\,mm outside it
(\cref{sec:supp-practice}).
With the flat-wall value taken at 5\,mm, $\rho$ at $L/400$ is 0.01 to 0.03 higher (0.12 instead of 0.11 with 399 cars,
0.30 instead of 0.27 with 13 cars on the hard split) and changes by at most 0.003 at the two other scales.
With 13 training cars a gain is left on both splits and on every seed, 18\% where every design parameter leaves the
training range and 5\% where only the drag does.
With 67 to 399 training cars the gain at the end of the longest schedule is between $-7$\% and 2\%, and in none of
these four setups is it above zero on every seed; at 49,500 steps the 399-car setup still has 3.9\% on every seed
(\cref{tab:schedules,tab:per-seed}).
$\rho$ does not separate the two setups with 13 cars from those with 76, the exception named in
\cref{sec:res-determined}.

\begin{table}[!htbp]
\caption{Car surface: the gain that is left next to $\rho$, the number of training cars and what leaves the training
range in the test cars. $\rho$: its smallest and largest value over the three scales of \Nfine, the baseline's
input being the released one (lower: that input determines more of \Nstar). Gain: of + \Nstar on the pressure at
the end of the longest schedule run (99,000 steps with 399 cars, 49,400 to 49,600 otherwise), in percent, the mean
of the seeds (higher: + \Nstar is lower). \emph{Every seed}: whether the 95\% interval of each seed alone is above
zero, below zero, or neither. Seeds: three with 399 and with 13 cars, two otherwise (\cref{tab:schedules-full} has
two for 13 cars, mild). Rows 1, 5 and 6 are in \cref{tab:rho-gain}.}
\label{tab:rho-cover}
\centering
\footnotesize
\setlength{\tabcolsep}{4pt}
\begin{tabular}{@{}rlrrrl@{}}
\toprule
 & & \multicolumn{2}{c}{$\rho$} & Gain & \\
\cmidrule(lr){3-4}
Training cars & Beyond the training range & min & max & (\%) & Every seed \\
\midrule
399 & nothing & 0.05 & 0.11 & 2 & neither \\
67 & nothing & 0.07 & 0.16 & $-$3 & below 0 \\
\addlinespace
76 & the drag & 0.09 & 0.18 & $-$7 & below 0 \\
13 & the drag & 0.13 & 0.26 & 5 & above 0 \\
\addlinespace
76 & the drag, every parameter & 0.14 & 0.22 & 1 & neither \\
13 & the drag, every parameter & 0.15 & 0.27 & 18 & above 0 \\
\bottomrule
\end{tabular}
\end{table}

\paragraph{Per-seed errors.}
\Cref{tab:per-seed} gives the errors of each seed for four setups of \cref{tab:main,tab:brackets}, two quantities each.

\begin{table}[!htbp]
\caption{Per-seed test errors in percent ($\downarrow$) of the baseline with the standard input and of + \Nfine, at
the end of the schedule; bold: the lower of a seed's pair. -- : no run of that seed. Quantities as in
\cref{tab:main}.}
\label{tab:per-seed}
\centering
\footnotesize
\setlength{\tabcolsep}{3pt}
\begin{tabular}{@{}llrrrrrr@{}}
\toprule
 & & \multicolumn{3}{c}{Baseline, seed} & \multicolumn{3}{c}{+ \Nfine, seed} \\
\cmidrule(lr){3-5}\cmidrule(l){6-8}
Setup & & 0 & 1 & 2 & 0 & 1 & 2 \\
\midrule
DrivAerML, 399 cars & $p$ & 4.45 & 4.38 & 4.51 & \textbf{4.30} & \textbf{4.27} & \textbf{4.25} \\
 & $\tau_w$ & 7.49 & 7.49 & 7.53 & \textbf{7.37} & \textbf{7.35} & \textbf{7.31} \\
\addlinespace
AirfRANS, thickness & $u_x$ & \textbf{2.15} & \textbf{2.24} & -- & 2.19 & 2.26 & -- \\
 & $p$ & \textbf{6.18} & \textbf{6.29} & -- & 7.18 & 6.57 & -- \\
\addlinespace
SimJEB & displ. & 34.8 & 34.3 & -- & \textbf{29.0} & \textbf{29.7} & -- \\
 & stress & 43.9 & 42.8 & -- & \textbf{37.3} & \textbf{37.4} & -- \\
\addlinespace
DeepJEB & displ. & 4.03 & 4.06 & -- & \textbf{3.76} & \textbf{3.75} & -- \\
 & stress & 27.0 & 27.1 & -- & \textbf{25.4} & \textbf{25.3} & -- \\
\bottomrule
\end{tabular}
\end{table}

\paragraph{SimJEB on twice the schedule.}
Trained for 1,000 epochs instead of 500, +~\Nfine keeps the gain of \cref{sec:res-brackets} on both seeds and both
quantities: 13 to 15\% on the test designs from epoch 350 to the end, where it is 14.3\% for the displacement (15.5\%
and 13.2\% on the two seeds) and 14.8\% for the stress (15.5\% and 14.2\%).
The control and +~\Nfine have two seeds each, and the model after every 50th epoch from the 100th on is evaluated
on the test and on the validation designs (\cref{tab:simjeb-twice}).
On the two-seed mean +~\Nfine is lower at every epoch, on both sets of designs, and on the test designs the
interval of each seed alone is above zero at every epoch except, for the displacement, epoch 150.
On the validation designs the gain at epochs 350 to 1,000 is 9.3 to 12.8\% and 12.2 to 14.6\%; for the
displacement the interval of the first seed alone includes zero at most epochs.
In the second half of the schedule the test error of the stress rises in both models, from 42.9 to 45.1\% and from
37.0 to 38.4\%, and that of the displacement changes little (33.9 to 33.5\% and 29.1 to 28.7\%).

\begin{table}[!htbp]
\caption{SimJEB on a 1,000-epoch schedule: relative $L_2$ error in percent ($\downarrow$) of the control and of
+ \Nfine after a fixed number of epochs, on the 77 test and the 59 validation designs. Each error is the mean over
the load cases of a design, then over the two seeds and over the designs; bold: the lower of a pair. No checkpoint
is selected. Epoch 1,000 is the end of the schedule.}
\label{tab:simjeb-twice}
\centering
\footnotesize
\setlength{\tabcolsep}{3pt}
\begin{tabular}{@{}rrrrrrrrr@{}}
\toprule
 & \multicolumn{4}{c}{Test designs} & \multicolumn{4}{c}{Validation designs} \\
\cmidrule(lr){2-5}\cmidrule(l){6-9}
 & \multicolumn{2}{c}{displ. ($\downarrow$)} & \multicolumn{2}{c}{stress ($\downarrow$)} & \multicolumn{2}{c}{displ. ($\downarrow$)} & \multicolumn{2}{c}{stress ($\downarrow$)} \\
\cmidrule(lr){2-3}\cmidrule(lr){4-5}\cmidrule(lr){6-7}\cmidrule(l){8-9}
Epoch & control & +\,\Nfine & control & +\,\Nfine & control & +\,\Nfine & control & +\,\Nfine \\
\midrule
100 & 40.1 & \textbf{32.8} & 46.0 & \textbf{39.5} & 41.6 & \textbf{34.1} & 47.6 & \textbf{41.1} \\
150 & 35.9 & \textbf{33.3} & 43.7 & \textbf{39.2} & 37.1 & \textbf{35.5} & 45.2 & \textbf{41.1} \\
200 & 36.7 & \textbf{30.9} & 43.8 & \textbf{37.7} & 37.9 & \textbf{32.3} & 45.3 & \textbf{39.2} \\
250 & 34.9 & \textbf{31.2} & 42.9 & \textbf{37.9} & 35.3 & \textbf{32.7} & 44.6 & \textbf{39.7} \\
300 & 34.4 & \textbf{30.3} & 42.9 & \textbf{37.4} & 35.3 & \textbf{31.4} & 44.6 & \textbf{38.7} \\
350 & 34.5 & \textbf{29.6} & 43.0 & \textbf{36.9} & 35.2 & \textbf{30.7} & 45.0 & \textbf{38.4} \\
400 & 34.3 & \textbf{29.4} & 42.7 & \textbf{37.1} & 34.5 & \textbf{31.0} & 44.3 & \textbf{38.6} \\
450 & 34.2 & \textbf{29.3} & 42.6 & \textbf{37.0} & 34.3 & \textbf{30.6} & 43.9 & \textbf{38.6} \\
500 & 33.9 & \textbf{29.1} & 42.9 & \textbf{37.0} & 34.1 & \textbf{30.5} & 44.5 & \textbf{38.8} \\
550 & 33.7 & \textbf{29.0} & 43.0 & \textbf{37.1} & 34.0 & \textbf{30.6} & 44.6 & \textbf{39.0} \\
600 & 33.6 & \textbf{28.9} & 43.2 & \textbf{37.2} & 33.3 & \textbf{30.2} & 44.6 & \textbf{39.0} \\
650 & 33.6 & \textbf{28.9} & 43.5 & \textbf{37.3} & 33.5 & \textbf{30.1} & 45.0 & \textbf{39.1} \\
700 & 33.5 & \textbf{28.7} & 43.7 & \textbf{37.6} & 33.4 & \textbf{30.0} & 45.3 & \textbf{39.3} \\
750 & 33.5 & \textbf{28.6} & 44.1 & \textbf{37.8} & 33.4 & \textbf{29.8} & 45.6 & \textbf{39.4} \\
800 & 33.5 & \textbf{28.7} & 44.4 & \textbf{38.0} & 33.5 & \textbf{29.8} & 46.1 & \textbf{39.7} \\
850 & 33.5 & \textbf{28.7} & 44.7 & \textbf{38.2} & 33.4 & \textbf{29.8} & 46.3 & \textbf{39.9} \\
900 & 33.5 & \textbf{28.7} & 44.9 & \textbf{38.3} & 33.4 & \textbf{29.8} & 46.6 & \textbf{40.0} \\
950 & 33.5 & \textbf{28.7} & 45.1 & \textbf{38.4} & 33.4 & \textbf{29.8} & 46.8 & \textbf{40.1} \\
1,000 & 33.5 & \textbf{28.7} & 45.1 & \textbf{38.4} & 33.4 & \textbf{29.8} & 46.8 & \textbf{40.1} \\
\bottomrule
\end{tabular}
\end{table}

The four runs were repeated at three times the recipe's learning rate, with the outcome of the 500-epoch runs at
that rate (\cref{sec:supp-lr}): at the end of the schedule the stress gain is 12.3\% and 14.2\% on the two seeds,
and the displacement gain 13.7\% and 4.6\%, the latter not separable from zero.
\FloatBarrier

\section{What \Nstar needs from a mesh, and what it costs}
\label{sec:supp-practice}

\paragraph{What the computation reads.}
$N_\sigma$ of \cref{eq:potential} is a sum over the triangles of the surface: each triangle gives its area times its
normal, spread by a Gaussian of size $\sigma$.
We splat these vectors on a regular grid, apply the Gaussian in Fourier space and read the result at the query
points.
Each scale has its own grid, of spacing $\sigma/2$, that covers the body and the query points with $3\sigma$ of
padding on every side (around the airfoils it covers the wall with $6\sigma$ of padding, and a node beyond it gets
zero coherence and occupancy and the closest-point direction).
The splat and the readout are linear in each coordinate; at grid spacing $h$ each adds a variance of $h^2/6$ per
axis, so the Gaussian is applied with standard deviation $\sqrt{\sigma^2-h^2/3}$.
The occupancy comes from the same splat: $\nabla\chi = -n\,\delta_{\partial\Omega}$, so $\chi$ follows from one
division in Fourier space, with its mean set by the volume that the mesh encloses.
From the mesh the computation reads a list of oriented triangles and nothing else: no inside test, no ray and no
connectivity.
Two steps depend on the mesh.
Triangles larger than the spacing of the finest grid are first cut to that size, because each is splatted at its
centroid;
without the cut the coherence at the finest scale changes by 0.64 on a bracket and 0.89 on a car at the 95th
percentile, and with triangles cut to $2\sigma$ by less than a shift of the grid changes it.
The direction of $N_\sigma$ is used where its norm is at least 100 times the Gaussian's value at the highest
frequency of the grid, relative to the largest norm on the grid, about $10^{-6}$ at this spacing.
Where the smoothed normals cancel below that, the direction is the closest-point direction $\nabla s$, which
points away from the closest wall point outside the body and towards it inside; it takes a closest-point query on
the triangles.
On the cars the fields are read 5\,mm outside each cell centre, along the cell's normal, and no cell needed the
closest-point direction.
The coherence is not clipped in the inputs; only \cref{fig:nstar-car} draws values above 1 as 1.

\paragraph{Mesh requirements.}
We damaged the mesh of one bracket and of one car and computed \Nstar again at the same points
(\cref{tab:nstar-defects}).
The direction and the coherence need a list of oriented triangles.
They do not change when every triangle is separated from its neighbours, nor when all triangles are reversed,
because the sign is taken from the enclosed volume.
With 5\% of the triangles deleted or reversed at random, the direction turns by $3^\circ$ to $12^\circ$ at the 95th
percentile, and the median coherence, which the table does not list, falls by 0.04 and by 0.07 to 0.08.
An opening, a reversed patch, an overlapping part that keeps its internal faces, or a cavity changes both within
about $2\sigma$ of the damage and not beyond $3\sigma$.
Over the opening itself, 2.5\% and 2.3\% of the points get no direction from $N_\sigma$.
The occupancy needs a closed surface, because its mean is set by the enclosed volume: one opening of 5\% of the
area shifts it at every point, by 0.02 on the bracket and 0.06 on the car at the 95th percentile of the points
away from the opening, and a reversed patch by 0.13.
On an open surface the sign also depends on the origin of the coordinates: with the origin five reference lengths
from the car along the opening's normal, and eleven from the bracket, every direction is reversed.
A sheet without thickness has no inside: the direction is right on one face and reversed on the other, and the
occupancy has no meaning.
A closed plate gives the right direction on both faces at the three thicknesses tested, $\sigma/2$ to $2\sigma$,
with coherence and occupancy within 0.002 of the slab row of \cref{tab:closed}.
A mesh that is open or not consistently oriented therefore still gives the direction and the coherence away from
its defects, and no occupancy.
Our bracket surfaces are the boundaries of volume meshes, which are closed, and for each car we use the single
closed surface that the dataset provides.

\begin{table}[!htbp]
\caption{\Nstar on a damaged surface mesh against the intact one, at the same points and $\sigma = L/80$: the 95th percentile over the points of the angle between the two directions ($\Delta n$) and of the absolute change of the coherence and the occupancy ($\Delta c$, $\Delta O$). Lower is less change in every column. \emph{At the damage}: the points within $2\sigma$ of a deleted, reversed or added triangle. \emph{Away}: the points farther than $3\sigma$ from all of them, where $\Delta n$ and $\Delta c$ stay below $0.05^\circ$ and 0.002 in every row; a dash where no point is that far. One bracket of SimJEB (39,157 points) and one car of DrivAerML (200,000 points), one random draw per defect. Moving only the grid by a part of a cell changes the three by up to $2.25^\circ$, 0.053 and 0.004.}
\label{tab:nstar-defects}
\centering
\small
\setlength{\tabcolsep}{4.5pt}
\begin{tabular}{@{}lrrrrrrrr@{}}
\toprule
 & \multicolumn{4}{c}{Bracket} & \multicolumn{4}{c}{Car} \\
\cmidrule(lr){2-5}\cmidrule(l){6-9}
 & \multicolumn{3}{c}{at the damage} & away & \multicolumn{3}{c}{at the damage} & away \\
\cmidrule(lr){2-4}\cmidrule(lr){5-5}\cmidrule(lr){6-8}\cmidrule(l){9-9}
Defect & $\Delta n$ ($^\circ$) & $\Delta c$ & $\Delta O$ & $\Delta O$ & $\Delta n$ ($^\circ$) & $\Delta c$ & $\Delta O$ & $\Delta O$ \\
\midrule
No connectivity (every triangle alone) & 0.00 & 0.000 & 0.000 & -- & 0.00 & 0.000 & 0.000 & -- \\
All triangles reversed & 0.00 & 0.000 & 0.000 & -- & 0.00 & 0.000 & 0.000 & -- \\
5\% of the triangles deleted & 5.49 & 0.080 & 0.039 & -- & 3.10 & 0.087 & 0.029 & 0.025 \\
5\% of the triangles reversed & 11.6 & 0.159 & 0.077 & 0.047 & 7.05 & 0.183 & 0.067 & 0.057 \\
One opening, 5\% of the area & 60.2 & 0.994 & 0.346 & 0.021 & 43.4 & 1.007 & 0.141 & 0.055 \\
One reversed patch, 5\% of the area & 180 & 0.591 & 0.757 & 0.132 & 180 & 0.718 & 0.149 & 0.126 \\
A second part that overlaps, internal faces kept & 8.88 & 0.474 & 0.157 & 0.000 & 9.94 & 0.444 & 0.149 & 0.000 \\
A closed cavity inside the solid & 3.71 & 0.142 & 0.035 & 0.000 & 2.73 & 0.131 & 0.029 & 0.000 \\
\bottomrule
\end{tabular}
\end{table}

\paragraph{The scales in physical units.}
The three scales of \Nfine are $L/400$, $L/80$ and $L/40$: 1, 5 and 10\,cm on the cars ($L = 4$\,m), 0.45, 2.25
and 4.5\,mm in SimJEB's brackets, and the same fractions of the chord around the airfoils.
In the brackets they lie on both sides of the wall thickness of 2 to 3\,mm (\cref{fig:bracket}).
They are three of the six scales of \cref{tab:six}; \cref{sec:supp-details} says how they were chosen.

\paragraph{Training cost.}
An optimizer step with +~\Nstar takes 5 to 9\% longer on the cars and the same time in the brackets
(\cref{tab:cost-train}, from the training logs): 7\% longer with 399 cars (three seeds), 9\% with 67 and 5\% with
13 (one seed each).
A car schedule is 17 to 18 GPU-hours for the baseline and 18 to 19 with +~\Nstar, and a bracket schedule 43
GPU-hours for both.
So the speed-up is a little smaller in wall time than in steps.
With 399 cars, +~\Nstar reaches nine tenths of the baseline's improvement 3.9 times sooner in steps and 3.6 times
sooner in wall time (0.4 against 1.4 GPU-hours), and the baseline's best validation error of the released schedule
1.9 and 1.8 times sooner (9.5 against 17.0 GPU-hours).
In the brackets it reaches the control's best error 3.4 times sooner by either count (7.7 against 26.3 GPU-hours).
Three times the learning rate changes nothing per step.
The precomputation is paid once per shape: 264\,s for a car on 8 CPU threads (\cref{sec:protocol}), where the
simulation of that car takes about 40 hours on 1,536 cores~\cite{ashton2024drivaerml}.
The two models of a pair ran on different nodes and at different times, so the per-step difference is approximate.

\begin{table}[!htbp]
\caption{Training cost from the logs: Transolver on 4 GPUs, one sample per GPU per optimizer step. Lower is better
in every column; the lowest value of each training set is bold.
\emph{s/step}: wall seconds per optimizer step, the median over the training epochs of a run, with data loading
and without validation.
\emph{Schedule}: steps $\times$ s/step $\times$ 4 GPUs.
\emph{GPU-h to reach}: the same product up to the first step at which the run's best validation error so far is at
or below a level of the baseline of the same seed: nine tenths of the way from the baseline's first validation
error to its best, or its best.
Each value is the mean over the seeds: three with 399 cars, two on the brackets, one with 67 and 13 cars.
$^{\dagger}$: reached before the run's second validation, so the step is interpolated between the first two.
n.r.: not reached.}
\label{tab:cost-train}
\centering
\small
\begin{tabular}{@{}llrrrr@{}}
\toprule
 & & & & \multicolumn{2}{c}{GPU-h to reach the baseline's ($\downarrow$)} \\
\cmidrule(l){5-6}
Training set (steps) & Run & s/step ($\downarrow$) & Schedule, GPU-h ($\downarrow$) & 0.9 of its improvement & best error \\
\midrule
399 cars (49,500) & baseline & \textbf{0.311} & \textbf{17.1} & 1.43 & 17.01 \\
 & + \Nfine & 0.334 & 18.4 & \textbf{0.40}$^{\dagger}$ & \textbf{9.48} \\
\addlinespace
67 cars (49,600) & baseline & \textbf{0.322} & \textbf{17.8} & 1.37 & 15.10 \\
 & + \Nfine & 0.351 & 19.4 & \textbf{0.32} & n.r. \\
 & baseline, $3\times$ rate & \textbf{0.322} & \textbf{17.8} & 0.80 & \textbf{7.24} \\
\addlinespace
13 cars (49,500) & baseline & \textbf{0.328} & \textbf{18.0} & 1.02 & 7.03 \\
 & + \Nfine & 0.344 & 18.9 & \textbf{0.16}$^{\dagger}$ & \textbf{1.30} \\
 & baseline, $3\times$ rate & \textbf{0.328} & 18.1 & 0.52 & 2.59 \\
\addlinespace
230 brackets (115,000) & baseline & \textbf{0.338} & \textbf{43.1} & 9.53 & 26.31 \\
 & + \Nfine & \textbf{0.338} & 43.2 & \textbf{5.27} & \textbf{7.67} \\
\bottomrule
\end{tabular}
\end{table}

\paragraph{Compute.}
The training runs behind the tables of this paper, about 160, add up to about 5,800 GPU-hours of training on
NVIDIA GB300 GPUs, four per run: 1,300 for Transolver on the cars, 500 for the four car inputs of
\cref{sec:supp-others}, 130 for GeoTransolver, 1,800 for the airfoils and 2,000 for the brackets.
The count is that of \cref{tab:cost-train}, each run's steps once from its log; by it one schedule takes 88 to 90
GPU-hours on the released airfoil splits, 36 on our thickness splits and 41 on DeepJEB.
We report the total as a data point of its own: it is what a controlled comparison of inputs costs on engineering
simulation data, each input against its control on the same seeds, schedules and learning rates, and for the
setups covered here a practitioner can read the outcome from our tables instead of paying for it again.
The cars and the airfoils ran with PyTorch 2.13, the cars with version 2.2.2 of the PhysicsNeMo
recipe~\cite{physicsnemo}; the brackets with PyTorch 2.11 and PhysicsNeMo 2.2.0.

\section{Inputs of earlier work under the same protocol}
\label{sec:supp-others}
The main text measures one input.
Here inputs of six audited works are compared with a baseline that has the standard input, as in
\cref{sec:protocol}.
The four car inputs have the gain along training and a second, longer schedule; the two airfoil inputs are compared
at the end of one schedule; no input of this appendix was run at a second learning rate.
We also measure the share of each input that the baseline's input leaves undetermined.
Each input is computed from its source's definition and appended to the point inputs of Transolver on our datasets.
In their sources the inputs enter other models.

On the car surface (DrivAerML, released full split): the curvature~\cite{zhang2026geoabc}; statistics of the
surface points in a ball~\cite{wen2025gaot}; a curvature proxy from the covariance of the surface points in a
voxel~\cite{qi2026gtfnet}; and the vector to the centre of mass~\cite{ranade2025domino}.
Around the airfoils (AirfRANS): a boundary-layer mask~\cite{catalani2025mario} and
coordinates relative to the leading and trailing edges~\cite{helwig2024geompnn}.

\begin{table}[!htbp]
\caption{The six inputs as we computed them, and their settings in \cref{eq:form}. $x$: the point that receives the
input; $d$: its distance to the wall. \emph{Channels}: the number of values a point receives. \emph{Order} and
\emph{Scale} as in \cref{tab:positioning}.}
\label{tab:audited-inputs}
\centering
\footnotesize
\setlength{\tabcolsep}{4pt}
\begin{tabular}{@{}>{\raggedright\arraybackslash}p{2.7cm}>{\raggedright\arraybackslash}p{6.6cm}r>{\raggedright\arraybackslash}p{2.0cm}>{\raggedright\arraybackslash}p{2.1cm}l@{}}
\toprule
Input & What a point receives & Channels & Source; kernel & Order & Scale \\
\midrule
Curvature~\cite{zhang2026geoabc} &
  $\operatorname{sign}(H)\log(1+|H|L)$, with $H=(\kappa_1+\kappa_2)/2$ the mean curvature of the wall &
  1 & body; window & 0 on the wall, first order in $\sigma$ & $\sigma\to0$ \\
\addlinespace
Statistics in a ball~\cite{wen2025gaot} &
  over the mesh points $x_k$ with $|x_k-x|\le r$, and $d_k=x_k-x$: their number; the mean and the variance of
  $|d_k|$; $\bar d=\operatorname{mean}_k d_k$; the eigenvalues of
  $\operatorname{mean}_k\,(d_k-\bar d)(d_k-\bar d)^{\top}$ &
  18 & mesh points; ball & 0, 1, 2 & two \\
\addlinespace
Covariance in a voxel~\cite{qi2026gtfnet} &
  $\log(1+8\kappa)/\log 9$, with $\kappa=\lambda_{\min}/(\lambda_1+\lambda_2+\lambda_3)$ and $\lambda_i$ the
  eigenvalues of the covariance of the surface points in the voxel that holds $x$ &
  1 & surface points; box & 2 & one \\
\addlinespace
Vector to the centre of mass~\cite{ranade2025domino} &
  $x-c$, with $c=\int y\,dA(y)\,/\!\int dA(y)$ over the surface &
  3 & surface; window & 1 & $\sigma\to\infty$ \\
\addlinespace
Boundary-layer mask~\cite{catalani2025mario} &
  $\max\bigl(0,\,1-d/(\tau d_{\max})\bigr)^2$ &
  1 & body; window & 0, through a profile with a set length & $\sigma\to0$ \\
\addlinespace
Edge coordinates~\cite{helwig2024geompnn} &
  with $x_L$ and $x_T$ the position relative to the leading and to the trailing edge: $|x_L|$, $x_T$, $|x_T|$, and
  the polar angles of $x_L$ and of $x_T$ in four frames turned by $90^\circ$ &
  12 & \multicolumn{3}{l@{}}{outside the form: two landmark points} \\
\bottomrule
\end{tabular}
\end{table}

\paragraph{The six inputs in the form.}
\Cref{tab:audited-inputs} gives what a point receives for each input and its settings in \cref{eq:form}.
Five are settings of the form and one is outside it.
The mean curvature is what the occupancy reports at first order when the window shrinks: at a wall point
$O_\sigma=\tfrac12-H\sigma/\sqrt{2\pi}+\mathcal{O}(\sigma^2)$ (\cref{eq:supp-occ}).
The boundary-layer mask is a fixed profile of the wall distance, the value of the same limit, with one length set
by hand.
The vector to the centre of mass is the first-order readout of a window that grows without bound: with
$u=G_\sigma*\mu$ and $\mu$ the area of the surface, $x-c=-\lim_{\sigma\to\infty}\sigma^2\,\nabla u/u$.
The statistics in a ball are fixed functions of the moments of a ball window up to order two,
$\int_{|y-x|\le r}\bigl(1,\;y-x,\;(y-x)(y-x)^{\top},\;|y-x|\bigr)\,d\mu(y)$, where $\mu$ counts every point of the
mesh once, so the number of neighbours follows the density of the mesh.
The covariance in a voxel is a second moment in a box that is a cell of a fixed grid and is not centred on the
point.
The edge coordinates are positions relative to two points of the outline, not an integral over the geometry.

\paragraph{Parameters and choices.}
Each input takes the definition and the parameters that its source states; the differences and the choices a
source leaves open are these.
Curvature: the source defines its curvature in its text and its released code covers two-dimensional airfoils;
on the car surface we use the mean curvature, computed from the angles between the normals of adjacent surface
cells, and give the model $\operatorname{sign}(H)\log(1+|H|L)$ with $L=4$\,m, because the raw values have a heavy
tail at creases.
Statistics in a ball: the five statistics of the source at two radii, 5 and 10\,cm, at every surface cell; the
source gives its radii in rescaled coordinates and computes the statistics at the tokens of its encoder.
Covariance in a voxel: a grid of $16^3$ voxels on coordinates scaled per axis by the bounds of the training cars,
with the source's regularization of the covariance, $10^{-6}$ times the identity, and the transform of its code.
Centre of mass: the area-weighted mean of the triangle centres of the car's surface mesh.
Boundary-layer mask: $\tau=0.02$ as in the source, with $d_{\max}$ the largest wall distance among the nodes of a
case.
Edge coordinates: the leading and the trailing edge are the left-most and the right-most wall node, as in the
source; its further embeddings of the same coordinates are left out.

\paragraph{What the baseline's input determines.}
As for \Nstar, we measured how much of each input the baseline's input leaves undetermined.
$\rho'$ is the mean squared error of the lookup of \cref{sec:protocol}, applied to the input itself, divided by the
variance of the input over the test points, with each channel scaled to unit variance; unlike for $\rho$, no
flat-wall value is subtracted.
At $\rho'=0$ the baseline's input determines the input; at 1 the lookup does no better than the mean of the input.
On the cars the released input leaves 0.80 of the curvature undetermined, 0.27 of the statistics in a ball, 0.19 of
the covariance in a voxel and 0.0016 of the vector to the centre of mass; \Nfine has 0.10 on the same points.
Around the airfoils the control's input leaves at most 0.007 of the mask and at most 0.04 of the edge coordinates.
$\rho'$ is an upper bound, since a better lookup would determine more: on the cars it is higher for every input
when the lookup has half of the training points, and the order of the inputs is the same.

\begin{figure*}[t]
  \centering
  \includegraphics[width=\linewidth]{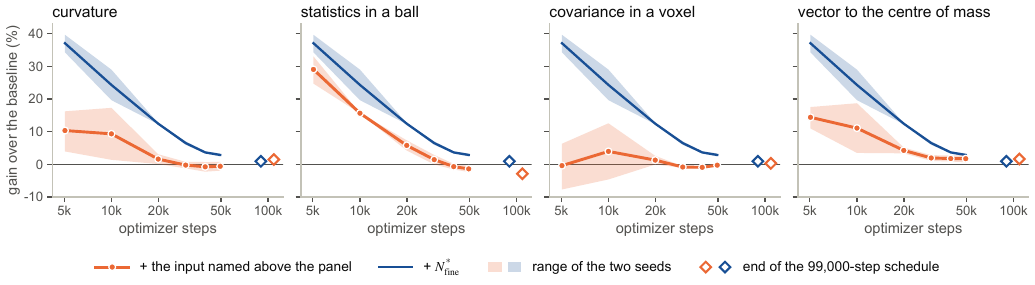}
  \caption{The gain of our version of each audited input over the baseline along training, on the surface pressure of the 50
  test cars (DrivAerML, released full split; above 0: the error with the input is lower). Orange: the input named above the panel; blue: \Nfine, the same in
  every panel. A line is the
  mean of the two seeds and the band around it spans them. The points are the evaluations after 5,049, 9,999,
  19,899, 29,799 and 39,699 steps of the 49,500-step schedule and at its end. The diamonds, drawn side by side, are
  separate runs at the end of the 99,000-step schedule.}
  \label{fig:audited-gain}
\end{figure*}

\paragraph{Cars.}
None of the four inputs keeps a gain on the surface pressure (\cref{tab:audited-cars}): at the end of the
99,000-step schedule none has a gain on both seeds, and the statistics in a ball have a higher error than the
baseline on both, by 2.9\%.
Three of them speed training up, as \Nfine does (\cref{fig:audited-gain}): after 5,049 steps the statistics in a
ball are ahead by 29\%, the vector to the centre of mass by 14\% and the curvature by 10\%, against 37\% for \Nfine.
The covariance in a voxel gives no speed-up; its two seeds have opposite signs after 5,049 steps.
On the wall shear stress no input has a gain at the end of the 99,000-step schedule either, and on the drag
coefficient none is separable from the baseline at the end of either schedule.

\begin{table}[!htbp]
\caption{Car surface (DrivAerML, released full split, 399 training and 50 test cars): our versions of four audited
inputs (\cref{tab:audited-inputs}) and \Nfine, each added to the released input. $\rho'$: the share of the input that the released input leaves
undetermined (lower: more of it is determined). Gain: on the surface pressure over the baseline, in percent, the
mean of two seeds (higher: the error with the input is lower), after 5,049 steps of the 49,500-step schedule, at
the end of that schedule and at the end of the 99,000-step one. In parentheses: the 95\% intervals of the two
seeds alone are not both above or both below zero.
\emph{Found}: a speed-up is a gain after 5,049 steps that is no longer one at the end of 99,000. \Nfine: the two
seeds of these runs; with all three seeds its gains at the two ends are 3.9 and 1.7 (\cref{sec:res-cars}).}
\label{tab:audited-cars}
\centering
\footnotesize
\setlength{\tabcolsep}{5pt}
\begin{tabular}{@{}lrrrrl@{}}
\toprule
 & & \multicolumn{3}{c}{Gain (\%)} & \\
\cmidrule(lr){3-5}
Input & $\rho'$ & step 5,049 & end of 49,500 & end of 99,000 & Found \\
\midrule
Curvature & 0.80 & 10.3 & ($-$0.6) & (1.5) & a speed-up \\
Statistics in a ball & 0.27 & 29.0 & ($-$1.4) & $-$2.9 & a speed-up, then a loss \\
Covariance in a voxel & 0.19 & ($-$0.4) & ($-$0.3) & (0.3) & no effect \\
Vector to the centre of mass & 0.0016 & 14.4 & (1.7) & (1.6) & a speed-up \\
\addlinespace
\Nfine & 0.10 & 37.1 & 2.9 & (0.9) & a speed-up \\
\bottomrule
\end{tabular}
\end{table}

\paragraph{Airfoils.}
Both inputs change the errors at the end of the schedule (\cref{tab:audited-airfoils}, gains over the control).
The boundary-layer mask lowers the errors of both velocity components on both splits, by 22\% and 10\% on the
released split and by 13\% and 10\% on our thickness split, and raises the error of the turbulent viscosity on the
released split by 8\%.
The edge coordinates raise five of the six errors on the released split and the errors of both velocity components
on our thickness split, where they lower the error of the pressure by 7\%.

\begin{table}[!htbp]
\caption{Around airfoils (AirfRANS): our versions of two audited inputs (\cref{tab:audited-inputs}), each added to the control's input (the published
input and the direction to the wall). $\rho'$: the share of the input that the control's input leaves undetermined
at the volume nodes. Gain: over the control at the end of the schedule, in percent, the mean of two seeds (the
control has the same two); in
parentheses as in \cref{tab:audited-cars}, over the test cases.}
\label{tab:audited-airfoils}
\centering
\footnotesize
\setlength{\tabcolsep}{5pt}
\begin{tabular}{@{}llrrrrrrr@{}}
\toprule
 & & & \multicolumn{6}{c}{Gain (\%)} \\
\cmidrule(l){4-9}
Split & Input & $\rho'$ & $u_x$ & $u_y$ & $p$ & $\nu_t$ & $p_{\mathrm{wall}}$ & $C_L$ \\
\midrule
released full & Boundary-layer mask & 0.0003 & 21.9 & 9.6 & ($-$3.8) & $-$8.3 & ($-$1.3) & ($-$6.5) \\
 & Edge coordinates & 0.016 & $-$29.3 & $-$92.4 & $-$14.3 & $-$13.0 & ($-$2.7) & $-$23.8 \\
\addlinespace
thickness OOD (ours) & Boundary-layer mask & 0.0065 & 13.2 & 9.9 & (3.2) & (4.9) & ($-$3.7) & (21.6) \\
 & Edge coordinates & 0.037 & $-$23.8 & $-$65.6 & 7.1 & (8.7) & (0.9) & ($-$3.8) \\
\bottomrule
\end{tabular}
\end{table}

\paragraph{What $\rho'$ says about these inputs.}
Among these inputs $\rho'$ does not order the outcomes.
The curvature has the highest $\rho'$, 0.80, and no lasting gain.
The vector to the centre of mass, the mask and the edge coordinates have a $\rho'$ of at most 0.04, and each
changed the speed of training or the error at its end.
$\rho'$ measures how much an input adds to what the baseline's input determines; an input that adds little can
still change training, since the same content in another encoding can train differently.
\Nflat controls for the encoding where the signed distance varies from point to point, in the brackets and around
the airfoils; on a car surface it repeats the normal (\cref{sec:supp-lr}).

\section{\Nstar over a whole domain}
\label{sec:supp-fields}
\begin{figure*}[t]
  \centering
  \includegraphics[width=\linewidth]{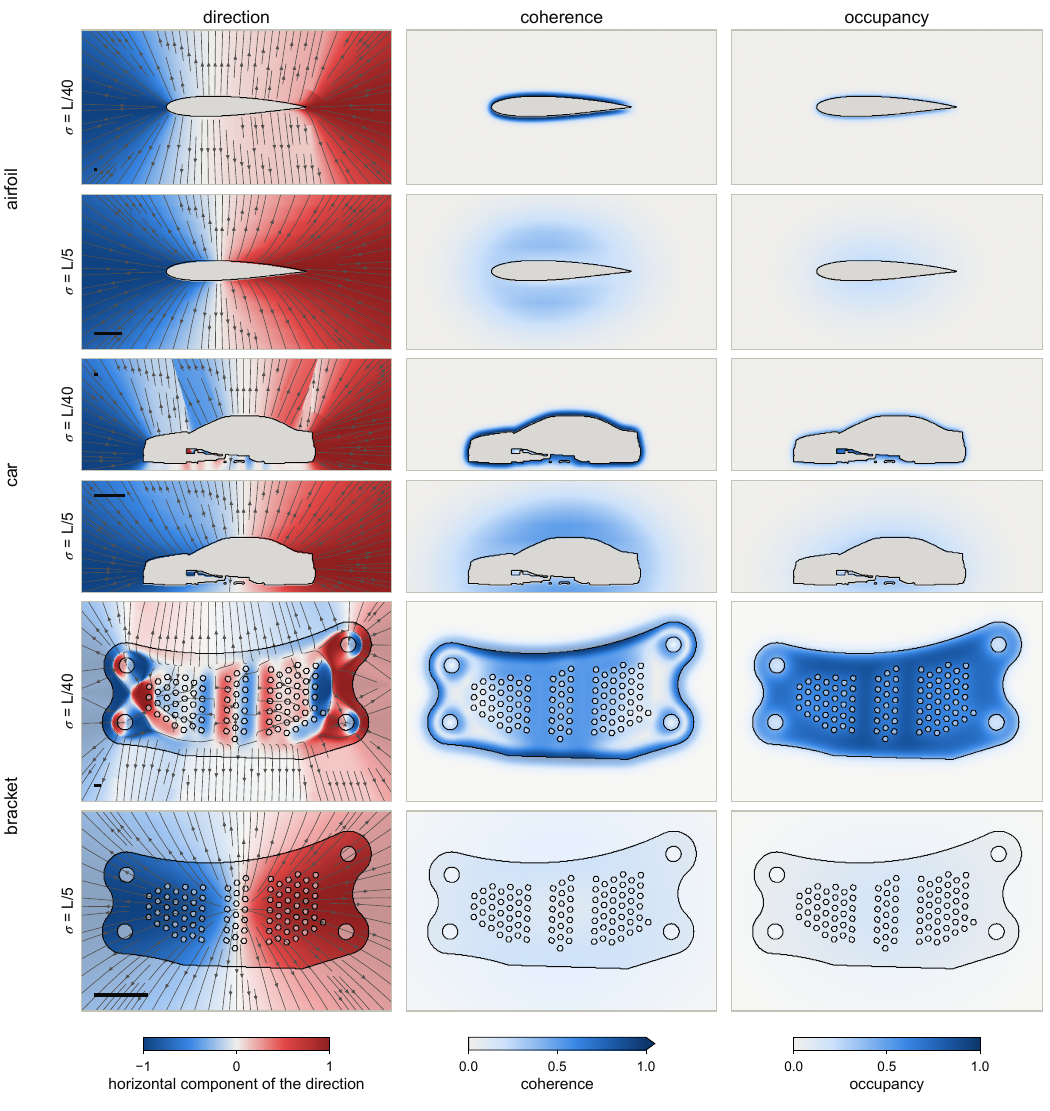}
  \caption{\Nstar on a plane through the whole domain, at $\sigma=L/40$ and $\sigma=L/5$. Airfoil: one AirfRANS case,
  in the plane of its mesh ($L$: the chord). Car: one DrivAerML car, on its symmetry plane ($L=4$\,m). Bracket: one
  SimJEB design, on a horizontal plane through its base ($L=180$\,mm). Columns: the direction $\hat n_\sigma$
  (colour: its component along the horizontal axis of the plane; lines: the direction within the plane), the
  coherence $c_\sigma$ and the occupancy $O_\sigma$. The black bar has the length $\sigma$. Grey: inside the airfoil
  and the car, where there is no point. The nodes of a bracket are inside the solid, so there its outside is drawn
  pale. Where $N_\sigma$ is too small to give a direction, far from the body, the closest-point direction is
  drawn, as in the inputs.}
  \label{fig:nstar-domain}
\end{figure*}

\Cref{fig:nstar-car} shows \Nstar on the wall of a car; \cref{fig:nstar-domain} shows its three channels on a plane
through the whole domain of an airfoil, a car and a bracket, at the largest of the three scales of \Nfine and at
the largest of the six.
At $L/40$ the channels differ from the standard input in a layer at the walls: the direction is that of the nearest
wall, and the coherence and the occupancy fall off within a few $\sigma$.
At $L/5$ the direction points away from the body as a whole, and the coherence and the occupancy spread over the
domain and fade.
Inside the bracket the coherence at $L/40$ is low between the holes of the base, where the normals of opposite
walls cancel, and at $L/5$ it is at most 0.2 on this plane.

\FloatBarrier
\section{A third backbone on a dataset of many shapes}
\label{sec:supp-isla}
The backbones of the main text receive \Nstar at every point where they predict, and each of their datasets holds
one kind of shape: cars, airfoils or brackets.
Here we add \Nstar to ISLA~\cite{sharpe2026isla}, a model that takes no input at its prediction points, on
AeroZoo~\cite{sharpe2026aerozoo}, a dataset of many kinds of shape.

\paragraph{Dataset.}
AeroZoo holds 3,815 flows around shapes of seven families, from cars and aircraft to CAD parts, in eight kinds of
enclosure, at Reynolds numbers from $10^3$ to $10^8$.
Each flow is the time mean of an unsteady RANS simulation with a transition model.
A case is given to a model as it is given to a solver: the boundary of the fluid as four surface meshes, one per
kind of boundary condition (inlet, outlet, no-slip wall and slip wall), the values prescribed on the inlet and on
the outlet, and the density and the viscosity of the fluid.
The benchmark keeps the 2,816 cases whose time mean is stable, and its split \emph{full} divides them at random
into 2,011 training, 290 validation and 515 test cases.
We use its interior task: predict seven fields at the cell centroids of the volume mesh, the velocity, the pressure
and five turbulence quantities.
The benchmark's main errors are those of the velocity and of the pressure (\cref{tab:isla}).

\paragraph{Model.}
ISLA is a transformer over the boundary.
Its tokens are faces of the four boundary meshes, each with its position, its normal, its area and the values
prescribed on it.
A prediction point is not a token and carries no input.
In every block it reads the state of the boundary by attention, and nothing flows back from it to the boundary.
The model computes the standard input of the point, its signed distance to the boundary and the direction of that
distance, itself.

\paragraph{Training and scoring.}
We train the implementation of ISLA in PhysicsNeMo~\cite{physicsnemo} with the settings of the ISLA paper's own
AeroZoo runs (\cref{tab:isla-setup}).
That paper selected the learning rate on the validation cases; we tuned nothing, for either model.
Each model is trained on three seeds, and its last checkpoint is scored on every interior cell of the 515 test
cases.

\begin{table}[!htbp]
\caption{Settings of our runs on AeroZoo, the same for ISLA and for ISLA + \Nstar. They are those of the AeroZoo
runs of the ISLA paper~\cite{sharpe2026isla}; the seeds are ours.}
\label{tab:isla-setup}
\centering
\footnotesize
\renewcommand{\arraystretch}{1.15}
\begin{tabular}{@{}lp{0.74\linewidth}@{}}
\toprule
Setting & Value \\
\midrule
Cases & split \emph{full} of the benchmark: 2,011 training, 290 validation and 515 test cases \\
Input & the four boundary meshes; the velocity and the turbulence quantities prescribed on the inlet, the pressure
        and the reverse-flow values prescribed on the outlet; the density and the viscosity of the fluid \\
Output & seven fields at interior points: velocity, pressure, eddy viscosity, turbulent kinetic energy, specific
         dissipation rate, intermittency and transition-onset Reynolds number \\
Model & width 512, 12 blocks, 128 slices; 67,490,930 parameters (67,540,556 with \Nstar) \\
Sample & one case: 200,000 of its interior points and 200,000 of its boundary faces, drawn at random \\
Schedule & 250 epochs of 502 optimizer steps, 125,500 steps; four cases per step, one on each of four NVIDIA GB300
           GPUs \\
Optimizer & Muon on the weight matrices and AdamW on the other parameters, at one learning rate; weight decay
            $10^{-4}$; no gradient clipping \\
Learning rate & $1.125\times10^{-3}$ at its peak; linear warm-up over the first 5 epochs, then a cosine decay to
                $10^{-6}$ at the last \\
Loss & the relative $L_2$ error of each field over the points of a case, added over the seven fields with weight 3
       on the velocity and 1 on the others \\
Precision & bfloat16 in training, 32-bit floats in scoring \\
Seeds & 42, 43 and 44 \\
Validation & every ten epochs and after the last, on the 290 validation cases; used for \cref{fig:isla-curves}
             only \\
Checkpoint & the last one; no checkpoint is selected \\
Scoring & every interior cell of every test case, with the benchmark's errors \\
\bottomrule
\end{tabular}
\end{table}

\paragraph{\Nstar on the boundary.}
The only place where ISLA takes an input field is a boundary face, so that is where \Nstar goes.
Every face of the four meshes receives \Nstar at its centroid: the occupancy, the direction and the coherence of
\cref{sec:nstar} at three scales, nine more fields (15 numbers) next to the values prescribed on the face.
\Nstar is computed from the whole boundary of the fluid, the walls together with the inlet and the outlet, which is
a closed surface; the normals point into the fluid, as on the wall of a body.
The scales are $\sigma=\ell/80$, $\ell/20$ and $\ell/5$.
The benchmark gives a model no reference length, so $\ell$ comes from ISLA's own unit of length, the
root-mean-square distance $L_\Gamma$ between two points of the boundary: $\ell=L_\Gamma/\sqrt{10/3}$, which is half
the side of a cubic enclosure.
The scales are therefore fractions of the size of the enclosure, not of the body as in the main text.
The nine fields add 49,626 parameters (0.07\%), and nothing else in the model or in its training changes.
Unlike in the main text, a prediction point does not receive \Nstar at its own position; it can use \Nstar only
through its attention to the boundary.

\paragraph{At the end of the schedule.}
\Cref{tab:isla} gives the benchmark's errors on the test cases: $\varepsilon_U$ and $\varepsilon_p$, the errors of
the velocity and of the pressure over the whole fluid; $\varepsilon_U^{\mathcal{N}}$ and
$\varepsilon_p^{\mathcal{N}}$, the same near the body; $r_U$ and $r_p$, relative errors in which every cell counts
once; and the score $S_{\mathrm{flow}}$, which combines the first four.
Our three runs of ISLA reproduce the published numbers: $\varepsilon_U$ is 8.13\% against 8.2\%, and each of the
six other quantities is within 0.7\% of its published value.
As in the main text, the gain of +~\Nstar is the relative reduction of the mean error over the test cases, given
with the 95\% interval of a paired bootstrap over these cases, and it counts as a gain only if the interval is
above zero on every seed (\cref{sec:protocol,sec:supp-details}).
+~\Nstar lowers $\varepsilon_U$ by 5.7\% [4.6, 6.9], and the gain holds on each of the three seeds.
So do the gains on $\varepsilon_U^{\mathcal{N}}$ (7.2\%), on $r_U$ (6.0\%), on $r_p$ (11.6\%) and on
$S_{\mathrm{flow}}$ (5.4\%).
On the pressure error $\varepsilon_p$ the interval is above zero on no seed, and on $\varepsilon_p^{\mathcal{N}}$
on two of the three.
The mean of $\varepsilon_p$ rests on few cases: the ISLA paper reports that the five test cases with the largest
$\varepsilon_p$ account for nearly half of it.

\begin{table}[!htbp]
\caption{AeroZoo, split \emph{full}, interior task: ISLA without and with \Nstar on its boundary faces, at the end
of the 125,500-step schedule, on the 515 test cases with every interior cell counted. The errors are those of the
benchmark~\cite{sharpe2026aerozoo}. $\varepsilon_U$, $\varepsilon_p$: the root of the cell-volume-weighted mean
squared error of velocity and of pressure, over the reference speed and the reference dynamic pressure that the
benchmark gives each case for scoring;
$\varepsilon_U^{\mathcal{N}}$, $\varepsilon_p^{\mathcal{N}}$: the same over the near field, the cells within
one reference length of a body face centroid, for the 489 cases that have a body; $r_U$, $r_p$: the relative
$L_2$ errors with every cell counted once; all six in percent ($\downarrow$). $S_{\mathrm{flow}}$
($\downarrow$): the benchmark's score, the geometric mean of the first four errors over those of the uniform inlet
flow, which scores 1 (its errors: 44.0, 44.2, 180.9
and 201.4\%). An entry is the mean over the test cases; our two columns give its mean $\pm$
standard deviation over three seeds, the published column the mean of six seeds in the ISLA
paper~\cite{sharpe2026isla}. Bold: the lower of our two means. Gain ($\uparrow$): the relative reduction of the
mean error by +~\Nstar, in percent, with each case's error averaged over the three seeds first; in parentheses: the
95\% intervals of the three seeds alone (paired bootstrap over the test cases) are not all above zero.}
\label{tab:isla}
\centering
\footnotesize
\setlength{\tabcolsep}{6pt}
\begin{tabular}{@{}lrrrr@{}}
\toprule
 & Published & ISLA & ISLA + \Nstar & Gain (\%) \\
\midrule
$\varepsilon_U$ & 8.2 & 8.13\,$\pm$\,0.16 & \textbf{7.67}\,$\pm$\,0.11 & 5.7 \\
$\varepsilon_U^{\mathcal{N}}$ & 11.2 & 11.27\,$\pm$\,0.17 & \textbf{10.46}\,$\pm$\,0.13 & 7.2 \\
$\varepsilon_p$ & 19.6 & 19.57\,$\pm$\,0.88 & \textbf{19.07}\,$\pm$\,0.32 & (2.6) \\
$\varepsilon_p^{\mathcal{N}}$ & 21.4 & 21.40\,$\pm$\,1.15 & \textbf{20.14}\,$\pm$\,0.28 & (5.9) \\
\addlinespace
$r_U$ & 11.0 & 11.00\,$\pm$\,0.11 & \textbf{10.34}\,$\pm$\,0.09 & 6.0 \\
$r_p$ & 30.4 & 30.53\,$\pm$\,0.68 & \textbf{26.97}\,$\pm$\,0.28 & 11.6 \\
\addlinespace
$S_{\mathrm{flow}}$ & 0.153 & 0.153\,$\pm$\,0.005 & \textbf{0.144}\,$\pm$\,0.001 & 5.4 \\
\bottomrule
\end{tabular}
\end{table}

\begin{figure*}[!htbp]
  \centering
  \includegraphics[width=\linewidth]{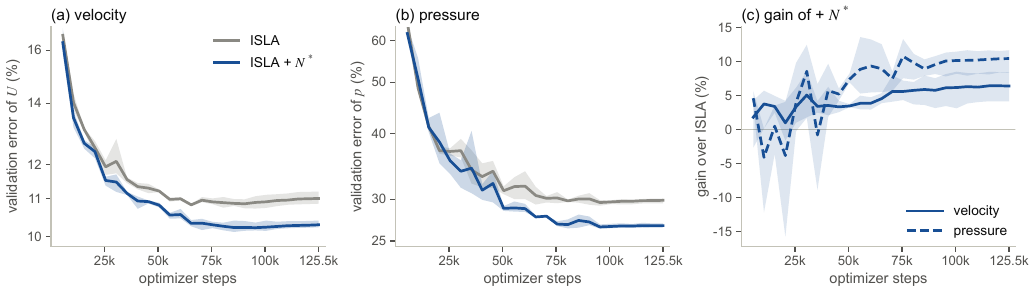}
  \caption{ISLA and ISLA + \Nstar along training on AeroZoo (split \emph{full}): the validation error of the
  velocity (a) and of the pressure (b), and the gain of +~\Nstar on the two (c; above 0: the error with \Nstar is
  lower). The validation error is the relative $L_2$ error of a field over the 200,000 sampled points of a case,
  taken on the model's dimensionless fields and averaged over the 290 validation cases. Lines: the mean over the
  three seeds, in (c) the gain of the three-seed mean errors. Bands: the range over the three seeds, in (c) the
  range of the gains of the seeds alone. The validations are those after every tenth epoch from the eleventh on and
  after the last.}
  \label{fig:isla-curves}
\end{figure*}

\paragraph{Along training.}
The test cases are scored once, at the end.
Along training we read the validation error, which the training script computes every ten epochs: the
relative $L_2$ error of a field over the 200,000 sampled points of a case, averaged over the 290 validation cases
(\cref{fig:isla-curves}).
On the cars with 399 training designs the gain was largest early and shrank along training (\cref{sec:res-cars}).
Here it grows: on the velocity it is 1 to 5\% up to 50,000 steps and 6.4\% at the end, and on the pressure 10.5\%
at the end.
Over the last 50,000 steps the validation error of the velocity stays at 10.9 to 11.0\% without \Nstar and at 10.2
to 10.3\% with it.
We ran one schedule, that of the ISLA paper, so we cannot say what a longer one leaves of the gain.

\paragraph{Cost.}
Computing \Nstar takes about 110\,s per case on 16 CPU threads, once.
A training step takes 0.82\,s with \Nstar against 0.66\,s without, which is 29 against 23 hours for the 125,500
steps on four GPUs; the peak memory per GPU is the same (72 and 73\,GiB).
Part of the 25\% is not the cost of the input itself.
ISLA has two implementations of one step of its blocks, a fast compiled one that takes at most four vector inputs
and a plain one with the same arithmetic.
The model has two vector inputs without \Nstar and five with its three directions, so with \Nstar it runs the
plain one.
On the trained ISLA, switching from the fast implementation to the plain one changes $\varepsilon_U$ of a case by
at most $1.4\times10^{-6}$ (12 test cases), so the switch does not explain the gain.

\paragraph{Limits.}
This is one model size, one learning rate and one schedule, on one split and three seeds.
We did not measure $\rho$, the share of \Nstar that the baseline's input leaves undetermined (\cref{sec:protocol}),
on this dataset.
By the rule of \cref{sec:protocol}, the gain on the velocity is a gain at the end of the longest schedule we ran, as
are the gains on the brackets and on the cars with 13 training designs; here that schedule is the only one.

\end{document}